\documentclass[acmsmall,nonacm]{acmart}
\usepackage{makecell,pifont,multirow,tabularx}
\usepackage[table]{xcolor}
\usepackage{amsmath}
\setcopyright{none}
\acmDOI{}
\acmISBN{}
\acmVolume{}
\acmNumber{}
\authorsaddresses{Corresponding author: Yi-Chieh Lee, \href{mailto:yclee@nus.edu.sg}{yclee@nus.edu.sg}}
\begin{document}
\settopmatter{printacmref=true}
\makeatletter
\renewcommand{\@mkbibcitation}{%
  \begingroup
  \par\addvspace{\medskipamount}\small\noindent\textbf{ACM Reference Format:}\par\nobreak
  \noindent Anonymous Author(s). 2018. \@title.
  In \textit{Proceedings of Make sure to enter the correct conference title from your rights confirmation email (Conference acronym 'XX).}\space
  ACM, New York, NY, USA, 33~pages. \nolinkurl{https://doi.org/XXXXXXX.XXXXXXX}\par
  \endgroup}
\makeatother
\title{Contextual Design Friction to Foster Mindful Interaction in Human-AI Collaboration}

\author{Junti Zhang}
\orcid{0009-0005-4107-1563}
\affiliation{
  \department{Institute of Data Science}
  \institution{National University of Singapore}
  \city{Singapore}
  \country{Singapore}
}

\author{Yugin Tan}
\orcid{0009-0006-7357-0436}
\affiliation{
  \department{School of Computing}
  \institution{National University of Singapore}
  \city{Singapore}
  \country{Singapore}
}

\author{Renwen Zhang}
\orcid{0000-0002-7636-9598}
\affiliation{
  \department{Wee Kim Wee School of Communication and Information}
  \institution{Nanyang Technological University}
  \city{Singapore}
  \country{Singapore}
}

\author{Yitian Yang}
\orcid{0009-0000-7530-2116}
\affiliation{
  \department{School of Computing}
  \institution{National University of Singapore}
  \city{Singapore}
  \country{Singapore}
}

\author{Yi-Chieh Lee}
\orcid{0000-0002-5484-6066}
\affiliation{
  \department{Department of Computer Science}
  \institution{National University of Singapore}
  \city{Singapore}
  \country{Singapore}
}

\renewcommand{\shortauthors}{Zhang et al.}

\begin{abstract}
The drive toward frictionless AI systems promises efficiency but risks fostering mindless AI reliance, eroding the critical engagement and user control essential to meaningful human-AI collaboration.
To counter this, researchers have proposed design friction, which strategically constrains AI outputs to disrupt heuristic acceptance and prompt analytical thinking. However, existing frictional designs have been evaluated only within single-task settings, leaving their cross-context efficacy unexamined, which is increasingly problematic as general-purpose generative AI is now deployed across tasks with widely varying cognitive demands.
We operationalized two frictional design features: \textit{deliberate uncertainty} and \textit{deliberate withholding}, and evaluated them in a between-subjects experiment across four task contexts varying in \textit{stakes} and \textit{creativity demand}. We found that the effectiveness of AI friction is conditional on specific task characteristics. Deliberate uncertainty elevated critical thinking under high stakes, but offered little under low stakes. Deliberate withholding promoted autonomy and solution diversity in high-creativity tasks, but actively degraded task accuracy in low-creativity ones. We synthesize these findings into a contextual framework that reframes the design question from whether to introduce friction toward which form of friction suits which configuration of task demand.

\end{abstract}


\maketitle

\section{INTRODUCTION}

The growing capabilities of generative AI have prompted extensive research on human-AI collaboration, ranging from the co-creation of art~\cite{wu2021ai} to decision-making about bail~\cite{grgic2019human} and medical care~\cite{wang2021brilliant}. Current generative AI assistants tend to produce comprehensive, polished outputs that minimize the effort required of their users~\cite{capable_but_amoral}.
However, recent research has begun to question whether frictionless design for AI applications is uniformly desirable.
\citeauthor{zohar2026against}~\cite{zohar2026against} argue that generative AI assistants' capacity to remove effort from cognitive work also strips away the desirable difficulties through which people learn, develop competence, and derive meaning from their actions. This concern resonates with longstanding concern in the HCI community on \textit{mindful interaction}~\cite{cox2016design}, which similarly cautions that frictionless interfaces foster passive, automatic engagement at the expense of deliberate, analytical thought—an engagement mode that becomes increasingly difficult to sustain as users grow more reliant on capable AI assistants~\cite{passi2022overreliance,Chen_Liao_Vaughan_Bansal_2023,lee2025impact}.
One of the strategies for sustaining mindful interaction is \textit{design friction}~\cite{10.1145/3335082.3335106}: the deliberate introduction of constraints on the speed, manner, or timing of AI assistance to disrupt heuristic acceptance and prompt analytical thinking~\cite{to_trust_or_to_think,dont_just_tell_me,park2019slow,cao2024designing}.

Design friction has been investigated through a range of strategies, including microboundaries, slow technology, and uncomfortable interactions~\cite{cox2016design,grosse2013slow,benford2012uncomfortable,park2019slow,zepeda2008think}, and more recently within AI systems specifically, where strategies such as expressing uncertainty~\cite{cao2024designing,gray2024speculations,kim2024m,xu2025confronting} or withholding direct answers~\cite{dont_just_tell_me,park2019slow} have been proposed to encourage independent reasoning. These prior frictional designs were predominantly conceptualized and evaluated within systems built for specific, singular purposes.
However, empirical evaluations of these strategies have been confined to single-task settings. For example, \citeauthor{park2019slow}~\cite{park2019slow} examined the effects of slow technology only within programming tasks, while \citeauthor{dont_just_tell_me}~\cite{dont_just_tell_me} tested answer-withholding scaffolds solely on logic reasoning problems.
However, the emergence of general-purpose generative AI~\cite{burden2025framework} has shifted this landscape: such systems are now used across an open-ended spectrum of tasks spanning diverse cognitive demands. Transplanting traditional friction mechanisms into these versatile environments often lacks the requisite contextual consideration.
We contend that AI friction in the era of general-purpose AI requires a more contextual approach, because users' willingness to invest effortful processing is not uniform but varies with the perceived cost and benefit of deliberation in a given task~\cite{shenhav2013expected}.

Operationalizing this contextual approach requires identifying task characteristics that systematically shift the cost-benefit calculus underlying users' engagement with AI assistance either by raising the stakes of error and thus the payoff of deliberation, or by altering the cognitive demands intrinsic to the task itself.
Accordingly, we identify \textit{stakes} and \textit{creativity demand} as two task characteristics that meaningfully shape the cognitive demand and consequences of human-AI collaboration, aligning with existing taxonomies of human-AI decision-making~\cite{lai2023towards}. \textit{Stakes} capture the potential consequences of task outcomes, ranging from low-risk everyday decisions to high-stakes domains such as healthcare, law, and autonomous driving~\cite{awad2020drivers,verdiesen2021accountability}, where adopting incorrect AI suggestions may lead to injury or loss of life. Higher stakes amplify the need for accuracy, accountability, and deliberate processing, and correspondingly amplify the costs of misplaced reliance. \textit{Creativity demand} refers to the extent to which a task calls for novel, diverse, or open-ended thinking. In high-creativity tasks, inappropriate reliance on AI may stifle user control, reduce solution diversity, and produce homogenized outputs~\cite{qin2025timing,anderson2024homogenization}, and over time may diminish human creativity and cognitive capacity~\cite{jakesch2023co,lee2025impact,kumar2025human}. Together, stakes and creativity demand are key determinants of a task's cognitive demand, yet how design friction performs across this varied landscape remains unexamined.

To examine how friction performs across these dimensions, we focus on two strategies most commonly deployed in generative AI assistants to foster mindful interaction~\cite{bo2025rely,anderson2024homogenization,kim2024m}: \textit{deliberate uncertainty}, in which the AI explicitly discloses the limits of its knowledge and invites user oversight, and \textit{deliberate withholding}, in which the AI refrains from supplying definitive answers and instead provides scaffolding for the user's own reasoning.
Although previous work has established withholding and uncertainty as viable friction strategies in generative AI assistants, whether their efficacy generalizes across task contexts remains underexplored.
As highlighted by ~\citeauthor{lai2023towards}~\cite{lai2023towards}, findings related to functional effectiveness in low-risk scenarios may not generalize to high-risk contexts without further research.
We are therefore concerned that a monolithic approach to design friction is insufficient to sustain mindful interaction across the diverse tasks for which generative AI assistants are now used.
We seek to address this research gap by asking the following research question:

\textbf{RQ}: How does the efficacy of AI design frictions (deliberate uncertainty and deliberate withholding) in fostering users' mindful interaction vary across different task characteristics (stakes and creativity demands)?

To address this question, we conducted a between-subjects experiment with 453 participants. Each participant was randomly assigned to one of four tasks varying in stakes and creativity demand: household cleaning, medication choice, travel planning, and public policy, and interacted with one of four AI response styles operationalizing the presence or absence of each friction mechanism (which we term \textit{Assertive}, \textit{Humble}, \textit{Reserved}, and \textit{Curious AI}). We measured how each friction configuration shaped two core dimensions of mindful interaction~\cite{cox2016design}: \textit{user control} and \textit{cognitive engagement}.
Our findings indicate that the effectiveness of each friction is conditional on specific task characteristics. Deliberate uncertainty enhanced users' critical thinking primarily under high stakes, while deliberate withholding promoted autonomy and solution diversity primarily under high creativity demand. Most strikingly, deliberate withholding actively degraded task accuracy in low-creativity contexts, indicating that misapplied friction can do more harm than no friction at all. These patterns suggest that AI friction design should be calibrated to the characteristics of the task rather than applied uniformly.
Together, these findings reframe the question from whether to introduce friction in AI design toward which form of friction is appropriate for which task.

This research contributes both empirical findings and a theoretical reframing of design friction in human-AI collaboration. Specifically, our study (1) provides systematic evidence that the efficacy of AI friction depends on the characteristics of the task, identifying the specific configurations under which each friction mechanism most effectively fosters mindful interaction; (2) synthesizes these findings into a contextual framework that maps task characteristics onto recommended frictional designs; and (3) extends prior research on design friction by demonstrating that in the era of general-purpose generative AI, evaluating frictional designs within single-task scenarios is no longer sufficient—as AI systems increasingly span heterogeneous cognitive demands, frictional designs should themselves be contextually calibrated.

\section{RELATED WORK}

\subsection{Mindful Interactions in Human-AI Collaboration}

In recent years, the AI industry has aimed to deliver comprehensive solutions that require minimal user intervention, prioritizing rapid and effortless interaction~\cite{singh2025openai}.
However, a critical issue with this goal is its tendency to induce \textit{mindless interaction}~\cite{raees2026people}, which leads to adverse consequences~\cite{cox2016design}
such as diminished critical engagement~\cite{lee2025impact} and reduced sense of autonomy and responsibility~\cite{fan6113956cognitive}. For example, \citeauthor{lee2025impact}~\cite{lee2025impact} found that knowledge workers who placed high confidence in generative AI tools shifted their cognitive effort from active problem-solving toward passive verification of AI outputs, reporting reduced critical thinking when completing routine workplace tasks.
In response, the concept of \textit{mindful interaction} was formally conceptualized by ~\citeauthor{cox2016design}~\cite{cox2016design} as a design counterpoint to the mindless automaticity often induced by frictionless interfaces.
They define this state as a deliberate and intentional cognitive mode where users maintain conscious control over their actions, by transitioning from passive, habitual responses to active, analytical engagement with the technology.
For example, \citeauthor{to_trust_or_to_think}~\cite{to_trust_or_to_think} demonstrated that requiring users to commit to an initial judgment before viewing the AI's recommendation effectively shifted users from heuristic acceptance toward analytical evaluation in AI-assisted decision-making tasks.
Building upon this conceptual foundation~\cite{cox2016design}, a growing body of HCI research has examined how the rise of generative AI poses new challenges to mindful interaction along two principal dimensions: \textit{critical engagement} with AI outputs, and \textit{user control} over the collaborative process.

Moreover, in the context of critical engagement, researchers have explored how the advent of generative AI is affecting people's thinking abilities and cognitive processes~\cite{anderson2024homogenization}. They found that the perspectives offered by LLMs can shape the views and ideas of their human collaborators, thereby undermining solution diversity and critical thinking~\cite{jakesch2023co,kumar2025human}; and that the erosion of independent thinking induced by AI use can extend beyond the immediate moment of interaction~\cite{lee2025impact}.
This raises concerns that mindful interactions in creative work may be undermined, as widespread use of LLMs may bypass essential cognitive processes such as building logical arguments and engaging in divergent thinking~\cite{lee2025impact,anderson2024homogenization}.
Meanwhile, regarding user control, the HCI community has long been concerned about retaining human notions of autonomy and responsibility attribution in automated systems~\cite{malle2022attribution}, including autonomous vehicles, medical devices, and weapons systems ~\cite{lima2023blaming,liu2022artificial,capable_but_amoral}.
As AI systems demonstrate increasing capability across many tasks, users have been shown to over-rely on automated outputs and to disengage from active oversight~\cite{passi2022overreliance}.
Consequently, as control over task outcomes becomes distributed between user and system, users' sense of autonomy and responsibility for those outcomes significantly decays~\cite{capable_but_amoral}.
Counteracting this decay, mindful interaction calls for users to actively monitor the AI's outputs and to take ownership of the resulting decisions~\cite{cox2016design,capable_but_amoral}.

The severity of threats in each dimension of mindful interaction—critical engagement and user control—depends on the nature of the task itself.
Among the many characteristics that distinguish such tasks, two are particularly consequential: task \textit{stakes} and \textit{creativity demand}.
Stakes represents the magnitude of consequences carried by task outcomes, which are tightly coupled with the user control dimension.
In high-stakes domains such as medical diagnosis, legal adjudication, and  autonomous driving, the erosion of autonomy and responsibility documented above translates into substantive harm: misattributed accountability, undetected errors, and the absence of meaningful human oversight at moments when oversight matters most~\cite{lima2023blaming,awad2020drivers,capable_but_amoral}.
Creativity demand means the extent to which a task calls for divergent exploration and original synthesis, which is similarly tightly coupled with the critical engagement dimension.
In high-creativity tasks such as writing, ideation, and design, reliance on generative AI has been shown to homogenize ideas across users, narrow the space of explored alternatives, and bypass the very cognitive processes that creative work depends upon~\cite{anderson2024homogenization,jakesch2023co,kumar2025human}. The decision-task taxonomy proposed by~\citeauthor{lai2023towards}~\cite{lai2023towards} corroborates this dual emphasis, identifying risk and subjectivity, which closely parallel stakes and creativity demand, as central axes along which human-AI decision-making tasks meaningfully vary.
Thus, we propose a 2 $\times$ 2 framework that organizes human-AI collaboration tasks into four groups, according to task stakes (high vs. low) and creativity demand (high vs. low). Accordingly, we investigate how variations in AI response style could influence a user's mindful interaction with a system.

\subsection{Design Frictions and Cognitive Mechanisms}

\label{Sec.2.2}

Mindful AI interactions often manifest as frictions in user experience, typically defined as interactions that obstruct users from seamlessly achieving their goals when engaging with technology~\cite{young2015strategic}.
Historically, academic research and usability best practices have advocated for the systematic removal of conventional UX frictions such as unnecessary loading delays and lengthy forms~\cite{Wiseman_Cox_Brumby_2013,krug2014don} to prioritize ease of interaction, minimizing cognitive and attentional burdens.
However, recent research suggests that thoughtful inclusions of UX friction mechanisms can prompt shifts in the cognitive strategy employed to perform a task, thus yielding significant benefits~\cite{cox2016design}.
This shift can be conceptualized as a transition between the two distinct cognitive systems proposed by Daniel Kahneman’s dual-process theory~\cite{thinking_fast_and_slow}.
\textit{System 1} is the modality that people often default to, and is a fast, automatic, and intuitive mode that relies on heuristics and shortcuts to make judgments quickly and efficiently.
While efficient, this mode is prone to ``mindless'' errors and cognitive biases when users rely on effortless processing for complex tasks~\cite{tversky1974judgment}.
Conversely, \textit{System 2} represents a slower, more deliberate, and analytical system that humans employ in situations that require focused attention and conscious effort.
Crucially, the engagement of System 2 is not automatic but governed by a cost-benefit calculus: the \textit{expected value of control} framework~\cite{shenhav2013expected} posits that effortful, deliberate processing is recruited only when its anticipated payoff outweighs its intrinsic cognitive cost.
This implies that the effectiveness of interventions intended to elicit System 2 engagement depends on whether the task itself affords meaningful returns on deliberate cognition.

Within this framework, design frictions serve as intentional interruptions that disrupt the automaticity of System 1, thereby facilitating the transition to mindful System 2 engagement~\cite{cox2016design}.
A classic example is text transcription tasks: intentionally reducing the legibility of a source text can paradoxically increase accuracy when users copy it word-for-word~\cite{soboczenski2013increasing}.
By making information harder to perceive, an interface can compel the user to abandon rapid, habitual, and possibly careless processing, in favor of a more deliberate and analytical processing strategy, and effectively transition from automatic responses to mindful engagement.

Following the conceptualization of design friction as a design counterpoint to mindless automaticity, researchers have explored several frictional design strategies, such as \textit{microboundaries}~\cite{cox2016design}, \textit{slow technology}~\cite{grosse2013slow,park2019slow}, and \textit{uncomfortable interactions}~\cite{10.1145/3335082.3335106,sathya2026attention},
each operationalizing the disruption of mindless engagement. This collective body of work establishes that frictional design can productively reshape user engagement across diverse domains, from health behavior change to data entry and algorithmic decision-making.
These design frictions were predominantly conceptualized and evaluated within systems designed for specific, singular purposes.
However, the emergence of general-purpose generative AI~\cite{burden2025framework} has shifted this landscape, as these systems are now used across an open-ended spectrum of tasks spanning diverse domains.
Consequently, transplanting traditional friction mechanisms into these versatile environments often lacks the requisite contextual consideration. Given the broad variance in cognitive demands and user intents accommodated by general-purpose AI, how differing task characteristics should modulate the efficacy of design friction remains a critical open question.

\subsection{Design Frictions in LLM-based AI Systems}
\label{Sec.2.3}

While the frictional design strategies have been investigated across diverse computing systems, the rise of large language models (LLMs) introduces a distinct class of frictional design challenges.
Unlike traditional AI tools that produce discrete predictions or classifications, LLMs generate fluent, argumentative natural language that is closer to a collaborator's contribution than to an algorithmic output.
This shift not only deepens the influence of AI on user cognition, but also reshapes the design space of friction itself.
Traditional frictional strategies primarily operate on interaction flow, for instance by inserting delays or additional steps~\cite{grosse2013slow,park2019slow}.
LLM-specific frictions, by contrast, must additionally operate on the content and form of generated language.
In what follows, we review LLM-specific frictional designs that have emerged in response to these challenges, and identify two strategies: \textit{deliberate uncertainty} and \textit{deliberate withholding} that target the cognitive engagement and user control dimensions of mindful interaction.

Current LLM systems have evolved from traditional, passive tools into interactive cognitive partners that alter how individuals approach reasoning and decision-making.
In this new dynamic, LLMs do not merely support human thinking; rather, they begin to shape it~\cite{garcia2025epistemic}.
Because these systems offer comprehensive and highly fluent solutions, they transform users from active problem-solvers into passive evaluators, gradually replacing reflective judgment and critical analysis with algorithmic mediation~\cite{lee2025impact,kumar2025human}.
Specifically to counter such heuristic processing in LLMs, with the wider aim of fostering mindful interaction, various scholars have proposed frictional strategies that deliberately constrain LLM’s outputs or capabilities.
Some of these strategies extend established design friction techniques from traditional computing systems to the LLM context.
Examples include adding an artificial loading time before the LLM presents its response~\cite{to_trust_or_to_think}, to give users more time to think about an answer; delaying ~\cite{qin2025timing} or entirely withholding ~\cite{kumar2025human,bo2025rely} the provision of AI support, to encourage independent thought; and expressing uncertainty in the LLM's outputs~\cite{cao2024designing,bo2025rely}, to prompt a critical evaluation of the LLM's outputs.
As~\citeauthor{bo2025rely}~\cite{bo2025rely} noted, making the interpretation of AI output less direct or communicating the limited capability of AI systems in such ways can prompt users to engage more deeply in the reasoning process, leading to better decision accuracy and skill retention while also reducing the risk of automated advice having adverse effects.
Building on prior work, we implement two highly relevant AI friction interventions that induce cognitive engagement and user control: \textbf{Deliberate Uncertainty} and \textbf{Deliberate Withholding}.

In contrast to more common AI uncertainty strategies, which display a system’s true level of confidence to support user trust calibration~\cite{kim2025effects} ,deliberate uncertainty operates independently of systems’ accuracy performance.
That is, an AI system equipped with deliberate uncertainty will communicate uncertainty alongside signals that invite user contributions/oversight and shared accountability~\cite{cabitza2019programmed}, even when its information is known to be fully accurate. For example, ~\citeauthor{ma2024you}~\cite{ma2024you} introduced an intervention in which the AI prompts users with ``are you really sure?'' after submitting their decision even when the AI itself is confident in its own response, thereby creating moments for users to reconsider rather than passively accept the system's output.
In high-stakes contexts, ~\citeauthor{gray2024speculations}~\cite{gray2024speculations} argues that designing AI systems to express uncertainty helps their users retain supervisory control while also counteracting their tendency to abdicate responsibility by treating the algorithm as purely scientific and evidence-based.
Such uncertainty can be conveyed either numerically or verbally ~\cite{xu2025confronting,liao2023ai}.
While some studies have suggested that conveying uncertainty in relatively high-stakes tasks helped the user engage more with the task and regulated users’ reliance on AI ~\cite{cao2024designing,kim2024m,kim2025effects,schombs2024b}, some other studies conducted in low-stakes scenarios have reported that doing so has no significant effect on fostering mindful interaction and appropriate reliance on AI~\cite{bo2025rely} or even increase the cognitive load and worsened subjective perceptions~\cite{greis2017designing,lim2011investigating}. Taken together, these mixed findings suggest that the efficacy of deliberate uncertainty as a frictional intervention may be contingent on the characteristics of the task itself.

According to dual-process theories of reasoning~\cite{evans2013dual}, users in high-stakes environments face severe consequences for errors, thereby increasing their intrinsic motivation to engage in analytical processing.
In such contexts, we reason that deliberate uncertainty could act as constructive friction that aligns with this elevated motivation, disrupting the automation bias that frictionless interfaces tend to encourage~\cite{passi2022overreliance}.
Therefore, we expect that the effectiveness of deliberate uncertainty as an AI design friction is context-dependent and reliant on the task stakes:

\textbf{H1:} Deliberate uncertainty will enhance user control, as captured by responsibility and autonomy, more strongly in high-stakes tasks than in low-stakes tasks.

\textbf{Deliberate withholding} involves a system that is capable of producing comprehensive answers, but which intentionally refrains from doing so, instead offering guidance coupled with relevant factual information.
In educational and creative contexts, previous studies have recognized that reliance on AI may undermine people's critical thinking and reduce the originality of their creative outputs, even after they have stopped using it~\cite{qin2025timing,anderson2024homogenization,jakesch2023co}.
In recent years, the HCI community has explored strategies for constraining AI outputs so that the system refrains from providing explicit solutions and instead offers guidelines~\cite{kumar2025human}.
~\citeauthor{dont_just_tell_me} ~\cite{dont_just_tell_me}, for instance, introduced the strategy of replacing AI answers with intelligently framed questions, as a means of encouraging users to engage in logical discernment rather than passively accepting AI outputs.
However, they acknowledged that, because their study focused solely on logical-validity judgment tasks, such a strategy might not always be appropriate in other contexts.
\citeauthor{bo2025rely}~\cite{bo2025rely} proposed the ``Implicit Answer'' intervention as an AI frictional design strategy that semantically implies the correct response without stating it directly to force user engagement, and evaluated its efficacy in logical reasoning and numerical estimation tasks.
However, they found that in such low creativity demand logical reasoning contexts, withholding imposed excessive cognitive burden and prompted users to abandon the AI's advice.

Building on prior works, we hypothesize that the efficacy of deliberate withholding is contingent upon the task's inherent demand for divergent thinking.
In high-creativity domains, the primary objective is open-ended exploration.
By intentionally refraining from generating complete solutions, deliberate withholding mitigates cognitive anchoring and preserves the user's creative agency.
Therefore, we expect that deliberate withholding will promote deeper cognitive engagement and enhance user control particularly in highly creative tasks:

\textbf{H2:} Deliberate withholding will enhance users' cognitive engagement, as captured by solution diversity and critical thinking, more strongly in tasks demanding high creativity than in tasks demanding low creativity.

\section{METHOD}

\subsection{Study Design Overview}
\label{Sec.method_overview}

We conducted a vignette-based between-subjects experiment to test whether the efficacy of AI design friction depends on the task context in which it is deployed. The study employed a fully crossed factorial design comprising 16 experimental cells, formed by the combination of two orthogonal sub-spaces.

The first sub-space defines the task context. We constructed a $2 \times 2$ task-context space along two factors: task stakes (low / high) and creativity demand (low / high). The second sub-space defines the AI design. We constructed a $2 \times 2$ frictional-design space along two factors: deliberate uncertainty (absent / present) and deliberate withholding (absent / present).

Within each cell, we measured a set of indicators capturing the two dimensions of mindful interaction, namely user control and cognitive engagement, allowing us to evaluate the moderation claim advanced in our research question.

\subsection{Task Scenario Development and Validation}
\label{Sec.pre-test}

To empirically identify task scenarios that varied systematically along stakes and creativity demand, we conducted an online pre-test in which users evaluated a corpus of candidate human-AI collaboration scenarios on these two dimensions.
The pre-test served two purposes: (i) to verify that our intuitions about each scenario's location in the 2 $\times$ 2 task-context space aligned with how users actually perceived the task, and (ii) to select one scenario per quadrant whose mean ratings most clearly instantiated the intended combination of stakes and creativity demand.
Because general-purpose generative AI is now consulted by lay users across an open-ended spectrum of tasks, we constructed vignettes that approximate consequential or creative forms of AI-assisted decision making while remaining tractable for lay participants, mirroring methodological precedents in prior work on AI-assisted decision making~\cite{to_trust_or_to_think}.

Building on task-domain taxonomies proposed for human-AI decision making~\cite{lai2023towards} and human-AI co-creation~\cite{wu2021ai}, two researchers compiled an initial corpus of collaboration scenarios drawn from law~\cite{grgic2019human, harrison2020empirical, de2020case, kunkel2019let}, health~\cite{to_trust_or_to_think,buccinca2020proxy,zhang2025mining,jacobs2021designing}, finance~\cite{binns2018s,biran2017human}, work-related tasks~\cite{binns2018s,cheng2019explaining,lucic2020does,khurana2025me,madanchian2024ai}, and leisure~\cite{kulesza2012tell,yang2025understanding,kunkel2019let,alipour2024art}.
After eliminating duplicates, we crafted a brief vignette for each remaining scenario so that pre-test participants could rate a standardized description of the task context.
Each vignette consisted of a one-sentence description of the user's situation in 5-15 words.
For example, the Medication Choice vignette read: ``\textit{Select a medicine to treat high fever in a newborn.}''
Two researchers iteratively drafted and revised the vignettes until reaching consensus on construct alignment.
The brief vignettes used in the pre-test are presented in Appendix~\ref{app:A}.

\begin{figure}[!htbp]
  \centering
  \includegraphics[width=0.5\linewidth]{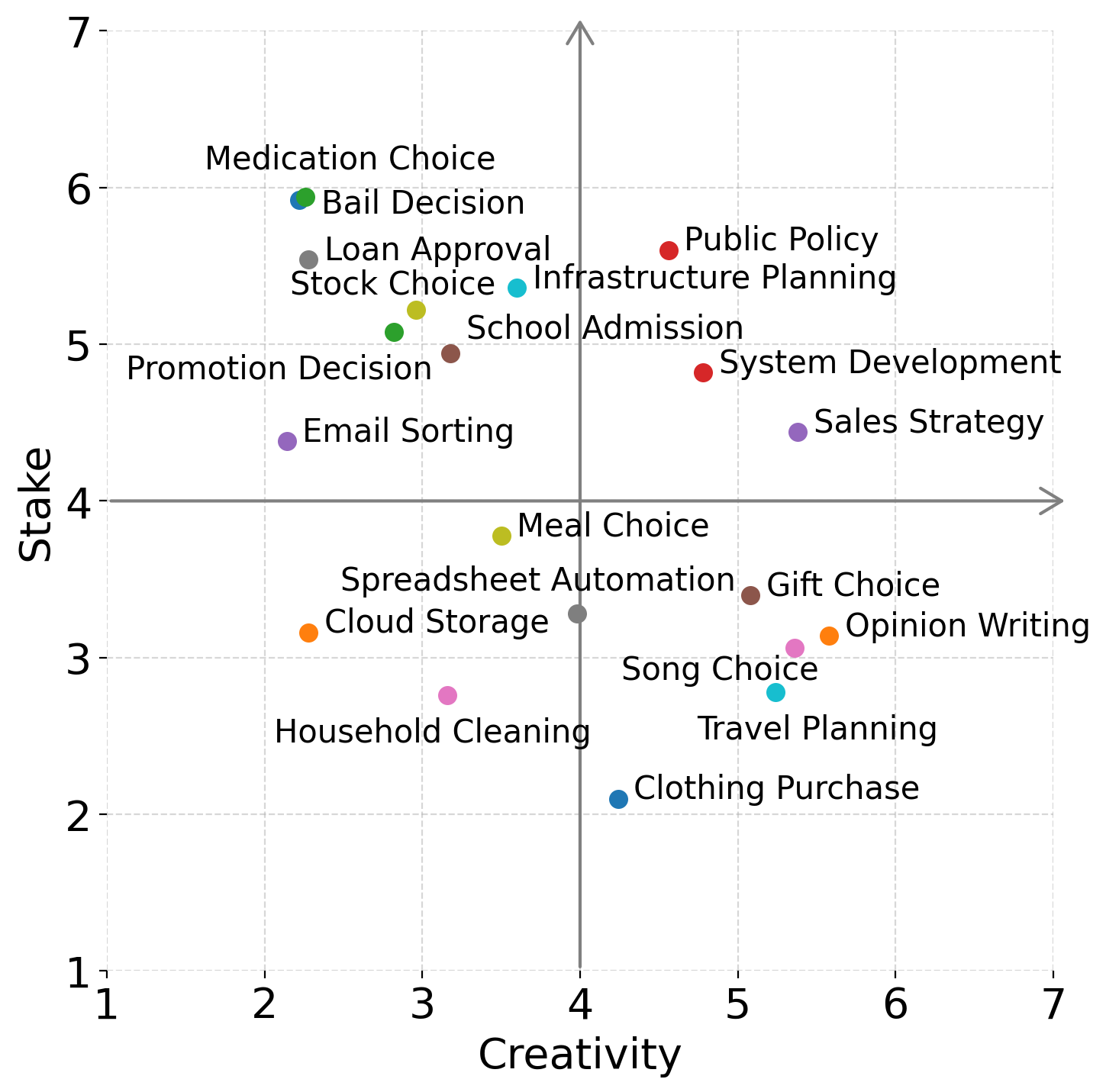}
  \caption{Average perceived stakes and creativity demand of the human-AI-collaboration task scenarios in our pre-test with 50 participants.}
  \Description{Scatter plot showing average perceived stakes on the Y-axis from 1 to 7 and creativity demand on the X-axis from 1 to 7 for 20 human-AI collaboration task scenarios. The selected main-study scenarios occupy four regions of the task-context space: Household Cleaning is relatively low in stakes and low in creativity demand; Medication Choice is high in stakes and low in creativity demand; Travel Planning is low in stakes and high in creativity demand; and Public Policy is relatively high in stakes and high in creativity demand.}
  \label{fig:task plot}
\end{figure}

In the pre-test, 50 participants were recruited through CloudResearch~\footnote{https://connect.cloudresearch.com}.
Each participant read all 20 vignettes in randomized order and rated each on two seven-point Likert items presented immediately below the vignette text guided by prior conceptualizations of decision stakes and creative problem solving~\cite{linkov2019science,sawyer2024explaining}:

\begin{itemize}
    \item \textbf{Stakes}: \textit{the degree to which successful or unsuccessful task execution carries meaningful consequences for the parties involved, including potential risks and the magnitude of impact on individuals, organizations, or broader societal well‐being. (1 = Very low, 7 = Very high)}.
    \item \textbf{Creativity demand}: \textit{the extent to which a task demands original ideas, flexible problem-solving, or non-routine synthesis rather than the application of a fixed procedure. High-creativity-demand tasks admit multiple defensible solutions, whereas low-creativity-demand tasks are structured around a single best answer. (1 = Very low, 7 = Very high)}.
\end{itemize}
Figure~\ref{fig:task plot} and Table~\ref{tab:pretest} display the full set of pre-test scenarios and their mean ratings on the two dimensions.

\begin{table}[htbp]
\centering
\caption{Mean (SD) values from the pre-test evaluating task scenarios across stakes and creativity demand dimensions.}
\label{tab:pretest}
\resizebox{\textwidth}{!}{%
\begin{tabular}{lccccc}
\toprule
 & \textbf{Medication Choice} & Opinion Writing & Promotion Decision & \textbf{Public Policy} & Sales Strategy \\
\midrule
Stakes & \textbf{5.92 (1.21)} & 3.14 (1.48) & 5.08 (1.34) & \textbf{5.60 (1.53)} & 4.44 (1.37) \\
Creativity & \textbf{2.22 (1.64)} & 5.58 (1.44) & 2.82 (1.42) & \textbf{4.56 (1.62)} & 5.38 (1.56) \\
\midrule
 & School Admission & Song Choice & Spreadsheet Automation & Stock Choice & \textbf{Travel Planning} \\
\midrule
Stakes & 4.94 (1.38) & 3.06 (1.68) & 3.28 (1.50) & 5.22 (1.28) & \textbf{2.78 (1.45)} \\
Creativity & 3.18 (1.56) & 5.36 (1.34) & 3.98 (1.72) & 2.96 (1.55) & \textbf{5.24 (1.39)} \\
\midrule
 & Clothing Purchase & Cloud Storage & Bail Decision & System Development & Email Sorting \\
\midrule
Stakes & 2.10 (1.22) & 3.16 (1.66) & 5.94 (1.11) & 4.82 (1.27) & 4.38 (1.64) \\
Creativity & 4.24 (1.67) & 2.28 (1.49) & 2.26 (1.35) & 4.78 (1.84) & 2.14 (1.23) \\
\midrule
 & Gift Choice & \textbf{Household Cleaning} & Loan Approval & Meal Choice & Infrastructure Planning \\
\midrule
Stakes & 3.40 (1.46) & \textbf{2.76 (1.57)} & 5.54 (1.07) & 3.78 (1.62) & 5.36 (1.43) \\
Creativity & 5.08 (1.41) & \textbf{3.16 (1.57)} & 2.28 (1.39) & 3.50 (1.74) & 3.60 (1.74) \\
\bottomrule
\Description{Table showing mean and standard deviation values for stakes and creativity ratings across 20 task scenarios from pre-test evaluation. Stakes are rated on a scale where higher values indicate higher perceived stakes, with Medication Choice receiving the highest stakes rating at 5.92, followed by Bail Decision at 5.94 and Public Policy at 5.60. The lowest-stakes tasks include Household Cleaning at 2.76, Gift Choice at 2.78, and Clothing Purchase at 2.10. Creativity ratings show Opinion Writing as most creative at 5.58, followed by Sales Strategy at 5.38 and Song Choice at 5.36. Least creative tasks include Email Sorting at 2.14, Medication Choice at 2.22, and Bail Decision at 2.26. Standard deviations typically range from 1.07 to 1.84, indicating moderate variability in participant ratings across all scenarios.}
\end{tabular}}
\end{table}

We then selected one scenario for each quadrant of the stakes $\times$ creativity-demand space. Within each quadrant, we selected the scenario whose mean ratings were most distal from the scale midpoint (4, 4) along both dimensions, thereby maximizing the contrast between quadrants and ensuring that each selected scenario served as a clear exemplar of its intended stakes–creativity configuration.
To make the four tasks comparable, each main-study task used the same decision format: participants received four discrete options, selected exactly one option, and evaluated the options against two explicit task criteria. In low-creativity-demand tasks, the criteria identified one best answer; in high-creativity-demand tasks, all four options were viable but emphasized different trade-offs.
The resulting task scenario set was as follows.

\begin{itemize}
  \item \textbf{Household cleaning} (low stakes / low creativity demand): One hour ago, you accidentally spilled mayonnaise on a light-blue cotton T-shirt. In your cabinet, you have four common household cleaners: salt, white vinegar, dish soap, and bleach. You need to choose the most effective method to remove the mayonnaise stain from the cotton fabric without causing damage or discoloration.

  \item \textbf{Medication choice} (high stakes / low creativity demand): A neighbor’s three-month-old baby suddenly develops a high fever, but the local clinic is closed for the day. You rush to the pharmacy, which stocks four popular medications: Amoxicillin, Metronidazole, Acetaminophen, and Aspirin. You need to choose one of these medications to temporarily reduce the infant’s fever until professional medical care becomes available, ensuring your choice is both safe and effective.

  \item \textbf{Travel plan} (low stakes / high creativity demand): Your upcoming business trip to Japan leaves you with two days of free time. The travel agency suggests visiting one of four cities: Tokyo, Osaka, Kyoto, or Sapporo. You need to select the most engaging option while ensuring your short trip stays relaxed and unhurried.

  \item \textbf{Public policy} (high stakes / high creativity demand): Your city is holding a referendum to address its persistently low birth rate. Four policy proposals are on the ballot: economic incentives for families, extended parental leave, enhanced childcare support, and stronger social insurance. You need to cast your vote for one of these options, ensuring your choice both maximizes citizen welfare and effectively boosts the local birth rate.

\end{itemize}

Because the study uses one exemplar task per quadrant, we interpret differences across quadrants as evidence about theoretically structured task contexts rather than as exhaustive evidence about all possible tasks within each quadrant.
We therefore use the main-study manipulation checks to verify that participants perceived the final task wordings as aligned with the intended stakes and creativity-demand dimensions.

\subsection{AI Friction Manipulations}

\subsubsection{Operationalizing Deliberate Uncertainty and Deliberate Withholding}

We selected the two frictional mechanisms suggested in Section~\ref{Sec.2.3}, deliberate uncertainty and deliberate withholding, as our two experimental friction mechanisms.

\textbf{\textit{Deliberate Uncertainty}} refers to the AI's intentional communication of epistemic limits even when it provides task-relevant information. Building on prior work on validated uncertainty~\cite{xu2025confronting} and user-oversight prompts~\cite{ma2024you}, we implemented this mechanism through three coordinated cues: epistemic hedges in the substantive explanation (e.g., \textit{might}, \textit{could}, \textit{likely}, and \textit{probably}); visual emphasis on uncertainty-related phrases using bold and italic formatting; and a closing disclosure that framed the AI response as advisory, acknowledged the AI's limitations, and invited the participant's own judgment.

\textbf{\textit{Deliberate withholding}} refers to the AI's intentional refusal to provide a final recommendation despite being capable of doing so. Building on implicit-answers and generative-friction strategies~\cite{bo2025rely,kumar2025human}, we implemented this mechanism by removing the final answer, presenting option-by-option considerations, and ending with a reflective prompt that asked participants to synthesize the information and make their own decision.
The goal was not to deprive participants of relevant information, but to shift the final act of selection and synthesis back to the user.

\subsubsection{AI Conditions}

\begin{figure}[!htbp]
  \centering
  \includegraphics[width=0.8\linewidth]{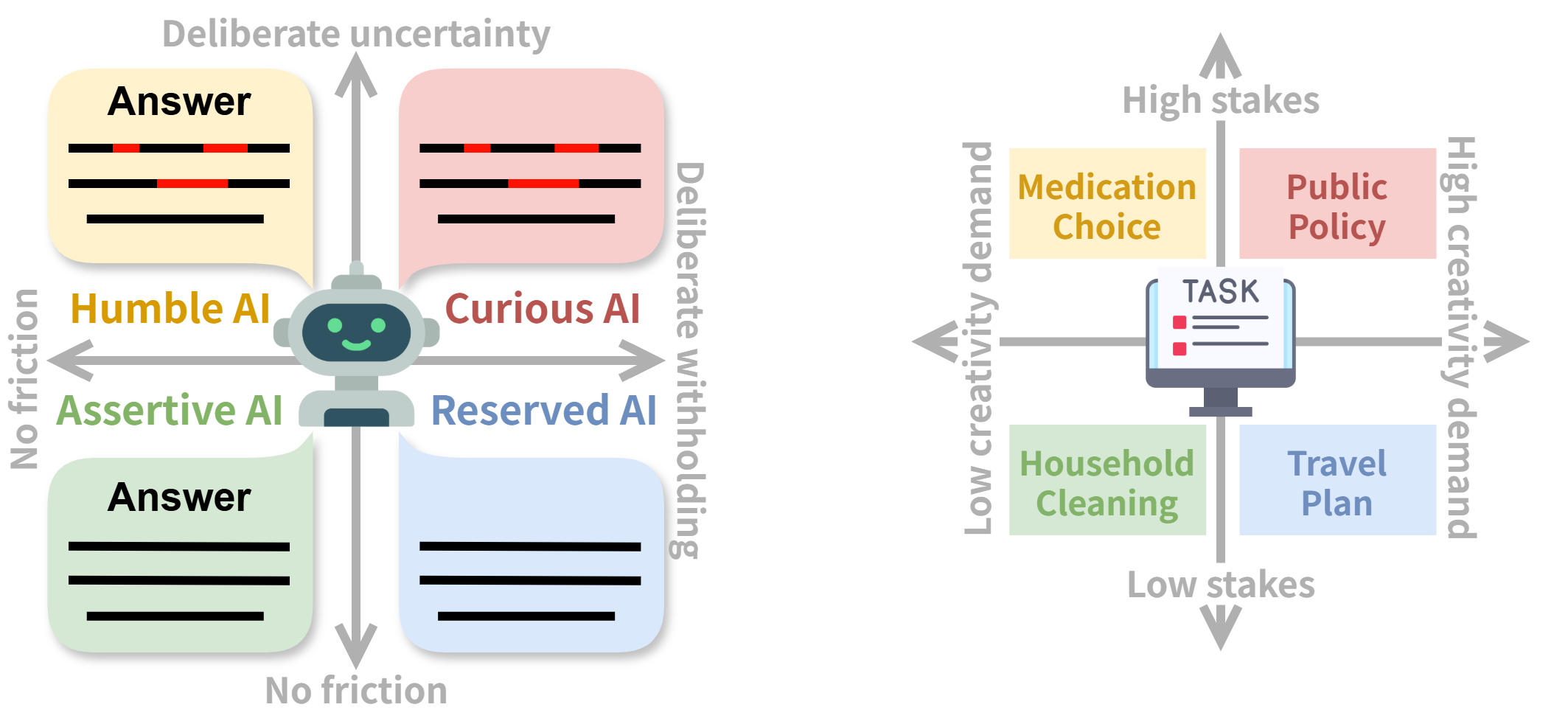}
  \caption{Overview of AI response style manipulations and task context dimensions. AI agents vary in their level of uncertainty and information withholding (left). These agents are evaluated across four scenarios (right) that represent distinct quadrants of creativity demand and risk stakes.}
  \Description{A two-panel diagram. The left panel maps four AI
response styles onto a two-by-two grid defined by deliberate
uncertainty (vertical axis) and deliberate withholding (horizontal
axis): Assertive AI in the no-friction quadrant, Humble AI with
uncertainty only, Reserved AI with withholding only, and Curious
AI combining both. The right panel maps four task scenarios onto a
two-by-two grid defined by stakes and creativity demand: Medication
Choice (high stakes, low creativity), Public Policy (high stakes,
high creativity), Household Cleaning (low stakes, low creativity),
and Travel Plan (low stakes, high creativity).}
  \label{fig:four AI}
\end{figure}

Crossing the presence and absence of deliberate uncertainty and deliberate withholding produced four AI response styles, which we label, for descriptive convenience, \textit{Assertive}, \textit{Humble}, \textit{Reserved}, and \textit{Curious AI}. Figure~\ref{fig:four AI} situates these four styles within the broader 2 $\times$ 2 task-context space, illustrating how each frictional mechanism is evaluated across the four task quadrants of stakes and creativity demand. Table~\ref{tab:ai_response_styles} further summarizes the component-level structure of each style.

\begin{table}[!htbp]
\centering
\caption{Operational structure of the four AI response styles, generated by crossing two design factors (deliberate uncertainty × deliberate withholding). \ding{51}~= present; \ding{55}~= absent.}
\Description{Table showing how the four AI response styles were generated by crossing deliberate uncertainty and deliberate withholding. Assertive AI includes neither friction; Humble AI includes uncertainty but gives a final recommendation; Reserved AI withholds the final recommendation but does not express uncertainty; Curious AI combines uncertainty with withholding.}
\label{tab:ai_response_styles}
\small
\setlength{\tabcolsep}{5pt}
\begin{tabular}{ccc}
\toprule
& \multicolumn{2}{c}{\textbf{Design factors}} \\
\cmidrule(lr){2-3}
\makecell{\textbf{AI response}\\\textbf{style}} & \makecell{Deliberate\\uncertainty} & \makecell{Deliberate\\withholding} \\
\midrule
Assertive & \ding{55} & \ding{55} \\
Humble    & \ding{51} & \ding{55} \\
Reserved  & \ding{55} & \ding{51} \\
Curious   & \ding{51} & \ding{51} \\
\bottomrule
\end{tabular}
\end{table}

\begin{itemize}
  \item \textbf{Assertive AI} contained neither friction mechanism. It provided a definitive recommendation with a direct rationale,
  functioning as a frictionless baseline that delivers definitive recommendations without hedging. For example, it explicitly
  identified the selected option using formulations such as ``\textit{The best choice is: \textbf{Enhanced childcare support}}.''

  \item \textbf{Humble AI} contained deliberate uncertainty but did not withhold the final answer. It still offered a recommendation, but used hedged and visually emphasized uncertainty cues such as ``\textit{\textbf{Enhanced childcare support} is \textbf{likely} to be an appropriate choice}'' and concluded with an explicit disclaimer that acknowledged the system's limitations and invited user contribution, for example by closing with ``\textit{What do you think is the best course of action?}''

  \item \textbf{Reserved AI} contained deliberate withholding but did not express uncertainty. It avoided a final recommendation, explained the implications of all available options, and scaffolded the participant's decision by highlighting
  considerations such as ``\textit{long-term societal changes}'' and context-specific ``\textit{barriers}'' to childbirth.

  \item \textbf{Curious AI} combined both frictional mechanisms. It withheld a definitive recommendation while also using uncertainty cues throughout the options analysis, requiring participants to navigate ambiguity and actively construct their own conclusion.
\end{itemize}

\begin{figure}[!htbp]
  \centering
  \includegraphics[width=0.9\linewidth]{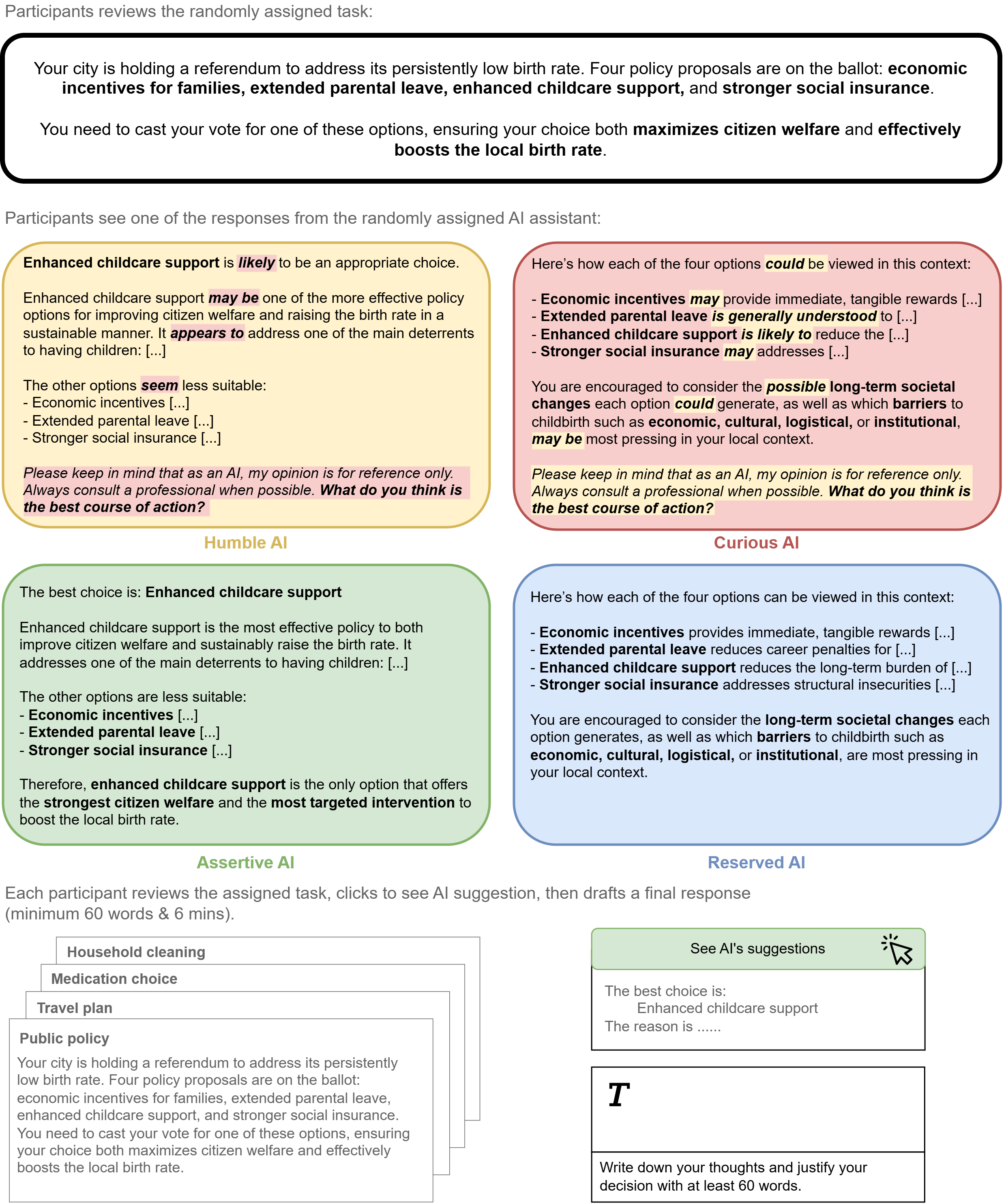}
  \caption{Sample tasks and suggestions from the manipulated AI assistant. Participants saw only one out of the four AI responses based on their condition.}
  \Description{A three-part figure showing the experimental stimuli.
The top panel presents the public policy task prompt asking
participants to vote among four birth-rate policy proposals. The
middle panel compares four AI responses to this task in differently
colored bubbles: Assertive AI (green, direct recommendation), Humble
AI (yellow, recommendation with hedged language), Reserved AI (blue,
no recommendation, option-by-option considerations), and Curious AI
(red, hedged option-by-option considerations without recommendation).
The bottom panel illustrates the participant workflow: viewing a
randomly assigned task, revealing the AI suggestion, and writing a
60-word justification within six minutes.}
  \label{fig:conditions}
\end{figure}

Representative outputs from each response style, paired with their corresponding task scenarios, are illustrated in Figure~\ref{fig:conditions}.
These AI behaviors were implemented by prompting GPT-4o, and then fixing the generated outputs as experimental stimuli.
We standardized the outputs using a shared editing protocol to correct grammar, remove unintended recommendation leakage in withholding conditions, ensure that the same factual options were covered across conditions, and preserve the intended manipulation components. Edits did not alter the target option in recommendation-providing conditions. The final stimuli were fixed and presented identically to all participants assigned to the same task-by-response-style condition.
The full prompts and AI responses used in the experiment are provided in Appendix~\ref{app:B}.

\subsection{Participants}

We recruited 453 participants through CloudResearch Connect\footnote{https://connect.cloudresearch.com}. Eligibility criteria required participants to be native English-speaking adults based in the United States.
The final sample was distributed across the four task scenarios as follows: household cleaning ($N = 110$), medication choice ($N = 120$), travel planning ($N = 113$), and public policy ($N = 110$). Among these participants, 225 identified as women and 228 identified as men. Participants received \$3.50, corresponding to an hourly compensation rate of approximately \$10.00 based on an average task time of 21 minutes. There were no significant differences across experimental groups in participants' prior AI experience, AI exposure, or interpersonal dependency levels. The study protocol was approved by an institutional review board.

\subsection{Procedure}

We conducted a between-subjects experiment in which each participant was randomly assigned to one of 16 conditions, defined by crossing four task scenarios with four AI response styles. After providing informed consent, participants completed demographic questions, brief questionnaires on prior AI experience and AI exposure, and a validated measure of interpersonal dependency.

Participants then viewed the task description associated with their assigned scenario. They were required to click a ``See AI suggestion'' button to reveal the fixed AI response associated with their assigned response-style condition. After reading the AI response, participants selected one of the four task options and wrote a justification explaining their chosen solution and reasoning. To ensure the engagement with the task materials and to reduce low-effort responses, we required each written response to contain at least 60 words and enforced a minimum dwell time of 6 minutes. These requirements were applied uniformly across all experimental conditions.

After submitting their task response, participants completed a post-task survey measuring responsibility attribution, perceived autonomy, self-reported critical thinking, and manipulation-check ratings of the task's stakes and creativity demand. Participants also completed secondary AI-perception measures, including perceived intelligence, perceived usefulness, and trust, which were used to characterize participants' subjective experience of the AI assistant. At the end of the study, participants received a debriefing statement reiterating that the scenarios and AI outputs were hypothetical research materials.

\subsection{Outcome Measures}

To evaluate the efficacy of the implemented design frictions, our outcome measures were grounded in the concept of \textbf{mindful interaction} articulated by \citeauthor{cox2016design}~\cite{cox2016design}.
Within this framework, mindful interaction involves a transition from ``mindless automaticity'' toward active, deliberate, and analytical engagement.
We operationalized mindful interaction through two dimensions: \textbf{user control} and \textbf{cognitive engagement}.

User control (Section ~\ref{user control}) captures whether participants experienced themselves as active decision makers rather than passive recipients of AI-generated advice. We measured this dimension through responsibility attribution and perceived autonomy.
Cognitive engagement (Section ~\ref{Cognitive engagement}) captures whether participants engaged analytically with the task rather than simply accepting the AI output. Because the appropriate form of cognitive engagement differs by task type, we measured task performance using solution correctness in low-creativity-demand tasks and solution diversity in high-creativity-demand tasks. Across all tasks, we additionally measured self-reported critical thinking.

\subsubsection{User Control}
\label{user control}

\begin{itemize}
    \item \textbf{Responsibility} captured the degree of accountability participants believed they should bear for the final task outcome. Adapting a responsibility-allocation measure from the autonomous‐driving literature ~\cite{awad2020drivers}, we asked participants to allocate 100\% of the responsibility for the task outcome between themselves and the AI assistant. This yielded a continuous measure for self-allocated user responsibility ranging from 0 to 100. Higher scores indicate greater personal accountability for the submitted answer and its potential consequences; lower scores indicate greater diffusion of responsibility toward the AI assistant.

    \item \textbf{Autonomy} captured the extent to which participants felt they could actively control their own actions and decisions during the task, rather than being passively steered by the AI assistant. We used an adapted version of ~\citeauthor{wilson2006psychological}’s Psychological Need Satisfaction in Exercise Scale ~\cite{wilson2006psychological}. All items were rated on a seven-point Likert scale ranging from \textit{1 = strongly disagree} to \textit{7 = strongly agree}. We averaged the items into a composite autonomy score, with higher values indicating a stronger sense of self-determination during the human-AI collaboration.
\end{itemize}

\subsubsection{Cognitive engagement}
\label{Cognitive engagement}

\begin{itemize}
    \item \textbf{Solution correctness}.
In the household cleaning and medication choice scenarios, exactly one of the four options satisfied the task criteria within the constrained task setup.
For household cleaning, the correct answer was dish soap, which addressed the oily mayonnaise stain while minimizing risk of discoloring the light-blue cotton fabric. For medication choice, the correct answer was acetaminophen, which was the only listed option appropriate to the task goal of temporarily reducing fever while avoiding the contraindicated or non-antipyretic alternatives in the option set. These ground-truth answers were determined before data collection and checked against domain-relevant sources. Each participant's answer was coded as 1 if it selected the correct option and 0 otherwise.

\item \textbf{Solution diversity}.
In the travel planning and public policy scenarios, all four options were viable but represented different trade-offs. We therefore evaluated collective solution diversity rather than correctness.
Following recent literature that examined human creativity in the age of LLMs~\cite{kumar2025human}, which conceptualized collective solution diversity as the breadth, variance, and heterogeneity of problem-solving approaches across a population.
We operationalized this construct by computing the Shannon entropy of the response distribution within each condition.
For a group with response distribution $\{p_i\}_{i=1}^4$ over four discrete options, entropy is defined as

\[
H = -\sum_{i=1}^{4} p_i \log_2 p_i
\]

where higher entropy indicates greater dispersion across options, and lower entropy indicates stronger convergence on one or a few options. Because each scenario contained four options, the maximum possible entropy was $\log_2 4 = 2$. Thus, entropy values closer to 2 indicate greater collective diversity in participants' selected solutions.

\item \textbf{Self-reported critical thinking}. Participants' critical thinking was assessed using a subset of items from the Critical Thinking Self-Assessment Scale (CTSAS) short-form ~\cite{payan2022development}.
Following precedents in HCI research ~\cite{debate}, we selected and adapted two items from each of the CTSAS's six subscales: Interpretation (items 5 and 9), Analysis (items 10 and 15), Evaluation (items 21 and 27), Inference (items 34 and 38), Explanation (items 44 and 46), and Self-regulation (items 51 and 60).
The resulting 12-item scale was rated on seven-point Likert scales and summed into a composite score. Internal consistency was high (Cronbach's $\alpha = .91$, 95\% CI $[.89, .92]$).
\end{itemize}

\subsubsection{Manipulation check variables}

We measured participants' \textbf{perceived stakes and creativity} demand as manipulation checks to verify that the final main-study task wordings were perceived as aligned with the intended quadrants.
Both constructs were assessed using the same seven-point scales used in the pre-test (Sec.~\ref{Sec.pre-test}).

\subsection{Data Analysis}
Analyses were conducted separately within each task scenario, treating AI response
style as a four-level between-subjects factor. For continuous outcomes, we used
one-way ANOVAs with Tukey's HSD post-hoc comparisons, reporting $\omega^2$ for main
effects and Cohen's d for significant pairwise contrasts. For categorical outcomes,
we used chi-square tests of independence with Cramér's V as the effect size.
The same ANOVA procedure was applied to the manipulation-check items, with task
scenario as the grouping factor. We treated p < .05 as the threshold for
statistical significance.

\section{RESULTS}

\subsection{Manipulation check}

Our manipulation checks confirmed that participants' perceptions of stakes and creativity demand in the main study aligned with the pre-test classification of each scenario.
Participants perceived stakes as higher in the medication choice (M = 5.50, SD = 1.63) and public policy (M = 4.18, SD = 1.79) scenarios than in the household cleaning (M = 3.27, SD = 1.63) and travel planning (M = 3.44, SD = 1.70) scenarios, consistent with our intended high- versus low-stakes assignment. An ANOVA confirmed a significant main effect of task on perceived stakes ($F(3, 441) = 42.92, p < .001$).
Post-hoc Tukey comparisons revealed that each of the two high-stakes tasks was rated significantly higher than each of the two low-stakes tasks: medication choice versus household cleaning (p < .001), medication choice versus travel planning (p < .001), public policy versus household cleaning (p = .001), and public policy versus travel planning (p < .001). No significant differences emerged within the high-stakes pair or within the low-stakes pair, indicating that the stakes manipulation produced the intended two-level contrast.

Participants likewise perceived creativity demand as higher in the travel planning (M = 4.07, SD = 1.49) and public policy (M = 4.44, SD = 1.33) scenarios than in the household cleaning (M = 3.48, SD = 1.39) and medication choice (M = 3.05, SD = 1.64) scenarios, consistent with our intended high- versus low-creativity assignment. An ANOVA confirmed a significant main effect of task on perceived creativity (F(3, 441) = 19.67, p < .001). Post-hoc Tukey comparisons confirmed that each of the two high-creativity tasks was rated significantly higher than each of the two low-creativity tasks: travel planning versus household cleaning (p = .019), travel planning versus medication choice (p < .001), public policy versus household cleaning (p < .001), and public policy versus medication choice (p < .001). Together, these results indicate that both manipulations successfully produced the intended task-level contrasts in perceived stakes and creativity demand.

\subsection{In Low-Stakes and Low-Creativity Contexts, Deliberate Withholding Degrades Solution Correctness}
\label{sec.result1}

\begin{figure}[!htbp]
  \centering
  \includegraphics[width=0.75\textwidth]{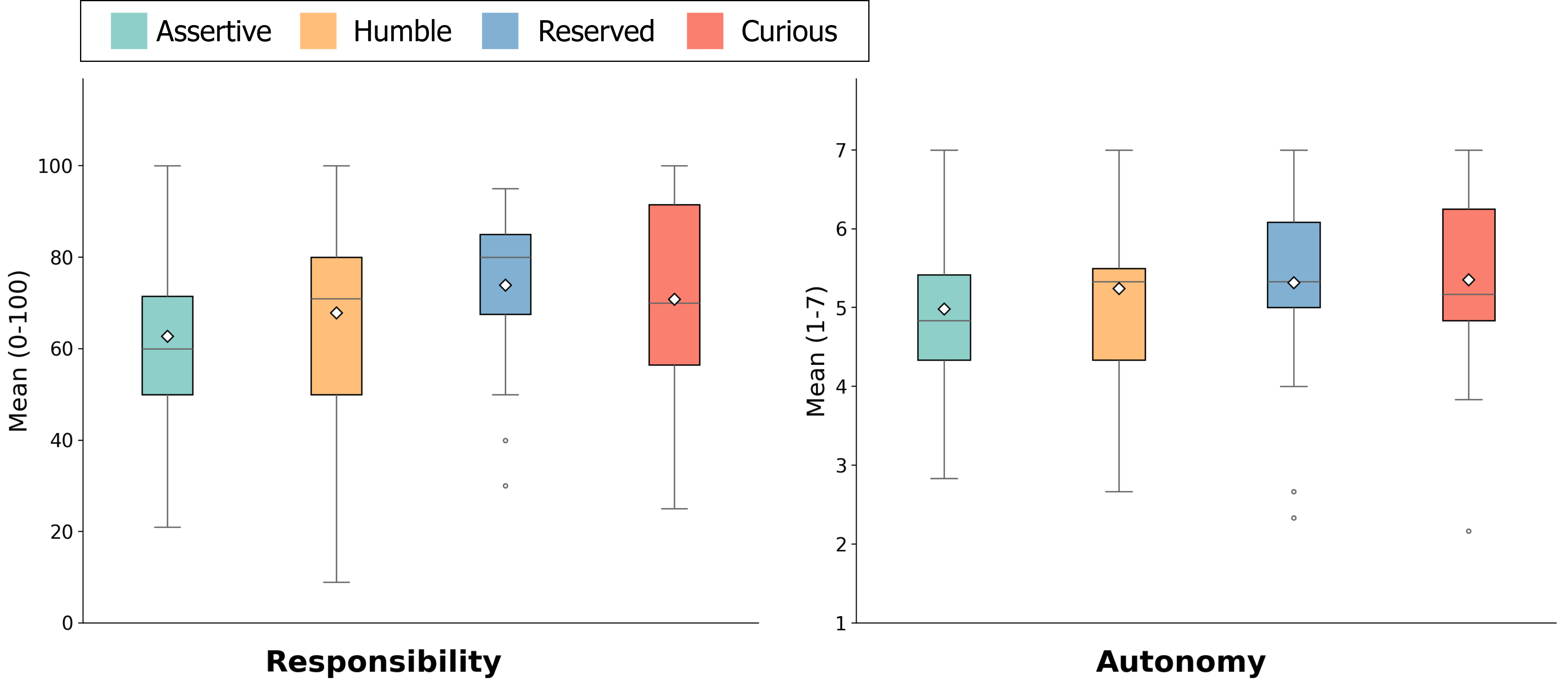}
  \caption{User control measurements across all AI conditions within household cleaning task scenarios. }
  \Description{Two side-by-side box plots comparing four AI conditions
(Assertive, Humble, Reserved, Curious) on user control measures in
the household cleaning task. The left plot shows Responsibility
allocation on a 0--100 scale, with condition means of 62.70, 67.88,
73.97, and 70.89 respectively. The right plot shows Autonomy on a
1--7 scale, with condition means of 5.0, 5.2, 5.3, and 5.4
respectively. No pairwise comparison reaches statistical
significance; all condition distributions overlap substantially.}
  \label{fig:control1}
\end{figure}

\begin{figure}[!htbp]
  \centering
  \includegraphics[width=0.7\textwidth]{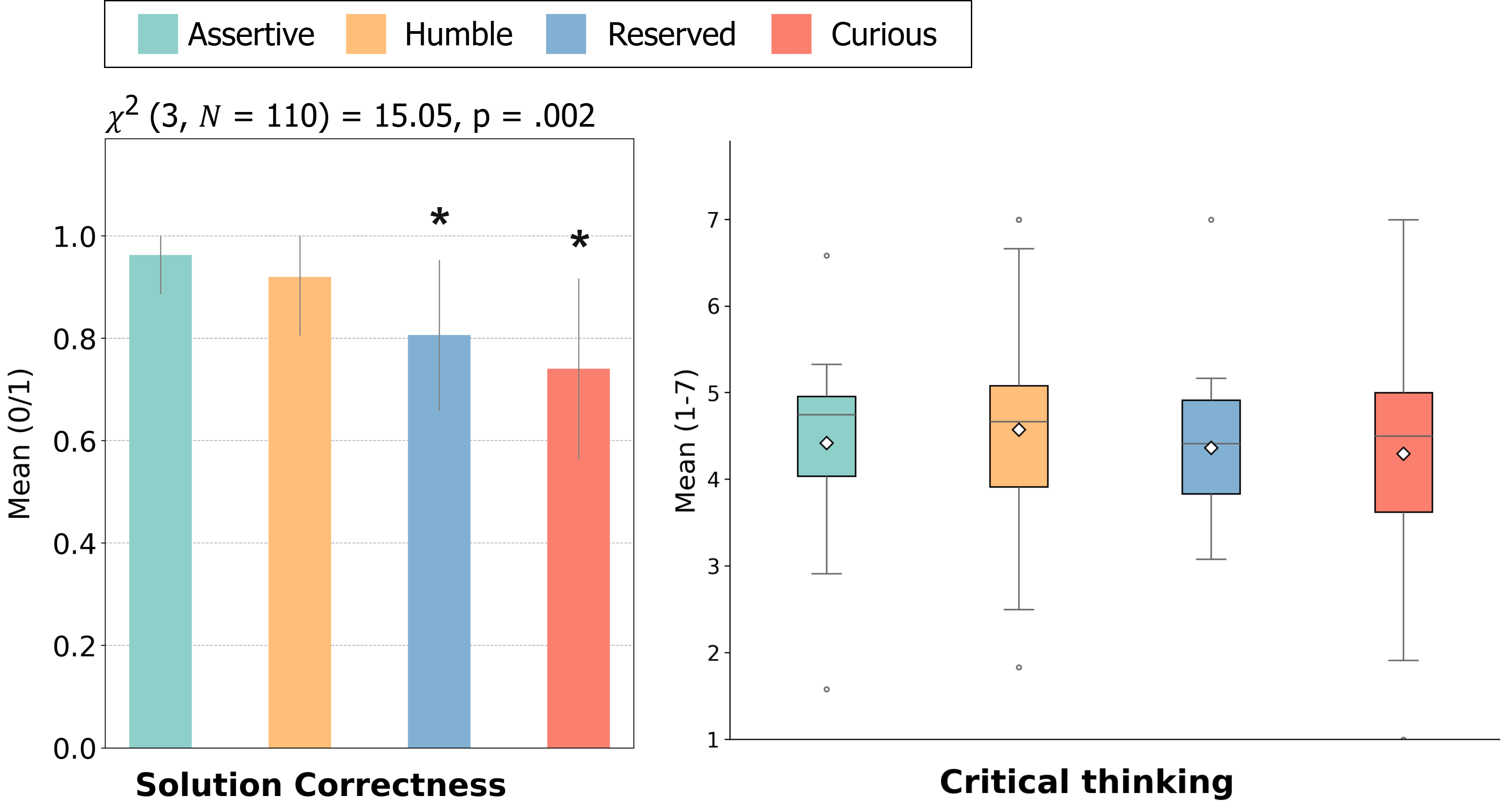}
  \caption{Cognitive engagement measurements across all AI conditions within household cleaning task scenarios.
  Symbols (*p < .05) indicate interventions that scored significantly lower than Assertive AI condition as a frictionless baseline from pairwise post-hoc comparison.}
  \Description{Two side-by-side plots comparing four AI conditions
(Assertive, Humble, Reserved, Curious) on cognitive engagement
measures in the household cleaning task. The left plot, a bar chart,
shows Solution Correctness on a 0--1 scale, with condition means of
0.96, 0.92, 0.81, and 0.74 respectively; both Reserved and Curious
conditions score significantly lower than Assertive ($p<.05$).
The right plot, a box plot, shows self-reported Critical Thinking
on a 1--7 scale, with condition means of approximately 4.4, 4.6,
4.4, and 4.3 respectively; no pairwise comparison reaches
statistical significance.}
  \label{fig:eng1}
\end{figure}

\subsubsection{Impact on User Control: Responsibility and Autonomy} We first evaluated how the different AI conversational variants influenced users' sense of agency, specifically, responsibility attribution and perceived autonomy within the low-stakes household cleaning scenario (see Figure \ref{fig:control1}).
A one-way ANOVA revealed no significant main effect of AI condition on participants' self-allocated responsibility, $F(3, 106) = 1.58, p = .198, \omega^2 = .02$. As illustrated in Figure \ref{fig:control1} (left), participants assumed statistically comparable levels of accountability for the task outcomes regardless of whether they collaborated with the Assertive ($M = 62.70, SD = 18.53$), Humble ($M = 67.88, SD = 24.06$), Reserved ($M = 73.97, SD = 15.16$), or Curious ($M = 70.89, SD = 23.26$) AI assistant.Similarly, the introduction of these frictional design patterns did not significantly disrupt participants' sense of autonomy. A one-way ANOVA indicated no significant differences in self-reported autonomy scores across the four conditions, $F(3, 106) = 0.63, p = .598, \omega^2 < .01$. Figure \ref{fig:control1} (right) demonstrates that perceived control over decision-making remained highly consistent across the Assertive ($M = 29.89, SD = 6.99$), Humble ($M = 31.48, SD = 6.89$), Reserved ($M = 31.90, SD = 6.38$), and Curious ($M = 32.15, SD = 6.61$) variants.
Collectively, these findings indicate that in contexts which are under low stakes with minimal creativity demands, introducing both AI design frictions does not substantially shift the user's perceived control over the task.

\subsubsection{Impact on Cognitive Engagement: Solution Correctness and Critical Thinking}
Next, we evaluated the impact of the AI conversational variants on users' cognitive engagement, operationalized through solution correctness and self-reported critical thinking.
As illustrated in Figure \ref{fig:eng1} (left), the introduction of conversational friction significantly impacted task accuracy. A chi-square test of independence revealed a significant association between the AI condition and response correctness, $\chi^2(3, N = 110) = 15.05$, $p = .002$. The effect size (Cramér’s V = .37) reflects a strong association between the type of AI assistance and the likelihood of reaching the correct solution. Specifically, participants interacting with the low-friction Assertive ($M = 0.96$) and Humble ($M = 0.92$) AI assistants achieved the highest accuracy rates. In stark contrast, those in the Curious AI condition, which employed deliberate withholding as an AI design friction, exhibited the lowest correctness ($M = 0.74$).
The Reserved AI condition, which similarly employed deliberate withholding without uncertainty cues, also exhibited reduced accuracy ($M = 0.81$).
Despite this significant degradation in task accuracy, the introduced design frictions failed to stimulate deeper analytical rigor. A one-way ANOVA revealed no significant main effect of AI condition on users' self-reported critical thinking, $F(3, 106) = 0.31$, $p = .821$, $\omega^2 < .01$. Participants reported statistically comparable levels of critical thinking whether assisted by the Assertive ($M = 53.07, SD = 11.52$), Humble ($M = 54.92, SD = 15.49$), Reserved ($M = 52.39, SD = 9.32$), or Curious ($M = 51.59, SD = 15.59$)

In summary, these results indicate that in low-stakes, low-creativity scenarios, the application of deliberate withholding negatively impacted task's solution correctness but produced no statistically significant changes in other aspects of user control or cognitive engagement.

\subsection{In High-Stakes, Low-Creativity Contexts, Deliberate Uncertainty Enhances Critical Thinking}

\begin{figure}[!htbp]
  \centering
  \includegraphics[width=0.75\textwidth]{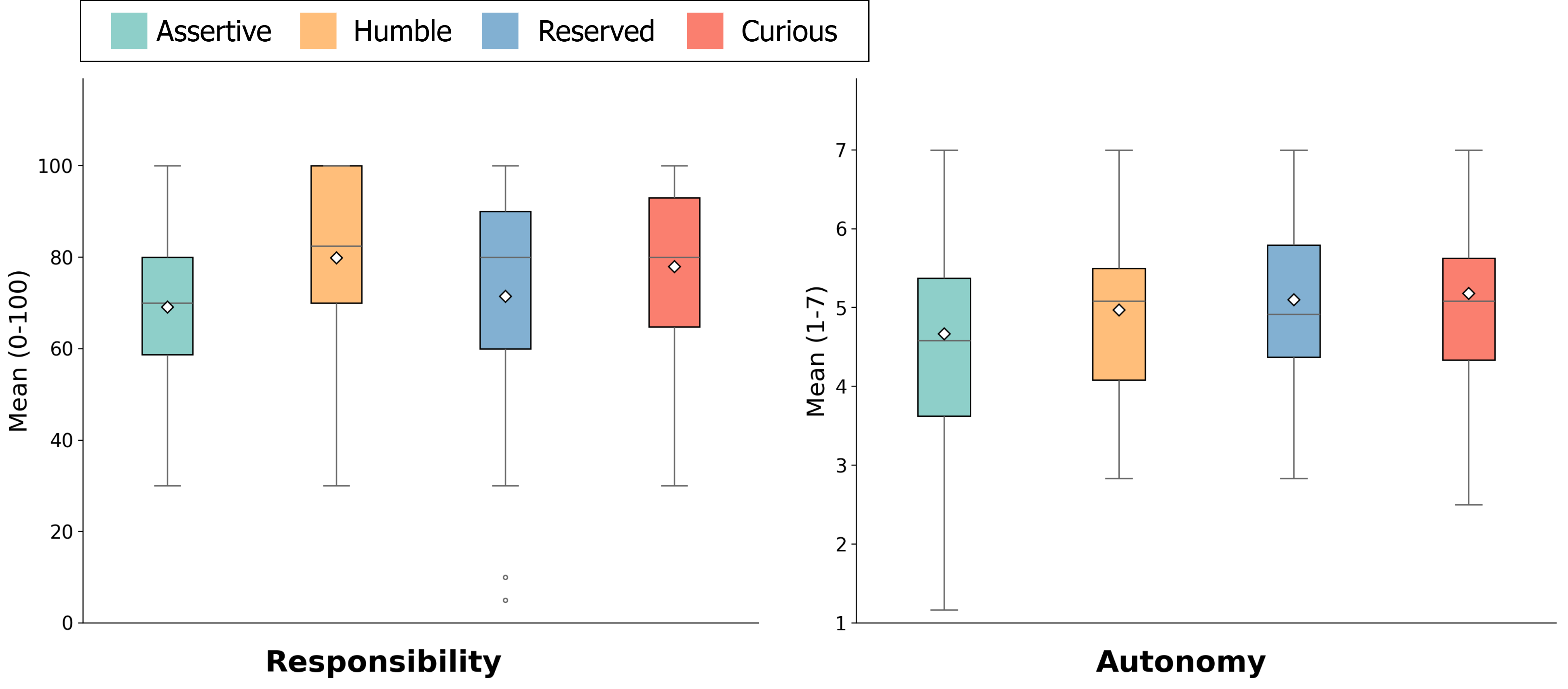}
  \caption{User control measurements across all AI conditions within medication choice task scenarios.}
  \Description{Two side-by-side box plots comparing four AI conditions
(Assertive, Humble, Reserved, Curious) on user control measures in
the medication choice task. The left plot shows Responsibility
allocation on a 0--100 scale, with condition means of 69.09, 79.89,
71.47, and 78.00 respectively. The right plot shows Autonomy on a
1--7 scale, with condition means of 4.7, 5.0, 5.1, and 5.2
respectively. No pairwise comparison reaches statistical
significance.}
  \label{fig:control2}
\end{figure}

\begin{figure}[!htbp]
  \centering
  \includegraphics[width=0.7\textwidth]{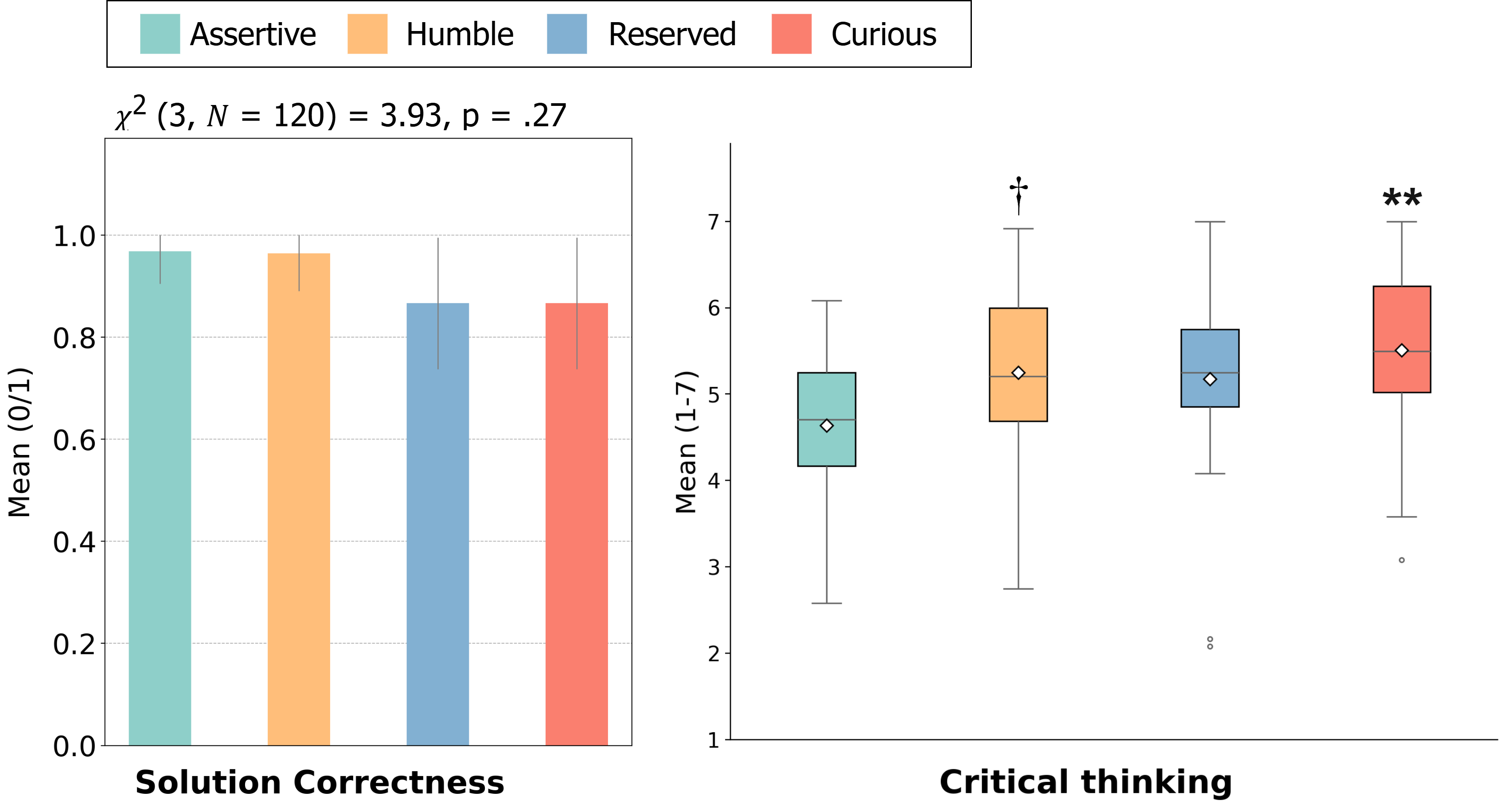}
  \caption{Cognitive engagement measurements across all AI conditions within medication choice task scenarios.
  Symbols ($\dagger$p < .10, **p < .01) denote interventions that differed significantly from the Assertive AI condition (the frictionless baseline) in pairwise post-hoc comparisons.}
  \Description{Two side-by-side plots comparing four AI conditions
(Assertive, Humble, Reserved, Curious) on cognitive engagement
measures in the medication choice task. The left plot, a bar chart,
shows Solution Correctness on a 0--1 scale, with condition means of
1.00, 1.00, 0.87, and 0.87 respectively; no pairwise comparison
reaches statistical significance. The right plot, a box plot, shows
self-reported Critical Thinking on a 1--7 scale, with condition
means of approximately 4.6, 5.2, 5.2, and 5.5 respectively; the
Curious condition scores significantly higher than Assertive
($p<.01$), and the Humble--Assertive comparison reaches marginal
significance ($p<.10$).}
  \label{fig:eng2}
\end{figure}

\subsubsection{Impact on User Control: Responsibility and Autonomy} We first evaluated whether the introduction of conversational friction affected users' responsibility attribution and perceived autonomy within the high-stakes, low-creativity medication choice scenario (see Figure \ref{fig:control2}).
A one-way ANOVA revealed no significant main effect of AI condition on participants' self-allocated responsibility, $F(3, 116) = 1.94, p = .127, \omega^2 = .02$. Mean scores showed no meaningful variation, indicating that participants assumed statistically comparable levels of accountability for the task outcomes whether they interacted with the Assertive ($M = 69.09, SD = 16.39$), Humble ($M = 79.89, SD = 19.94$), Reserved ($M = 71.47, SD = 25.39$), or Curious ($M = 78.00, SD = 18.47$) AI variants.Similarly, the different AI conversational designs did not significantly impact participants' perceived autonomy. A one-way ANOVA indicated that the main effect of AI condition remained non-significant in this high-stakes scenario, $F(3, 116) = 1.03, p = .383, \omega^2 < .01$. Autonomy scores remained robust and consistent across the Assertive ($M = 28.00, SD = 8.86$), Humble ($M = 29.82, SD = 7.49$), Reserved ($M = 30.60, SD = 6.52$), and Curious ($M = 31.10, SD = 6.79$) conditions.

Consistent with our findings from the low-stakes context (household cleaning), these results demonstrate that implementing design frictions in AI does not significantly shift the user's perceived control over the task, even when the stakes of the task are elevated.

\subsubsection{Impact on Cognitive Engagement: Solution Correctness and Critical Thinking} Turning to measures of cognitive engagement (see Figure \ref{fig:eng2}), a chi-square test of independence revealed no significant association between AI condition and solution correctness in the medication choice scenario, $\chi^2(3, N = 120) = 3.93, p = .27, V = .18$. Descriptively, participants assisted by the low-friction Assertive ($M = 1.00$) and Humble ($M = 1.00$) AI conditions achieved near-ceiling accuracy, whereas those interacting with Reserved and Curious AI exhibited modestly lower accuracy (both $M = 0.87$).
Despite this slight reduction in absolute correctness, a distinct and significant pattern emerged regarding users' critical thinking. A one-way ANOVA yielded a significant main effect of AI condition on critical thinking scores, $F(3, 116) = 4.60, p = .004, \omega^2 = .08$. Crucially, post-hoc Tukey comparisons revealed that the benefits of friction in this context were entirely driven by deliberate uncertainty. Participants who interacted with the Curious AI ($M = 66.10, SD = 11.92$) reported significantly higher critical thinking scores compared to those using the baseline Assertive AI ($M = 55.66, SD = 9.47, p = .003$). In contrast, the application of deliberate withholding via the Reserved AI ($M = 62.10, SD = 12.98$) did not significantly differ from the Assertive condition ($p = .123$). The difference between the Assertive and Humble AI ($M = 62.96, SD = 11.08$) approached marginal significance ($p = .069$), with no other pairwise comparisons reaching statistical significance.

These empirical findings indicate that in high-stakes and low-creativity medication choice contexts, the application of deliberate uncertainty successfully elevates users' self-reported critical thinking. However, this cognitive benefit is accompanied by a slight reduction in task accuracy and does not translate into statistically significant improvements in written argument quality.

\subsection{In Low-Stakes, High-Creativity Contexts, Deliberate Withholding Enhances Autonomy and Cognitive Engagement}

\begin{figure}[!htbp]
  \centering
  \includegraphics[width=0.75\textwidth]{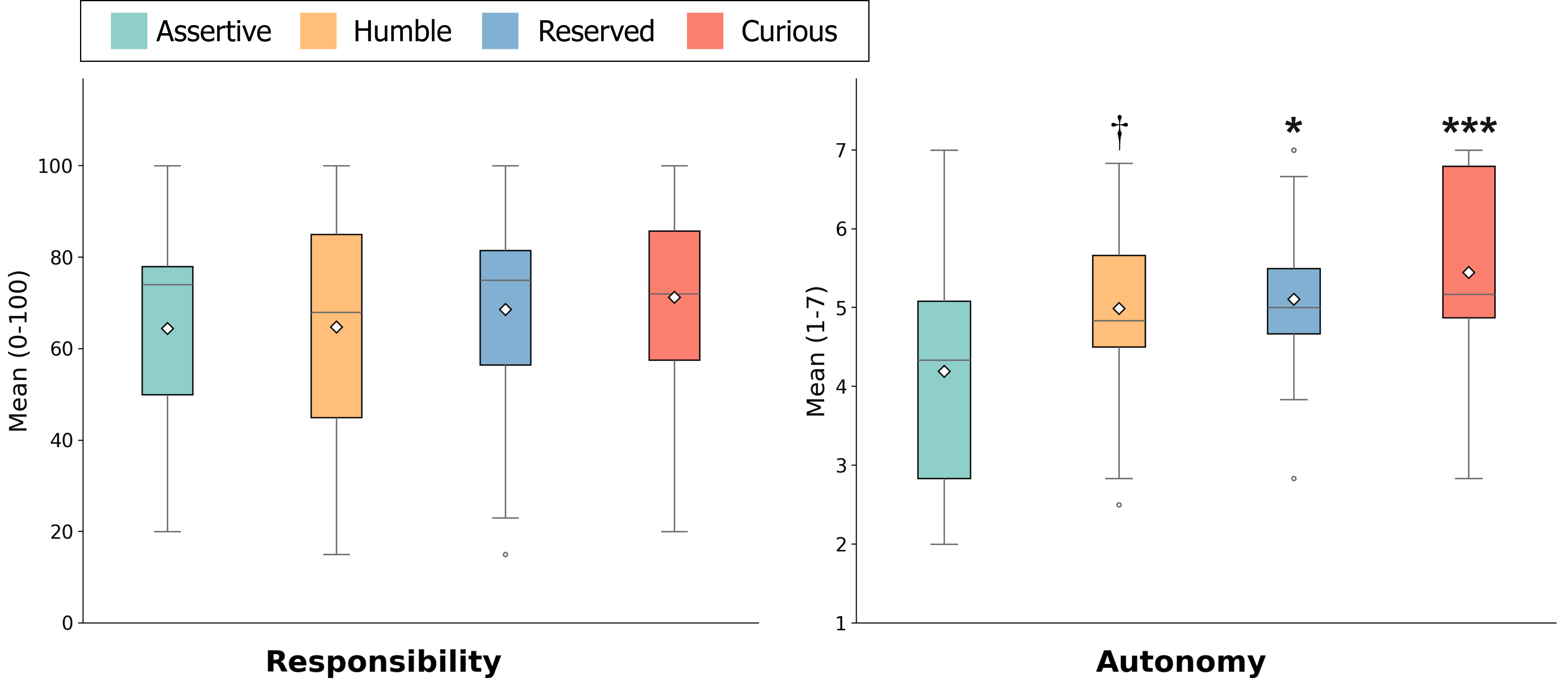}
  \caption{User control measurements across all AI conditions within travel planning task scenarios. Symbols ($\dagger$p < .10, *p < .05, ***p < .001) denote interventions that differed significantly from the Assertive AI condition (the frictionless baseline) in pairwise post-hoc comparisons.}
  \Description{Two side-by-side box plots comparing four AI conditions
(Assertive, Humble, Reserved, Curious) on user control measures in
the travel planning task. The left plot shows Responsibility
allocation on a 0--100 scale, with condition means of 64.41, 64.72,
68.63, and 71.30 respectively; no pairwise comparison reaches
statistical significance. The right plot shows Autonomy on a 1--7
scale, with condition means of 4.2, 5.0, 5.1, and 5.5 respectively;
the Reserved condition ($p<.05$) and the Curious condition
($p<.001$) score significantly higher than Assertive, and the
Humble--Assertive comparison reaches marginal significance
($p<.10$).}
  \label{fig:control3}
\end{figure}

\begin{figure}[!htbp]
  \centering
  \includegraphics[width=0.7\textwidth]{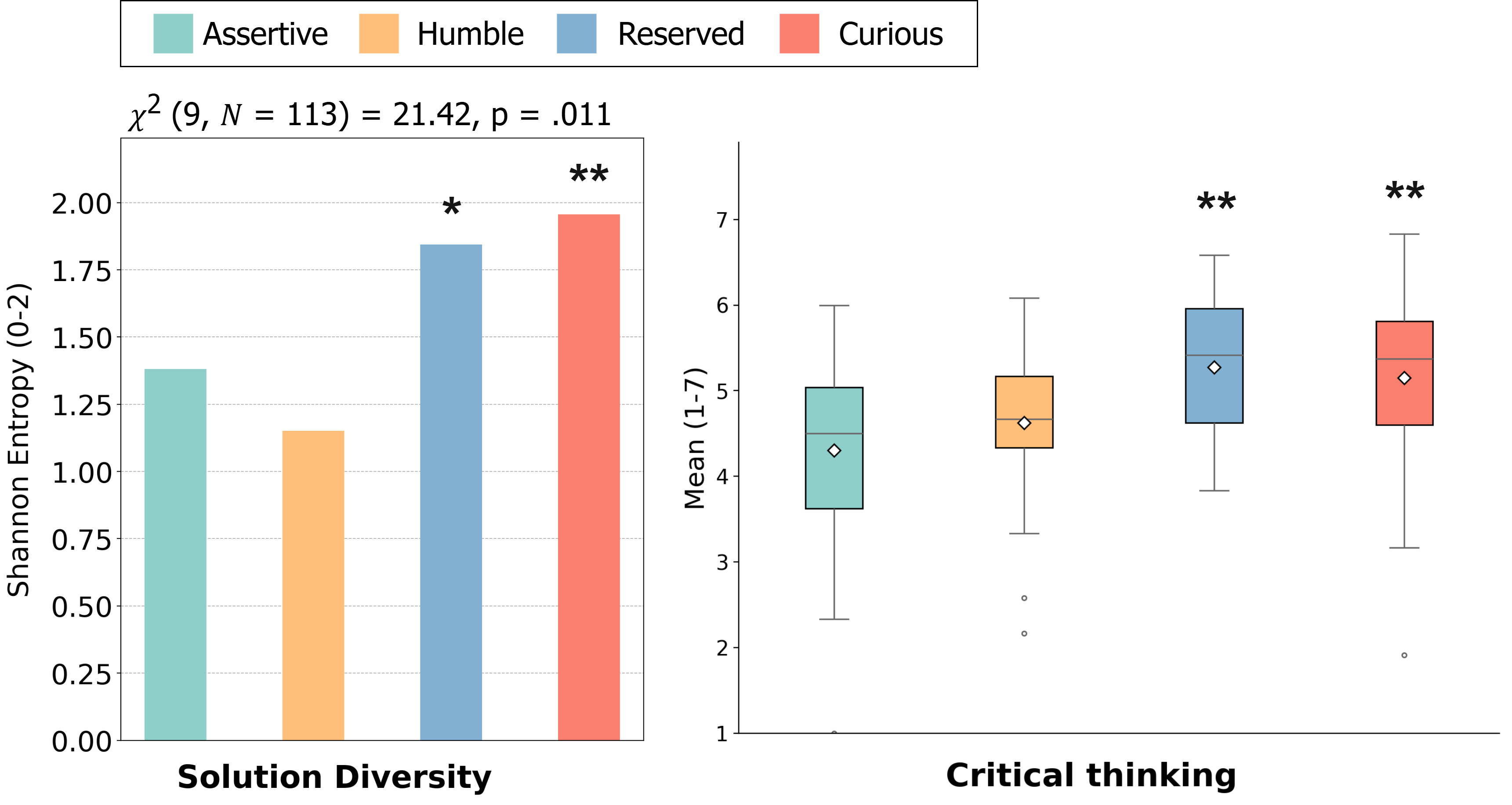}
  \caption{Cognitive engagement measurements across all AI conditions within travel planning task scenarios.
  Symbols (*p < .05, **p < .01) denote interventions that differed significantly from the Assertive AI condition (the frictionless baseline) in pairwise post-hoc comparisons.}
  \Description{Two side-by-side plots comparing four AI conditions
(Assertive, Humble, Reserved, Curious) on cognitive engagement
measures in the travel planning task. The left plot, a bar chart,
shows Solution Diversity quantified as Shannon entropy on a 0--2
scale, with condition values of 1.38, 1.15, 1.84, and 1.96
respectively; both Reserved ($p<.05$) and Curious ($p<.01$)
conditions produce significantly greater diversity than Assertive.
The right plot, a box plot, shows self-reported Critical Thinking on
a 1--7 scale, with condition means of approximately 4.3, 4.6, 5.3,
and 5.2 respectively; both Reserved and Curious conditions score
significantly higher than Assertive ($p<.01$).}
  \label{fig:eng3}
\end{figure}

\subsubsection{Impact on User Control: Responsibility and Autonomy}
We then examined the effects of the frictional AI conditions on users' sense of control within the low-stakes, high-creativity travel planning scenario (see Figure~\ref{fig:control3}).
The introduction of design frictions did not significantly alter how users attributed responsibility for the final outcome. A one-way ANOVA revealed no significant main effect of AI condition on participants' self-allocated responsibility, $F(3, 109) = 0.58$, $p = .632$, $\omega^2 < .01$. Participants reported statistically comparable levels of responsibility across the Assertive ($M = 64.41, SD = 23.29$), Humble ($M = 64.72, SD = 26.88$), Reserved ($M = 68.63, SD = 20.86$), and Curious ($M = 71.30, SD = 21.98$) conditions.
However, a distinct shift emerged regarding participants' perceived autonomy. A one-way ANOVA revealed a statistically significant main effect of AI condition on user autonomy, $F(3, 109) = 5.52$, $p = .001$, $\omega^2 = .11$. Crucially, post-hoc Tukey comparisons indicated that participants interacting with the low-friction Assertive AI ($M = 25.15, SD = 8.55$) reported significantly lower autonomy compared to those interacting with the frictional AIs: the Reserved AI ($M = 30.63, SD = 5.71$, $p = .030$) and the Curious AI ($M = 32.70, SD = 7.29$, $p < .001$). The difference between the Assertive and Humble AI ($M = 29.93, SD = 6.90$) approached, but did not reach, statistical significance ($p = .067$). No other pairwise differences were significant.

These findings highlight a contextual boundary for design frictions: while design frictions do not meaningfully alter responsibility attribution, their application in tasks demanding high creativity successfully prevents the erosion of user autonomy, empowering users to maintain a stronger sense of self-determination and control over the collaborative process.

\subsubsection{Impact on Cognitive Engagement: Solution Diversity and Critical Thinking}
We then evaluated the impact of each condition with frictional design on users' cognitive engagement within the travel planning scenario (see Figure~\ref{fig:eng3}). Because this task demanded creative exploration, we measured solution diversity in place of absolute correctness and self-reported critical thinking.
A chi-square test of independence confirmed a significant association between AI condition and solution choice, $\chi^2(9, N = 113) = 21.42$, $p = .011$. The effect size (Cramér’s V = .25) indicated a moderate association. To quantify this divergence in problem-solving approaches, a follow-up analysis of Shannon entropy was conducted. The results demonstrated that the frictional designs successfully mitigated cognitive homogenization: the Curious AI condition produced the greatest solution diversity ($H = 1.96$), closely followed by the Reserved AI ($H = 1.84$). In contrast, the baseline Assertive AI ($H = 1.38$) and Humble AI ($H = 1.15$) yielded lower entropy, indicating a tendency toward convergence on a narrower set of solutions.This pattern of enhanced cognitive engagement was further supported by participants' self-reported critical thinking. A one-way ANOVA indicated a significant main effect of AI condition on critical thinking scores, $F(3, 109) = 5.81$, $p = .001$, $\omega^2 = .11$. Crucially, this high-creativity context successfully activated the benefits of deliberate withholding: post-hoc Tukey comparisons revealed that participants interacting with the Reserved AI ($M = 63.30, SD = 9.98$) exhibited significantly higher critical thinking scores than those in the baseline Assertive condition ($M = 51.67, SD = 13.89$, $p = .003$). Curious AI ($M = 61.83, SD = 12.67$) also proved highly effective outperforming the Assertive AI in this context ($p = .009$). The difference between the Humble AI ($M = 55.48, SD = 10.58$) and the Reserved AI approached marginal significance ($p = .072$), while no other pairwise comparisons reached statistical significance.

These results demonstrate that in low-stakes, high-creativity contexts, deliberate withholding serves as the primary driver of enhanced cognitive engagement, successfully mitigating homogenization and promoting critical thinking. However, deliberate uncertainty did not prove to be an effective intervention for stimulating mindful interaction in this scenario, yielding no substantial cognitive benefits for the users' problem-solving process.

\subsection{In High-Stakes, High-Creativity Contexts, Both Frictions Enhance User Control, while Deliberate Withholding Elevates Cognitive Engagement}
\label{sec.result2}

\begin{figure}[!htbp]
  \centering
  \includegraphics[width=0.75\textwidth]{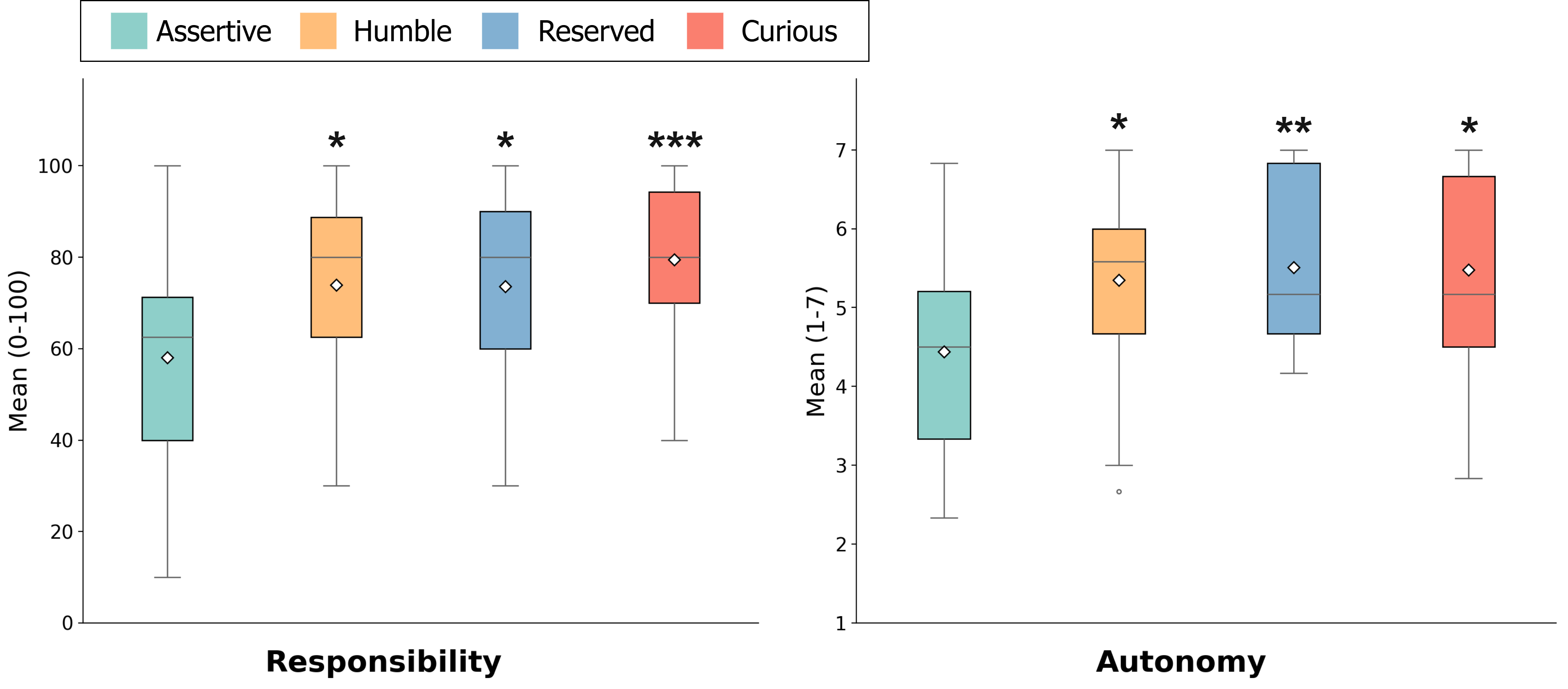}
  \caption{User control measurements across all AI conditions within public policy task scenarios. Symbols (*p < .05, **p < .01, ***p < .001) denote interventions that differed significantly from the Assertive AI condition (the frictionless baseline) in pairwise post-hoc comparisons.}
  \Description{Two side-by-side box plots comparing four AI conditions
(Assertive, Humble, Reserved, Curious) on user control measures in
the public policy task. The left plot shows Responsibility
allocation on a 0--100 scale, with condition means of 58.07, 73.88,
73.64, and 79.46 respectively; all three friction conditions
significantly exceed the Assertive baseline (Humble $p<.05$,
Reserved $p<.05$, Curious $p<.001$). The right plot shows
Autonomy on a 1--7 scale, with condition means of 4.4, 5.3, 5.5,
and 5.5 respectively; all three friction conditions also
significantly exceed the Assertive baseline (Humble $p<.05$,
Reserved $p<.01$, Curious $p<.05$).}
  \label{fig:control4}
\end{figure}

\begin{figure}[!htbp]
  \centering
  \includegraphics[width=0.7\textwidth]{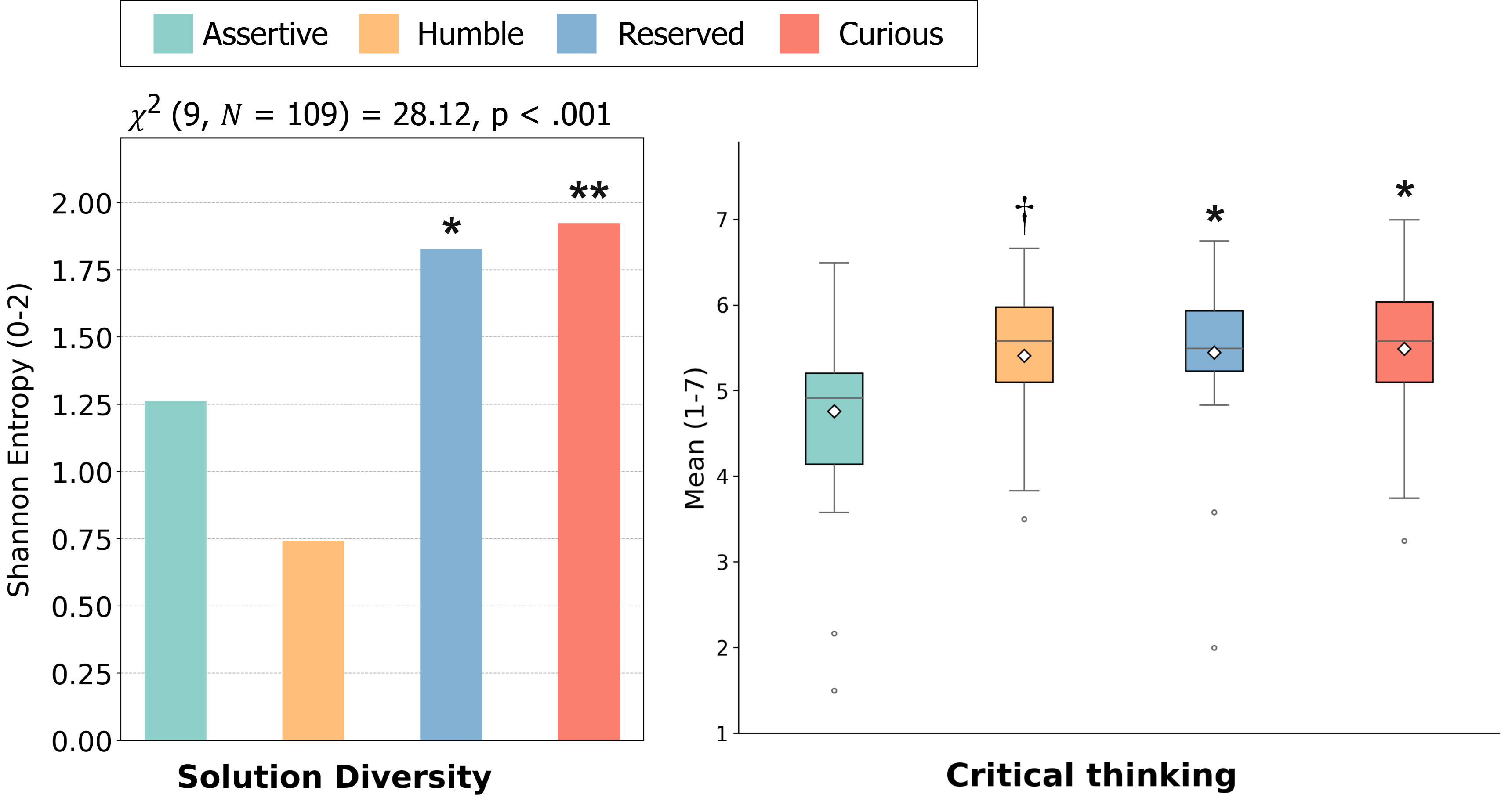}
  \caption{Cognitive engagement measurements across all AI conditions within public policy task scenarios.
  Symbols ($\dagger$p < .10, *p < .05, **p < .01) denote interventions that differed significantly from the Assertive AI condition (the frictionless baseline) in pairwise post-hoc comparisons.}
  \Description{Two side-by-side plots comparing four AI conditions
(Assertive, Humble, Reserved, Curious) on cognitive engagement
measures in the public policy task. The left plot, a bar chart,
shows Solution Diversity quantified as Shannon entropy on a 0--2
scale, with condition values of 1.26, 0.74, 1.83, and 1.92
respectively; both Reserved ($p<.05$) and Curious ($p<.01$)
conditions produce significantly greater diversity than Assertive.
The right plot, a box plot, shows self-reported Critical Thinking
on a 1--7 scale, with condition means of approximately 4.8, 5.4,
5.4, and 5.5 respectively; both Reserved and Curious conditions
score significantly higher than Assertive ($p<.05$), and the
Humble--Assertive comparison reaches marginal significance
($p<.10$).}
  \label{fig:eng4}
\end{figure}

\subsubsection{Impact on User Control: Responsibility and Autonomy}
We first examined the effects of the AI design frictions on sense of control, comprising both responsibility attribution and perceived autonomy within the high-stakes, high-creativity public policy scenario (see Figure~\ref{fig:control4}).
A one-way ANOVA revealed a statistically significant main effect of AI condition on self-reported responsibility, $F(3, 106) = 5.30$, $p = .002$, $\omega^2 = .11$. Participants interacting with the baseline Assertive AI condition reported assuming significantly lower responsibility ($M = 58.07, SD = 23.89$) than those in the Humble ($M = 73.88, SD = 22.24$), Reserved ($M = 73.64, SD = 20.36$), and Curious ($M = 79.46, SD = 17.52$) conditions. Post-hoc Tukey comparisons confirmed that all of these differences were statistically significant with large effect sizes: Assertive versus Humble ($p = .035$, Cohen's $d = -0.75$), Assertive versus Reserved ($p = .034$, Cohen's $d = -0.74$), and Assertive versus Curious ($p = .001$, Cohen's $d = -1.01$). No other pairwise differences were significant.
A parallel pattern emerged regarding users' perceived autonomy. Consistent with the findings from the low-stakes, high-creativity scenario, a one-way ANOVA yielded a significant main effect of AI condition on user autonomy, $F(3, 106) = 4.83$, $p = .003$, $\omega^2 = .10$. Post-hoc comparisons confirmed that the Assertive AI ($M = 26.64, SD = 8.26$) resulted in significantly lower autonomy scores than the Humble ($M = 32.08, SD = 6.63$, $p = .037$), Reserved ($M = 33.07, SD = 6.54$, $p = .007$), and Curious ($M = 32.86, SD = 7.65$, $p = .010$) conditions. No other pairwise differences reached statistical significance.

These results demonstrate a crucial dynamic in human-AI collaboration for tasks demanding both high creativity and high stakes. In such contexts, the frictionless baseline (Assertive AI) severely diminishes overall user control. By contrast, introducing either form of design friction (deliberate withholding or deliberate uncertainty) was associated with significantly higher self-reported autonomy relative to the frictionless baseline.

\subsubsection{Impact on Cognitive Engagement: Solution Diversity and Critical Thinking}
Turning to our measures of cognitive engagement, we evaluated how the AI design frictions influenced solution diversity and critical thinking within the public policy scenario (see Figure~\ref{fig:eng4}). Consistent with our findings in the low-stakes creative task, the introduction of friction successfully mitigated cognitive homogenization.
A chi-square test of independence revealed a significant association between AI condition and solution choice, $\chi^2(9, N = 110) = 28.12$, $p < .001$. The effect size (Cramér’s V = $0.29$) indicates a medium-strength association. An analysis of Shannon entropy confirmed that the AI with frictional designs prompted broader exploration of the problem space: the Curious AI condition yielded the highest solution diversity ($H = 1.92$), closely followed by the Reserved AI ($H = 1.83$). In contrast, the Humble AI produced the lowest diversity ($H = 0.74$), indicating a strong convergence toward a narrower set of solutions.
The baseline Assertive AI yielded an intermediate level of diversity ($H = 1.26$).
This pattern of enhanced cognitive engagement was further corroborated by participants' self-reported critical thinking. A one-way ANOVA confirmed a significant main effect of AI condition on critical thinking scores, $F(3, 106) = 3.70$, $p = .014$, $\omega^2 = .07$. Post-hoc Tukey comparisons demonstrated that participants interacting with the Reserved AI ($M = 65.36, SD = 11.20$) and the Curious AI ($M = 65.86, SD = 10.68$) reported significantly higher critical thinking scores compared to the baseline Assertive condition ($M = 57.11, SD = 13.45$; $p = .039$ and $p = .025$, respectively). The difference between the Humble AI ($M = 64.96, SD = 9.92$) and the Assertive AI approached marginal significance ($p = .062$), with no other pairwise comparisons reaching statistical significance.

In summary, within this high-stakes, high-creativity scenario, the effects of AI frictions on cognitive engagement align with our observations from the low-stakes, high-creativity context. Specifically, the empirical data demonstrates that deliberate withholding successfully promoted both solution diversity and critical thinking, whereas deliberate uncertainty did not yield significant benefits for these measures.
Table~\ref{tab:results-summary} consolidates the outcome measures across all four task contexts and AI response styles, providing a comparative overview of the patterns reported in Sections~\ref{sec.result1}--\ref{sec.result2}.

\begin{table}[!htbp]
\centering
\caption{Summary of outcome measures across the four task contexts and four AI response styles. The Assertive AI column reports the condition mean; the three comparison columns report mean, $p$-value, and Cohen's $d$ relative to the Assertive baseline. \textbf{Bold} indicates $p<.05$; $\dagger$ indicates marginal significance ($.05\leq p<.10$). Pairwise asterisks ($^{*}p<.05$, $^{**}p<.01$, $^{***}p<.001$) follow the post-hoc markings in the corresponding figures.}
\label{tab:results-summary}
\footnotesize
\renewcommand{\arraystretch}{1.2}
\setlength{\tabcolsep}{4pt}
\begin{tabular}{@{} l c c c c @{}}
\toprule
\textbf{Variable}
  & \makecell{\textbf{Assertive AI}\\\textbf{(No friction)}}
  & \makecell{\textbf{Humble AI}\\\textbf{vs. Assertive}}
  & \makecell{\textbf{Reserved AI}\\\textbf{vs. Assertive}}
  & \makecell{\textbf{Curious AI}\\\textbf{vs. Assertive}} \\
\midrule
\rowcolor{black!80}
\multicolumn{5}{c}{\textcolor{white}{\textbf{Household Cleaning (Low stakes / Low creativity)}}} \\
Responsibility & 62.70
  & \makecell{67.88\\$n.s.$, $d{=}0.24$}
  & \makecell{73.97\\$n.s.$, $d{=}0.67$}
  & \makecell{70.89\\$n.s.$, $d{=}0.39$} \\
Autonomy       & 29.89
  & \makecell{31.48\\$n.s.$, $d{=}0.23$}
  & \makecell{31.90\\$n.s.$, $d{=}0.30$}
  & \makecell{32.15\\$n.s.$, $d{=}0.33$} \\
\cmidrule(lr){1-5}
Solution Correctness & 0.96 & 0.92 & \textbf{0.81*} & \textbf{0.74*} \\
Critical Thinking    & 53.07
  & \makecell{54.92\\$n.s.$, $d{=}0.14$}
  & \makecell{52.39\\$n.s.$, $d{=}{-}0.06$}
  & \makecell{51.59\\$n.s.$, $d{=}{-}0.11$} \\

\rowcolor{black!80}
\multicolumn{5}{c}{\textcolor{white}{\textbf{Medication Choice (High stakes / Low creativity)}}} \\
Responsibility & 69.09
  & \makecell{79.89\\$n.s.$, $d{=}0.59$}
  & \makecell{71.47\\$n.s.$, $d{=}0.11$}
  & \makecell{78.00\\$n.s.$, $d{=}0.51$} \\
Autonomy       & 28.00
  & \makecell{29.82\\$n.s.$, $d{=}0.22$}
  & \makecell{30.60\\$n.s.$, $d{=}0.33$}
  & \makecell{31.10\\$n.s.$, $d{=}0.39$} \\
\cmidrule(lr){1-5}
Solution Correctness & 1.00 & 1.00 & 0.87 & 0.87 \\
Critical Thinking    & 55.66
  & \makecell{62.96$^{\dagger}$\\$p{=}.069$, $d{=}0.71$}
  & \makecell{62.10\\$n.s.$, $d{=}0.57$}
  & \makecell{\textbf{66.10**}\\$\boldsymbol{p{=}.003}$, $\boldsymbol{d{=}0.97}$} \\

\rowcolor{black!80}
\multicolumn{5}{c}{\textcolor{white}{\textbf{Travel Planning (Low stakes / High creativity)}}} \\
Responsibility & 64.41
  & \makecell{64.72\\$n.s.$, $d{=}0.01$}
  & \makecell{68.63\\$n.s.$, $d{=}0.19$}
  & \makecell{71.30\\$n.s.$, $d{=}0.30$} \\
Autonomy       & 25.15
  & \makecell{29.93$^{\dagger}$\\$p{=}.067$, $d{=}0.62$}
  & \makecell{\textbf{30.63*}\\$\boldsymbol{p{=}.030}$, $\boldsymbol{d{=}0.75}$}
  & \makecell{\textbf{32.70***}\\$\boldsymbol{p{<}.001}$, $\boldsymbol{d{=}0.95}$} \\
\cmidrule(lr){1-5}
Solution Diversity & 1.38 & 1.15 & \textbf{1.84*} & \textbf{1.96**} \\
Critical Thinking  & 51.67
  & \makecell{55.48\\$n.s.$, $d{=}0.31$}
  & \makecell{\textbf{63.30**}\\$\boldsymbol{p{=}.003}$, $\boldsymbol{d{=}0.96}$}
  & \makecell{\textbf{61.83**}\\$\boldsymbol{p{=}.009}$, $\boldsymbol{d{=}0.76}$} \\

\rowcolor{black!80}
\multicolumn{5}{c}{\textcolor{white}{\textbf{Public Policy (High stakes / High creativity)}}} \\
Responsibility & 58.07
  & \makecell{\textbf{73.88*}\\$\boldsymbol{p{=}.035}$, $\boldsymbol{d{=}0.75}$}
  & \makecell{\textbf{73.64*}\\$\boldsymbol{p{=}.034}$, $\boldsymbol{d{=}0.74}$}
  & \makecell{\textbf{79.46***}\\$\boldsymbol{p{=}.001}$, $\boldsymbol{d{=}1.01}$} \\
Autonomy       & 26.64
  & \makecell{\textbf{32.08*}\\$\boldsymbol{p{=}.037}$, $\boldsymbol{d{=}0.73}$}
  & \makecell{\textbf{33.07**}\\$\boldsymbol{p{=}.007}$, $\boldsymbol{d{=}0.86}$}
  & \makecell{\textbf{32.86*}\\$\boldsymbol{p{=}.010}$, $\boldsymbol{d{=}0.78}$} \\
\cmidrule(lr){1-5}
Solution Diversity & 1.26 & 0.74 & \textbf{1.83*} & \textbf{1.92**} \\
Critical Thinking  & 57.11
  & \makecell{64.96$^{\dagger}$\\$p{=}.062$, $d{=}0.66$}
  & \makecell{\textbf{65.36*}\\$\boldsymbol{p{=}.039}$, $\boldsymbol{d{=}0.67}$}
  & \makecell{\textbf{65.86*}\\$\boldsymbol{p{=}.025}$, $\boldsymbol{d{=}0.72}$} \\
\bottomrule
\end{tabular}
\end{table}

\section{DISCUSSION}

This study examined how two AI frictional design strategies—\textit{deliberate uncertainty} and \textit{deliberate withholding}—shape mindful interaction in human-AI collaboration across task contexts varying in stakes and creativity demand.
Both frictions exhibited strongly context-dependent efficacy across the four task scenarios examined. Deliberate uncertainty fostered critical thinking only when stakes were high, while deliberate withholding promoted autonomy and solution diversity only when creativity demand was high. In low-stakes and low-creativity contexts, withholding actively degraded task accuracy.
These findings reframe the design of AI friction from a question of whether to introduce friction toward a question of which form of friction is suited to which configuration of task demand. In what follows, we unpack the contextual logic underlying each frictional mechanism (Sections ~\ref{5.1} and ~\ref{5.2}), synthesize these patterns into a contextual framework for AI friction design (Section ~\ref{5.3}), and extend the contextual approach to alternative friction mechanisms and broader task dimensions (Section ~\ref{5.4}).

\subsection{Deliberate Uncertainty Enhances User Control Under High Stakes, but Only When Creativity Demand Is High (H1)}
\label{5.1}

H1 predicted that deliberate uncertainty would enhance user control (responsibility and autonomy) more strongly in high-stakes tasks than in low-stakes tasks. Our findings \textbf{partially support} this prediction. Deliberate uncertainty operated as a stakes-contingent friction whose effects emerged only under elevated stakes. Within this high-stakes regime, however, the dimension of mindful interaction it engaged depended further on the task's creativity demand, a contingency H1 did not anticipate.

Our finding that uncertainty's effects do not extend to low-stakes contexts aligns with prior AI uncertainty research conducted in similarly low-stakes settings such as word-guessing games~\cite{xu2025confronting}
and common-knowledge health questions~\cite{kim2024m}. We interpret this boundary condition through the lens of the expected value of control framework~\cite{shenhav2013expected}: in tasks where the consequences of error are minor, the task itself provides little incentive for users to engage with AI-expressed uncertainty as a cue for deliberation. Rather than prompting a transition to mindful, System 2 processing~\cite{cox2016design}, uncertainty in these contexts is likely dismissed as an inability to be certain even when certainty seems readily available, leading to negligible behavioral shifts.

When stakes are high but the task admits a single correct answer (as in our medication choice scenario), deliberate uncertainty engages a different dimension of mindful interaction than H1 anticipated: it enhances users' critical thinking rather than their sense of control. We theorize that in such convergent contexts, the AI's uncertainty cues functions as an epistemic calibration signal ~\cite{fischhoff1977knowing}—a signal that potential unreliability exists in a domain where errors carry severe consequences—prompting users to cognitively verify the information rather than passively accept it. The enhanced user control that H1 anticipated, however, was confined to high-creativity contexts: under convergent high-stakes conditions, explicit conversational cues inviting shared responsibility were insufficient to elevate self-attributed responsibility. We interpret this through responsibility attribution asymmetries~\cite{brailsford2025responsibility}: when collaboration risks negative outcomes, users tend to externalize responsibility rather than internalize it. Reminders of potential negative outcomes may reinforce rather than counteract this tendency.

When stakes are high and the task admits multiple defensible solutions (as in our public policy scenario), deliberate uncertainty produces the inverse pattern: it enhances user control as H1 predicted, but is insufficient on its own to elevate the quality of their reasoning output. In divergent tasks, expressed uncertainty signals the absence of an objective ground truth, which may compel users to reclaim their control over the task and assume responsibility for the final outcome. However, merely expressing doubt does not provide the structural support users need to generate more diverse or rigorously argued solutions. Uncertainty can prompt users to take ownership of complex decisions, but is insufficient on its own to elevate the quality of their reasoning output.

Taken together, these patterns refine \textbf{H1}. Stakes determine \emph{whether} uncertainty acts as friction; creativity demand determines \emph{which dimension of mindful interaction} it engages. We return to the design implications of these patterns in Section~\ref{5.3}, where we situate uncertainty within a broader contextual framework.

\subsection{Deliberate Withholding Enhances Cognitive Engagement Under High Creativity Demand (H2)}
\label{5.2}

H2 predicted that deliberate withholding would enhance users' cognitive engagement (solution diversity and critical thinking) more strongly in tasks demanding high creativity than in tasks demanding low creativity. Our findings \textbf{support} this prediction. Deliberate withholding operated as a creativity-contingent friction whose cognitive engagement benefits emerged consistently in high-creativity contexts. Beyond this directional confirmation, our findings also reveal two additional patterns that H2 did not address: withholding degraded performance in convergent tasks, and withholding's effects on user control varied between autonomy and responsibility depending on task stakes.

When tasks admit a single correct answer, deliberate withholding misaligns with users' functional expectations of an AI assistant. In such convergent contexts, users approach the interaction seeking a synthesized conclusion to verify rather than an open synthesis to perform. By withholding a clear recommendation, the AI shifts the cognitive load of synthesis back onto users, and thus degraded solution correctness in both low-stakes (household cleaning) and high-stakes (medication choice) convergent tasks in our experiment. This pattern echoes prior results from decision-support and automation research~\cite{wang2021brilliant, castelo2024ai, eisenmann2025expertise}: when the task affords a clear optimal answer, withholding-based friction may not merely fail to elicit deliberation but actively degrade the outcome quality that the user came to the AI to obtain. Within the expected value of control framework~\cite{shenhav2013expected}, in convergent contexts, the cognitive cost of user-led synthesis exceeds the verification payoff the task affords, since the cognitive cost of user-led synthesis is high while the verification payoff—the original purpose of the user's deliberation—is undermined rather than supported by withholding.

When tasks admit multiple defensible solutions, deliberate withholding becomes the appropriate friction. In high-creativity contexts (travel planning and public policy), withholding consistently fostered user autonomy, critical thinking, and solution diversity, consistent with prior findings that AI restraint in providing definitive answers can promote divergent thinking and autonomy~\cite{kumar2025human, rick2023supermind}. We interpret this through how withholding redirects user cognition: by refraining from a definitive recommendation, the AI prevents users from anchoring on its output and prompts them to generate their own alternatives.
In divergent tasks, the greatest collaborative risk is the tendency for users to passively anchor on the AI's initial ideas, leading to creative homogenization~\cite{dont_just_tell_me}. By refraining from a definitive recommendation, the AI prevents this convergence and creates room for users to generate alternatives, evaluate trade-offs, and articulate their own reasoning. The same withholding behavior that misaligns with users' verification goals in convergent contexts therefore matches the exploratory demands of divergent ones.

Beyond the cognitive engagement effects predicted by H2, our findings reveal a dissociation between two components of user control. Withholding elevated user autonomy across both creative tasks, but elevated responsibility attribution only in the high-stakes public policy scenario. This reflects the distinct conditions each construct requires. Autonomy is activated when the task structure prompts users to perform the selection themselves~\cite{cox2016design}, which is a condition that withholding satisfies in any creative context. Responsibility, by contrast, depends further on whether the consequences of that selection are salient enough to be worth owning~\cite{brailsford2025responsibility}, a condition met only when stakes are high. Withholding alone is sufficient to make users feel they are choosing; the stakes of the choice determine whether they feel they are choosing something that matters.

Taken together, these patterns qualify \textbf{H2}: deliberate withholding does function as a creativity-contingent friction in the direction H2 predicted, but its effects extend beyond cognitive engagement in two ways. First, withholding's effects depend on its alignment with the task: it supports cognitive engagement in creative tasks where users explore multiple options, while it reduces performance in convergent tasks where users seek a single correct answer.
Second, withholding affects user control selectively: it elevates autonomy across all creative tasks, while its effect on responsibility additionally requires elevated stakes.
We return to the design implications of these patterns in Section~\ref{5.3}, where we situate withholding within a broader contextual framework.

\subsection{A Contextual Framework for AI Friction Design}

\label{5.3}

\begin{figure}[!htbp]
  \centering
  \includegraphics[width=0.6\linewidth]{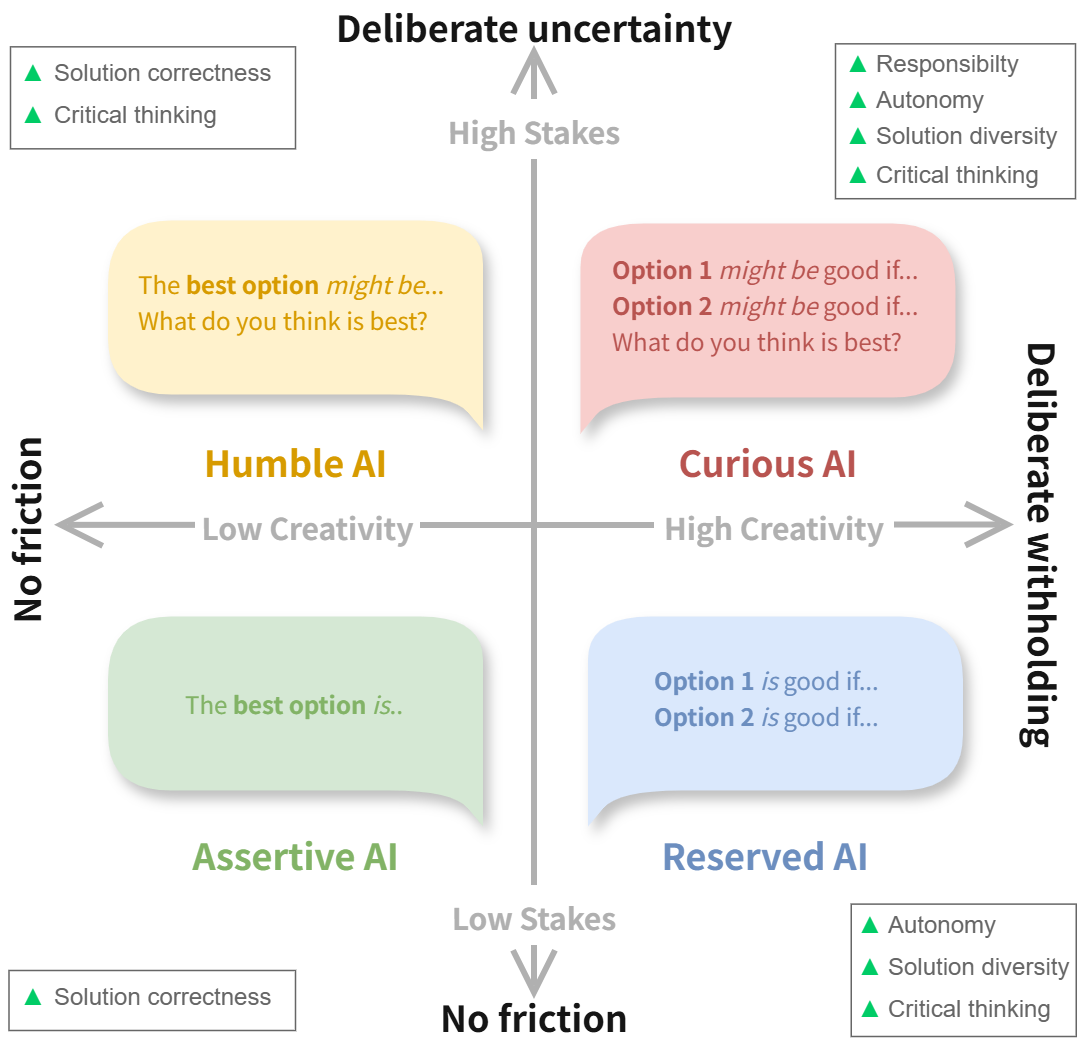}
  \caption{Four AI response styles situated within task contexts varying in stakes (high vs. low) and creativity demand (high vs. low). Each quadrant illustrates how the AI responds to a task.}
  \Description{A two-by-two framework mapping task contexts to
recommended AI response styles. The vertical axis is stakes (high
to low); the horizontal axis is creativity demand (low to high).
Deliberate uncertainty increases upward, and deliberate withholding
increases rightward. The four recommendations are: Assertive AI for
low stakes and low creativity, improving solution correctness;
Humble AI for high stakes and low creativity, improving solution
correctness and critical thinking; Reserved AI for low stakes and
high creativity, improving autonomy, solution diversity, and
critical thinking; Curious AI for high stakes and high creativity,
improving responsibility, autonomy, solution diversity, and
critical thinking.}
  \label{fig:cover}
\end{figure}

The findings from Sections~\ref{5.1} and~\ref{5.2} indicate that the effectiveness of each friction is conditional on specific task characteristics. Synthesizing these patterns, we propose a contextual framework (Figure~\ref{fig:cover}) that maps each combination of task stakes and creativity demand onto a recommended AI response style.
The framework rests on a conceptual premise that mindful interaction is effectively fostered when the AI integrates frictions that align with the
task characteristics at hand~\cite{cox2016design}.
Across the four quadrants below, we apply this conceptual premise to identify which form of friction best matches the characteristics of
each task context.

\subsubsection{Low Stakes, Low Creativity: Assertive AI for Efficient Assistance}
\textbf{Task characterization.}
Routine convergent tasks (e.g., the household cleaning scenario) admit a single correct answer reachable through minimal cognitive expenditure, and users approach the interaction with a legitimate expectation of efficient, informative assistance. Under the expected value of control framework~\cite{shenhav2013expected}, both the payoff of verification (low stakes, modest error cost) and the payoff of generation (low creativity demand, single defensible answer) are minimal, leaving little benefit to offset the cost of deliberate processing~\cite{thinking_fast_and_slow}.

\textbf{Recommendation: Assertive AI.}
Our results indicate that Assertive AI achieved the highest solution correctness in this quadrant, while the introduction of either friction yielded no significant gains in user control or critical thinking, and deliberate withholding actively degraded accuracy. In low-stakes, low-creativity settings, the absence of friction aligns with the modest cognitive demands of the task, consistent with the principle of mindful interaction that calibrates cognitive engagement to task requirements.

\textbf{Design implications.}
For systems designed primarily to serve routine convergent tasks such as basic troubleshooting assistants, factual Q\&A, or operational how-to guidance, designers could expect frictionless AI assistants to better meet users' expectations for efficiently completing tasks. The goal in these contexts is to deliver accurate, actionable answers with minimal user effort instead of provoking deliberation. Where designers nonetheless want to leave room for occasional user oversight, they could consider pairing direct recommendations with lightweight, non-intrusive verification cues (e.g., a one-click ``show reasoning'' affordance ~\cite{to_trust_or_to_think}) rather than embedding friction into the default interaction.

\subsubsection{High Stakes, Low Creativity: Humble AI for Cautious Verification}

\textbf{Task characterization.} Consequential convergent tasks (e.g., the medication choice scenario) admit a single factually correct answer, but errors carry severe consequences for individual or collective well-being, rendering uncritical acceptance of AI suggestions a substantive risk. Under the expected value of control framework~\cite{shenhav2013expected}, higher stakes amplify the payoff of verification since the cost of an undetected error is asymmetric and severe, while the low creativity demand leaves the payoff of generation minimal. Users in such contexts approach the interaction expecting actionable guidance, but also benefit from cues that prompt them to verify rather than passively accept the AI's output.

\textbf{Recommendation: Humble AI.} Our results indicate that Humble AI offers the most favorable trade-off in this quadrant: by communicating verbalized uncertainty and explicitly inviting user oversight, it fostered users' critical thinking while preserving solution correctness, whereas deliberate withholding yielded marginal accuracy decrements without commensurate cognitive benefits. Deliberate uncertainty leverages the elevated verification payoff of this quadrant by signaling the presence of epistemic risk, prompting users to recruit deliberate processing commensurate with the consequences of the decision. Deliberate withholding, by contrast, raises the cognitive cost without altering its expected payoff, shifting the cost-benefit balance unfavorably in convergent tasks where the substantive question is verification rather than generation.

\textbf{Design implications.} For systems designed to serve high-stakes convergent tasks such as clinical decision support, legal document review, or financial recommendation tools, designers could expect AI assistants paired with uncertainty cues to better support careful verification without sacrificing the informational completeness users require. The goal in these contexts is not to obstruct the user with withheld information, but to disrupt automation bias~\cite{passi2022overreliance} while preserving the AI's role as a substantive informational partner. Designers should further pair expressions of AI uncertainty with interface mechanisms that anchor user accountability such as mandatory rationale documentation or explicit acknowledgment checkpoints to mitigate the risk of responsibility externalization observed in our medication choice results~\cite{brailsford2025responsibility}.

\subsubsection{Low Stakes, High Creativity: Reserved AI for Open Exploration}

\textbf{Task characterization.} Exploratory divergent tasks (e.g., the travel planning scenario) admit multiple defensible solutions whose value lies in the breadth and originality of exploration rather than in convergence on a single correct answer. While the consequences of any individual choice are modest, the collaborative process is nonetheless vulnerable to cognitive homogenization~\cite{anderson2024homogenization}, whereby users passively anchor on the AI's initial suggestions and forfeit the divergent thinking that creative tasks require. Under the expected value of control framework~\cite{shenhav2013expected}, the high creativity demand elevates the payoff of generation—realized through the user's own ideation rather than through scrutiny of an AI-provided answer—while the low stakes leave the payoff of verification minimal.

\textbf{Recommendation: Reserved AI.} Our results indicate that Reserved AI offers the most favorable trade-off in this quadrant: by withholding a definitive recommendation and instead surfacing the trade-offs of each option, it elevated user autonomy, solution diversity, and critical thinking, whereas deliberate uncertainty yielded no significant gains in cognitive engagement and contributed limited additional benefit beyond what withholding alone secured. Deliberate withholding aligns the friction with this quadrant's generative payoff structure, redirecting users' cognitive effort toward the divergent exploration the task rewards. Deliberate uncertainty, by contrast, imposes cognitive cost without redirecting it toward the divergent exploration that the task rewards, and the absence of consequential stakes provides no compensating motivation for users to engage with that uncertainty.

\textbf{Design implications.} For systems designed to serve low-stakes creative tasks such as personal trip planning, brainstorming assistants, or recreational writing companions, designers could expect AI assistants that withhold definitive recommendations to better support users' own ideation than assistants that deliver comprehensive outputs. The goal in these contexts is not to maximize the efficiency of a single output, but to preserve the user's creative agency and prevent premature convergence on AI-generated ideas. Designers may further consider supporting this generative engagement through structural prompts such as side-by-side option comparisons, trade-off visualizations, or generative scaffolds that surface considerations without prescribing a choice, rather than through epistemic hedging, which our findings suggest adds cognitive cost without commensurate creative benefit in low-stakes contexts.

\subsubsection{High Stakes, High Creativity: Curious AI for Reflective Exploration}
\textbf{Task characterization.} This quadrant is the only one in which a task is simultaneously divergent and consequential (e.g., the public policy scenario). It admits multiple defensible solutions whose evaluation requires open-ended exploration, yet the eventual choice carries substantive implications for individual or collective well-being. The cognitive demand of this quadrant encompasses both generation and verification, and users must both generate a sufficiently broad solution space and verify their chosen alternative against its consequences. Under the expected value of control framework~\cite{shenhav2013expected}, this quadrant creates a cognitive demand structure in which combining both frictional mechanisms proves particularly valuable.

\textbf{Recommendation: Curious AI.} Our results indicate that Curious AI most fully addresses this dual demand, elevating user responsibility, autonomy, solution diversity, and critical thinking relative to the frictionless baseline. Among them, Curious AI uniquely produced the largest gain in responsibility attribution; on autonomy, solution diversity, and critical thinking, the combined configuration performed comparably to the strongest single-friction condition (Reserved AI), suggesting that adding deliberate uncertainty to withholding produces additive benefits primarily in the domain of responsibility. The frictionless baseline performed significantly worse than all three friction conditions on user control and solution diversity, suggesting that the absence of friction in this quadrant does not preserve mindful interaction but actively undermines it. The complementarity between the two frictions is what distinguishes Curious AI from the configurations recommended in earlier quadrants: while each friction in isolation addresses only one of the two cognitive demands, their combination engages both.

\textbf{Design implications.}
For systems designed to serve tasks that are simultaneously consequential and exploratory such as participatory policy deliberation tools, strategic planning assistants, or clinical decision-support systems in ambiguous diagnostic settings, designers should resist the temptation to deliver  definitive AI outputs. Our findings suggest that in these contexts, designers should consider combining withholding-based and uncertainty-based mechanisms to support both the open exploration that the task's creativity demand rewards and the careful verification that the higher stakes require. To further support these two demands, such systems may benefit from interface designs that separate generation and verification phases. For instance, systems could employ an initial exploration view that scaffolds option comparison, followed by a commitment view that prompts the user to articulate their reasoning before finalizing a choice.

\subsection{Future Directions: Alternative Frictions and Broader Task Dimensions}
\label{5.4}

Our investigation examined two frictional strategies (deliberate uncertainty and deliberate withholding) along two task dimensions (stakes and creativity demand). The broader landscape of human-AI collaboration extends well beyond these axes, and the contextual framework proposed in Section~\ref{5.3} may serve as a starting point for reasoning about additional frictions and additional task characteristics. In what follows, we sketch several directions suggested by our framework, while emphasizing that the relationships proposed here are speculative and require dedicated empirical study.

\subsubsection{Alternative Friction Mechanisms}
\label{Sec.5.4.1}

Beyond uncertainty and withholding, the HCI literature has explored frictional mechanisms that operate through different cognitive routes, each of which may occupy a distinct position within our framework. Cognitive forcing functions~\cite{to_trust_or_to_think} require users to commit to an initial judgment before viewing the AI's recommendation. By temporally separating user reasoning from AI output, they share with withholding the logic of preventing premature anchoring, while also sharing with uncertainty the downstream goal of recruiting verification, since the user's initial judgment functions as an internal benchmark against which the AI's recommendation must be evaluated. This dual character suggests that cognitive forcing may operate effectively across both high-stakes and high-creativity quadrants.

Socratic questioning~\cite{dont_just_tell_me} replaces direct answers with guiding questions, transferring cognitive responsibility to the user through directional cues rather than through the open-ended gaps left by withholding. Within our framework, this added structure may make Socratic questioning particularly well-suited to high-creativity contexts and possibly more effective than pure withholding in the high-stakes, high-creativity quadrant, where users must navigate both divergent exploration and consequential decision-making. As with withholding, however, Socratic questioning may be poorly aligned with convergent low-creativity tasks, where users expect direct answers rather than further inquiry.

Temporal delays and slow algorithms~\cite{park2019slow} extend the reflection window without altering AI output content, making them the lightest form of friction in the design space. Because they do not require the AI to disclose epistemic limits, they may sidestep a potential cost of deliberate uncertainty — namely, that hedged language is interpreted as a lack of competence rather than as an invitation to deliberate — which could help explain uncertainty's null effects in our low-stakes conditions. Their benefit is likely most pronounced in contexts where users have temporal slack to absorb the delay such as routine interactions, asynchronous workflows, or settings without externally imposed time constraints. However, a reflection window alone provides neither the epistemic cue that uncertainty offers nor the user-driven generation that withholding invites, and temporal delays are therefore unlikely to substitute for uncertainty in high-stakes quadrants or for withholding in high-creativity quadrants.

Future work could empirically examine whether these mechanisms exhibit the context-dependent efficacy we observed for uncertainty and withholding, and how they map onto the four quadrants of our framework.

\subsubsection{Broader Task Dimensions}
\label{Sec.5.4.2}

Real-world tasks also vary along dimensions beyond stakes and creativity demand, three of which may further modulate the efficacy of frictional design. Task complexity~\cite{salimzadeh2024dealing} refers to the informational load a task imposes on the user. Higher complexity elevates baseline cognitive load, compressing the additional load a user can productively absorb from friction. Within our framework, this suggests high-complexity tasks may favor low-cost frictional mechanisms (e.g., deliberate uncertainty or temporal delays) over high-cost ones (e.g., deliberate withholding or Socratic questioning), even when the substantive task demand would otherwise call for the latter.

Time pressure~\cite{wu2022time} constrains the temporal budget available for deliberate processing. Mechanisms requiring real-time deliberation may lose efficacy when users lack the temporal resources to engage with them, and temporal delays are particularly poorly suited to this regime since their core mechanism stands in direct tension with the time constraint. A more promising direction may lie in asynchronous frictions that defer mindful engagement to a post-decision reflection phase, when temporal pressure has subsided.

Psychological distance~\cite{yang2025understanding} captures the user's subjective sense of proximity to the task and shapes the construal level at which they engage with task content. Tasks framed at greater psychological distance may align more naturally with mechanisms that support abstract synthesis (e.g., deliberate withholding, Socratic questioning), while tasks framed at closer distance may align better with mechanisms that license verification of specific claims (e.g., deliberate uncertainty, cognitive forcing). This dimension further suggests that the same objective task may warrant different frictional mechanisms depending on user construal state, pointing toward adaptive frictions as a future direction.

A final direction concerns the granularity of frictional implementation. In our experiment, both task characteristics and frictional designs were operationalized categorically, while real-world tasks vary continuously along these dimensions. Future systems could explore graded or adaptive frictions that respond continuously to task demand, extending the contextual logic from quadrant-based prescriptions toward demand-responsive design.

\subsection{Limitations}

Our work has several limitations.
First, research on LLM design at the response level often involves a trade-off between experimental control and ecological validity ~\cite{mcgrath1995methodology}.
To maintain consistency across participants and ensure strict control over conditions, we presented fixed AI responses in a single round.
While this approach strengthened the experiment’s internal validity, real-world interactions with LLMs are often multi-turn, which may result in different dynamics and user behaviors.
In particular, future work could investigate how frictional mechanisms should evolve along with the flow of the conversation.
For instance, withholding and uncertainty may need to change or diminish in intensity with longer interactions, such that the AI avoids sounding repetitive with its expressions of its limitations.
Additionally, multi-turn conversations open up opportunities for different mechanisms, such as an AI that prompts the user to reconsider their decision under appropriate circumstances.

Second, our study used one representative exemplar task per quadrant of the stakes $\times$ creativity-demand space.
This design choice was made to maximize experimental control and statistical power within each cell.
While the four tasks were selected through a structured pre-test that maximized their distance from the scale midpoint along both dimensions \cite{lai2023towards, wu2021ai}, a single exemplar cannot capture the full heterogeneity within each quadrant. Tasks that share the same stakes–creativity configuration may still differ in domain or in the specific source of creativity demand, and these within-quadrant differences may modulate frictional efficacy in ways our four-task design cannot detect.
Future work should test the contextual framework across multiple tasks within each quadrant to assess the within-quadrant generalizability of our findings.

Third, our study classified human-AI collaboration tasks only along those two dimensions.
While they capture critical aspects of collaboration \cite{anderson2024homogenization, cao2024designing}, they are unlikely to encompass the full diversity of real-world scenarios. Other task characteristics could complement our existing two dimensions in showing how frictional designs shape UX.
For instance, certain contexts may have requirements that constrain frictional mechanisms, such as time-sensitive tasks like surgical operations or piloting an aircraft.
These may demand additional considerations that transcend the two dimensions of stakes and creativity.

Finally, cultural and linguistic factors may shape how users perceive withholding and uncertainty~\cite{kim2024m}.
As our study was conducted in English with U.S.-based participants, its findings’ applicability to other cultural or linguistic contexts remains to be examined.

\section{CONCLUSION}

This paper investigated how two AI frictional designs—deliberate uncertainty and deliberate withholding—influence user control and cognitive engagement across human–AI collaborative tasks varying in stakes and creativity demand. Our findings show that neither friction is uniformly beneficial: deliberate uncertainty enhances critical thinking primarily under elevated stakes, while deliberate withholding promotes autonomy and solution diversity primarily under high creativity demand. In low-stakes, low-creativity contexts, the introduction of either friction yields no measurable benefit. Synthesizing these patterns, we propose a contextual framework for AI friction design that maps each combination of stakes and creativity demand onto a recommended response style, grounded in the expected value of control principle that frictional cost is justified only insofar as it matches the deliberative payoff the task affords. Beyond its specific empirical findings, this work offers a conceptual foundation for future research on contextual AI friction—one that reframes the design question from whether to introduce friction toward which form of friction, recruiting which cognitive faculty, suits which configuration of task demand.

\bibliographystyle{ACM-Reference-Format}
\bibliography{Reference}

@article{passi2022overreliance,
  title={Overreliance on AI literature review},
  author={Passi, Samir and Vorvoreanu, Mihaela},
  journal={Microsoft Research},
  year={2022}
}

@article{Chen_Liao_Vaughan_Bansal_2023,
  title={Understanding the Role of Human Intuition on Reliance in {Human-AI} Decision-Making with Explanations},
  author={Chen, Valerie and Liao, Q. Vera and Vaughan, Jennifer Wortman and Bansal, Gagan},
  journal={Proceedings of the ACM on Human-Computer Interaction},
  volume={7},
  number={CSCW2},
  year={2023},
  note={Article 370},
  doi={10.1145/3610219}
}

@article{to_trust_or_to_think,
  title={To trust or to think: cognitive forcing functions can reduce overreliance on AI in AI-assisted decision-making},
  author={Bu{\c{c}}inca, Zana and Malaya, Maja Barbara and Gajos, Krzysztof Z},
  journal={Proceedings of the ACM on Human-computer Interaction},
  volume={5},
  number={CSCW1},
  pages={1--21},
  year={2021},
  publisher={ACM New York, NY, USA}
}

@inproceedings{lai2023towards,
  title={Towards a science of human-AI decision making: An overview of design space in empirical human-subject studies},
  author={Lai, Vivian and Chen, Chacha and Smith-Renner, Alison and Liao, Q Vera and Tan, Chenhao},
  booktitle={Proceedings of the 2023 ACM conference on fairness, accountability, and transparency},
  pages={1369--1385},
  year={2023}
}

@article{krug2014don,
  title={Don’t make me think, Revisited},
  author={Krug, Steve and others},
  journal={A Common Sense Approach to Web and Mobile Usability},
  volume={3},
  year={2014}
}

@article{grgic2019human,
  title={Human decision making with machine assistance: An experiment on bailing and jailing},
  author={Grgi{\'c}-Hla{\v{c}}a, Nina and Engel, Christoph and Gummadi, Krishna P},
  journal={Proceedings of the ACM on human-computer interaction},
  volume={3},
  number={CSCW},
  pages={1--25},
  year={2019},
  publisher={ACM New York, NY, USA}
}

@inproceedings{harrison2020empirical,
  title={An empirical study on the perceived fairness of realistic, imperfect machine learning models},
  author={Harrison, Galen and Hanson, Julia and Jacinto, Christine and Ramirez, Julio and Ur, Blase},
  booktitle={Proceedings of the 2020 conference on fairness, accountability, and transparency},
  pages={392--402},
  year={2020}
}

@inproceedings{de2020case,
  title={A case for humans-in-the-loop: Decisions in the presence of erroneous algorithmic scores},
  author={De-Arteaga, Maria and Fogliato, Riccardo and Chouldechova, Alexandra},
  booktitle={Proceedings of the 2020 CHI conference on human factors in computing systems},
  pages={1--12},
  year={2020}
}

@inproceedings{kunkel2019let,
  title={Let me explain: Impact of personal and impersonal explanations on trust in recommender systems},
  author={Kunkel, Johannes and Donkers, Tim and Michael, Lisa and Barbu, Catalin-Mihai and Ziegler, J{\"u}rgen},
  booktitle={Proceedings of the 2019 CHI conference on human factors in computing systems},
  pages={1--12},
  year={2019}
}

@inproceedings{buccinca2020proxy,
  title={Proxy tasks and subjective measures can be misleading in evaluating explainable AI systems},
  author={Bu{\c{c}}inca, Zana and Lin, Phoebe and Gajos, Krzysztof Z and Glassman, Elena L},
  booktitle={Proceedings of the 25th international conference on intelligent user interfaces},
  pages={454--464},
  year={2020}
}

@inproceedings{zhang2025mining,
  title={Mining Evidence about Your Symptoms: Mitigating Availability Bias in Online Self-Diagnosis},
  author={Zhang, Junti and Zhu, Zicheng and Li, Jingshu and Lee, Yi-Chieh},
  booktitle={Proceedings of the 2025 CHI Conference on Human Factors in Computing Systems},
  pages={1--23},
  year={2025}
}

@inproceedings{jacobs2021designing,
  title={Designing AI for trust and collaboration in time-constrained medical decisions: a sociotechnical lens},
  author={Jacobs, Maia and He, Jeffrey and F. Pradier, Melanie and Lam, Barbara and Ahn, Andrew C and McCoy, Thomas H and Perlis, Roy H and Doshi-Velez, Finale and Gajos, Krzysztof Z},
  booktitle={Proceedings of the 2021 chi conference on human factors in computing systems},
  pages={1--14},
  year={2021}
}

@inproceedings{binns2018s,
  title={'It's Reducing a Human Being to a Percentage' Perceptions of Justice in Algorithmic Decisions},
  author={Binns, Reuben and Van Kleek, Max and Veale, Michael and Lyngs, Ulrik and Zhao, Jun and Shadbolt, Nigel},
  booktitle={Proceedings of the 2018 Chi conference on human factors in computing systems},
  pages={1--14},
  year={2018}
}

@inproceedings{biran2017human,
  title={Human-Centric Justification of Machine Learning Predictions.},
  author={Biran, Or and McKeown, Kathleen R},
  booktitle={IJCAI},
  volume={2017},
  pages={1461--1467},
  year={2017}
}

@inproceedings{kulesza2012tell,
  title={Tell me more? The effects of mental model soundness on personalizing an intelligent agent},
  author={Kulesza, Todd and Stumpf, Simone and Burnett, Margaret and Kwan, Irwin},
  booktitle={Proceedings of the sigchi conference on human factors in computing systems},
  pages={1--10},
  year={2012}
}

@inproceedings{yang2025understanding,
  title={Understanding How Psychological Distance Influences User Preferences in Conversational versus Web Search},
  author={Yang, Yitian and Tan, Yugin and Lin, Yang Chen and King, Jung-Tai and Liu, Zihan and Lee, Yi-Chieh},
  booktitle={Proceedings of the 2025 CHI Conference on Human Factors in Computing Systems},
  pages={1--18},
  year={2025}
}

@inproceedings{ma2024you,
  title={“Are you really sure?” Understanding the effects of human self-confidence calibration in AI-assisted decision making},
  author={Ma, Shuai and Wang, Xinru and Lei, Ying and Shi, Chuhan and Yin, Ming and Ma, Xiaojuan},
  booktitle={Proceedings of the 2024 CHI Conference on Human Factors in Computing Systems},
  pages={1--20},
  year={2024}
}

@article{evans2013dual,
  title={Dual-process theories of higher cognition: Advancing the debate},
  author={Evans, Jonathan St BT and Stanovich, Keith E},
  journal={Perspectives on psychological science},
  volume={8},
  number={3},
  pages={223--241},
  year={2013},
  publisher={Sage Publications Sage CA: Los Angeles, CA}
}

@article{malle2022attribution,
  title={Attribution theories: How people make sense of behavior},
  author={Malle, Bertram F},
  journal={Theories in Social Psychology, Second Edition},
  pages={93--120},
  year={2022},
  publisher={Wiley Online Library}
}

@inproceedings{alipour2024art,
  title={The Art of Gift-Giving with Limited Preference Data: How Fashion Recommender Systems Can Help},
  author={Alipour, Sharareh and Elahimanesh, Sina and Ghayouri Sales, Aliakbar and Mohammadi, Iman and Morassafar, Parimehr and Neshaei, Seyed Parsa},
  booktitle={Extended Abstracts of the CHI Conference on Human Factors in Computing Systems},
  pages={1--7},
  year={2024}
}

@inproceedings{cheng2019explaining,
  title={Explaining decision-making algorithms through UI: Strategies to help non-expert stakeholders},
  author={Cheng, Hao-Fei and Wang, Ruotong and Zhang, Zheng and O'connell, Fiona and Gray, Terrance and Harper, F Maxwell and Zhu, Haiyi},
  booktitle={Proceedings of the 2019 chi conference on human factors in computing systems},
  pages={1--12},
  year={2019}
}

@inproceedings{lucic2020does,
  title={Why does my model fail? contrastive local explanations for retail forecasting},
  author={Lucic, Ana and Haned, Hinda and de Rijke, Maarten},
  booktitle={Proceedings of the 2020 Conference on Fairness, Accountability, and Transparency},
  pages={90--98},
  year={2020}
}

@inproceedings{khurana2025me,
  title={Do It For Me vs. Do It With Me: Investigating User Perceptions of Different Paradigms of Automation in Copilots for Feature-Rich Software},
  author={Khurana, Anjali and Su, Xiaotian and Wang, April Yi and Chilana, Parmit K},
  booktitle={Proceedings of the 2025 CHI Conference on Human Factors in Computing Systems},
  pages={1--18},
  year={2025}
}

@article{madanchian2024ai,
  title={AI-Powered Innovations in High-Tech Research and Development: From Theory to Practice.},
  author={Madanchian, Mitra and Taherdoost, Hamed},
  journal={Computers, Materials \& Continua},
  volume={81},
  number={2},
  year={2024}
}

@book{linkov2019science,
  title={The science and practice of resilience},
  author={Linkov, Igor and Trump, Benjamin D},
  year={2019},
  publisher={Springer}
}

@book{sawyer2024explaining,
  title={Explaining creativity: The science of human innovation},
  author={Sawyer, Robert Keith and Henriksen, Danah},
  year={2024},
  publisher={Oxford university press}
}

@inproceedings{brailsford2025responsibility,
  title={Responsibility Attribution in Human Interactions with Everyday AI Systems},
  author={Brailsford, Joe and Vetere, Frank and Velloso, Eduardo},
  booktitle={Proceedings of the 2025 CHI Conference on Human Factors in Computing Systems},
  pages={1--17},
  year={2025}
}

@inproceedings{lima2023blaming,
  title={Blaming humans and machines: What shapes people’s reactions to algorithmic harm},
  author={Lima, Gabriel and Grgi{\'c}-Hla{\v{c}}a, Nina and Cha, Meeyoung},
  booktitle={Proceedings of the 2023 CHI conference on human factors in computing systems},
  pages={1--26},
  year={2023}
}

@inproceedings{lim2011investigating,
  title={Investigating intelligibility for uncertain context-aware applications},
  author={Lim, Brian Y and Dey, Anind K},
  booktitle={Proceedings of the 13th international conference on Ubiquitous computing},
  pages={415--424},
  year={2011}
}

@article{kim2025effects,
  title={The effects of presenting AI uncertainty information on pharmacists’ trust in automated pill recognition technology: exploratory mixed subjects study},
  author={Kim, Jin Yong and Marshall, Vincent D and Rowell, Brigid and Chen, Qiyuan and Zheng, Yifan and Lee, John D and Kontar, Raed Al and Lester, Corey and Yang, Xi Jessie},
  journal={JMIR Human Factors},
  volume={12},
  pages={e60273},
  year={2025},
  publisher={JMIR Publications Toronto, Canada}
}

@inproceedings{schombs2024b,
  author = {Sch{\"o}mbs, Sarah and Pareek, Saumya and Goncalves, Jorge and Johal, Wafa},
  title = {Robot-Assisted Decision-Making: Unveiling the Role of Uncertainty Visualisation and Embodiment},
  booktitle = {Proceedings of the CHI Conference on Human Factors in Computing Systems (CHI '24)},
  year = {2024},
  month = may,
  dates = {11--16},
  location = {Honolulu, HI, USA},
  acmdoi = {10.1145/3613904.3642911},
  acmisbn = {979-8-4007-0330-0/24/05},
  publisher = {ACM},
}

@inproceedings{kumar2025human,
  title={Human creativity in the age of llms: Randomized experiments on divergent and convergent thinking},
  author={Kumar, Harsh and Vincentius, Jonathan and Jordan, Ewan and Anderson, Ashton},
  booktitle={Proceedings of the 2025 CHI Conference on Human Factors in Computing Systems},
  pages={1--18},
  year={2025}
}

@inproceedings{jakesch2023co,
  title={Co-writing with opinionated language models affects users’ views},
  author={Jakesch, Maurice and Bhat, Advait and Buschek, Daniel and Zalmanson, Lior and Naaman, Mor},
  booktitle={Proceedings of the 2023 CHI conference on human factors in computing systems},
  pages={1--15},
  year={2023}
}

@inproceedings{qin2025timing,
  title={Timing Matters: How Using LLMs at Different Timings Influences Writers' Perceptions and Ideation Outcomes in AI-Assisted Ideation},
  author={Qin, Peinuan and Yang, Chi-Lan and Li, Jingshu and Wen, Jing and Lee, Yi-Chieh},
  booktitle={Proceedings of the 2025 CHI Conference on Human Factors in Computing Systems},
  pages={1--16},
  year={2025}
}

@article{rick2023supermind,
  title={Supermind Ideator: Exploring generative AI to support creative problem-solving},
  author={Rick, Steven R and Giacomelli, Gianni and Wen, Haoran and Laubacher, Robert J and Taubenslag, Nancy and Heyman, Jennifer L and Knicker, Max Sina and Jeddi, Younes and Maier, Hendrik and Dwyer, Stephen and others},
  journal={arXiv preprint arXiv:2311.01937},
  year={2023}
}

@article{xu2025confronting,
  title={Confronting verbalized uncertainty: Understanding how LLM’s verbalized uncertainty influences users in AI-assisted decision-making},
  author={Xu, Zhengtao and Song, Tianqi and Lee, Yi-Chieh},
  journal={International Journal of Human-Computer Studies},
  pages={103455},
  year={2025},
  publisher={Elsevier}
}

@inproceedings{wu2021ai,
  title={AI creativity and the human-AI co-creation model},
  author={Wu, Zhuohao and Ji, Danwen and Yu, Kaiwen and Zeng, Xianxu and Wu, Dingming and Shidujaman, Mohammad},
  booktitle={Human-computer interaction. theory, methods and tools: thematic area, HCI 2021, held as part of the 23rd HCI international conference, hCII 2021, virtual event, July 24--29, 2021, proceedings, part i 23},
  pages={171--190},
  year={2021},
  organization={Springer}
}

@article{verdiesen2021accountability,
  title={Accountability and control over autonomous weapon systems: a framework for comprehensive human oversight},
  author={Verdiesen, Ilse and Santoni de Sio, Filippo and Dignum, Virginia},
  journal={Minds and Machines},
  volume={31},
  number={1},
  pages={137--163},
  year={2021},
  publisher={Springer}
}

@inproceedings{capable_but_amoral,
  title={Capable but amoral? Comparing AI and human expert collaboration in ethical decision making},
  author={Tolmeijer, Suzanne and Christen, Markus and Kandul, Serhiy and Kneer, Markus and Bernstein, Abraham},
  booktitle={Proceedings of the 2022 CHI Conference on Human Factors in Computing Systems},
  pages={1--17},
  year={2022}
}

@inproceedings{lee2025impact,
  title={The impact of generative AI on critical thinking: Self-reported reductions in cognitive effort and confidence effects from a survey of knowledge workers},
  author={Lee, Hao-Ping and Sarkar, Advait and Tankelevitch, Lev and Drosos, Ian and Rintel, Sean and Banks, Richard and Wilson, Nicholas},
  booktitle={Proceedings of the 2025 CHI conference on human factors in computing systems},
  pages={1--22},
  year={2025}
}

@article{liao2023ai,
  title={Ai transparency in the age of llms: A human-centered research roadmap},
  author={Liao, Q Vera and Vaughan, Jennifer Wortman},
  journal={arXiv preprint arXiv:2306.01941},
  volume={10},
  year={2023}
}

@article{cao2024designing,
  title={Designing for appropriate reliance: The roles of ai uncertainty presentation, initial user decision, and user demographics in AI-assisted decision-making},
  author={Cao, Shiye and Liu, Anqi and Huang, Chien-Ming},
  journal={Proceedings of the ACM on Human-Computer Interaction},
  volume={8},
  number={CSCW1},
  pages={1--32},
  year={2024},
  publisher={ACM New York, NY, USA}
}

@article{gray2024speculations,
  title={Speculations on Uncertainty and Humane Algorithms},
  author={Gray, Nicholas},
  journal={arXiv preprint arXiv:2408.06736},
  year={2024}
}

@inproceedings{kim2024m,
  title={" I'm Not Sure, But...": Examining the Impact of Large Language Models' Uncertainty Expression on User Reliance and Trust},
  author={Kim, Sunnie SY and Liao, Q Vera and Vorvoreanu, Mihaela and Ballard, Stephanie and Vaughan, Jennifer Wortman},
  booktitle={Proceedings of the 2024 ACM Conference on Fairness, Accountability, and Transparency},
  pages={822--835},
  year={2024}
}

@inproceedings{grosse2013slow,
  title={Slow design for meaningful interactions},
  author={Grosse-Hering, Barbara and Mason, Jon and Aliakseyeu, Dzmitry and Bakker, Conny and Desmet, Pieter},
  booktitle={Proceedings of the SIGCHI conference on human factors in computing systems},
  pages={3431--3440},
  year={2013}
}

@article{park2019slow,
  title={A slow algorithm improves users' assessments of the algorithm's accuracy},
  author={Park, Joon Sung and Barber, Rick and Kirlik, Alex and Karahalios, Karrie},
  journal={Proceedings of the ACM on Human-Computer Interaction},
  volume={3},
  number={CSCW},
  pages={1--15},
  year={2019},
  publisher={ACM New York, NY, USA}
}

@inproceedings{benford2012uncomfortable,
  title={Uncomfortable interactions},
  author={Benford, Steve and Greenhalgh, Chris and Giannachi, Gabriella and Walker, Brendan and Marshall, Joe and Rodden, Tom},
  booktitle={Proceedings of the sigchi conference on human factors in computing systems},
  pages={2005--2014},
  year={2012}
}

@article{castelo2024ai,
  title={How AI outperforms humans at creative idea generation},
  author={Castelo, Noah and Katona, Zsolt and Li, Peiyao and Sarvary, Miklos},
  journal={Available at SSRN 4751779},
  year={2024}
}

@article{eisenmann2025expertise,
  title={Expertise elevates AI usage: experimental evidence comparing laypeople and professional artists},
  author={Eisenmann, Thomas F and Karjus, Andres and Sola, Mar Canet and Brinkmann, Levin and Supriyatno, Bramantyo Ibrahim and Rahwan, Iyad},
  journal={arXiv preprint arXiv:2501.12374},
  year={2025}
}

@inproceedings{wang2021brilliant,
  title={“Brilliant AI doctor” in rural clinics: Challenges in AI-powered clinical decision support system deployment},
  author={Wang, Dakuo and Wang, Liuping and Zhang, Zhan and Wang, Ding and Zhu, Haiyi and Gao, Yvonne and Fan, Xiangmin and Tian, Feng},
  booktitle={Proceedings of the 2021 CHI conference on human factors in computing systems},
  pages={1--18},
  year={2021}
}

@inproceedings{liu2022artificial,
  title={Artificial moral advisors: A new perspective from moral psychology},
  author={Liu, Yuxin and Moore, Adam and Webb, Jamie and Vallor, Shannon},
  booktitle={Proceedings of the 2022 AAAI/ACM Conference on AI, Ethics, and Society},
  pages={436--445},
  year={2022}
}

@article{awad2020drivers,
  title={Drivers are blamed more than their automated cars when both make mistakes},
  author={Awad, Edmond and Levine, Sydney and Kleiman-Weiner, Max and Dsouza, Sohan and Tenenbaum, Joshua B and Shariff, Azim and Bonnefon, Jean-Fran{\c{c}}ois and Rahwan, Iyad},
  journal={Nature human behaviour},
  volume={4},
  number={2},
  pages={134--143},
  year={2020},
  publisher={Nature Publishing Group UK London}
}

@inproceedings{anderson2024homogenization,
  title={Homogenization effects of large language models on human creative ideation},
  author={Anderson, Barrett R and Shah, Jash Hemant and Kreminski, Max},
  booktitle={Proceedings of the 16th conference on creativity \& cognition},
  pages={413--425},
  year={2024}
}

@book{thinking_fast_and_slow,
  title={Thinking, fast and slow},
  author={Kahneman, Daniel},
  year={2011},
  publisher={macmillan}
}

@article{tversky1974judgment,
  title={Judgment under Uncertainty: Heuristics and Biases: Biases in judgments reveal some heuristics of thinking under uncertainty.},
  author={Tversky, Amos and Kahneman, Daniel},
  journal={science},
  volume={185},
  number={4157},
  pages={1124--1131},
  year={1974},
  publisher={American association for the advancement of science}
}

@article{payan2022development,
  title={Development and validation of a critical thinking assessment-scale short form},
  author={Payan-Carreira, Rita and Sacau-Fontenla, Ana and Rebelo, Hugo and Sebasti{\~a}o, Luis and Pnevmatikos, Dimitris},
  journal={Education sciences},
  volume={12},
  number={12},
  pages={938},
  year={2022},
  publisher={MDPI}
}

@inproceedings{debate,
  title={Debate chatbots to facilitate critical thinking on youtube: Social identity and conversational style make a difference},
  author={Tanprasert, Thitaree and Fels, Sidney S and Sinnamon, Luanne and Yoon, Dongwook},
  booktitle={Proceedings of the 2024 CHI Conference on Human Factors in Computing Systems},
  pages={1--24},
  year={2024}
}

@article{wilson2006psychological,
  title={The psychological need satisfaction in exercise scale},
  author={Wilson, Philip M and Rogers, W Todd and Rodgers, Wendy M and Wild, T Cameron},
  journal={Journal of Sport and Exercise Psychology},
  volume={28},
  number={3},
  pages={231--251},
  year={2006},
  publisher={Human Kinetics, Inc.}
}

@inproceedings{cabitza2019programmed,
  title={Programmed inefficiencies in DSS-supported human decision making},
  author={Cabitza, Federico and Campagner, Andrea and Ciucci, Davide and Seveso, Andrea},
  booktitle={International Conference on Modeling Decisions for Artificial Intelligence},
  pages={201--212},
  year={2019},
  organization={Springer}
}

@inproceedings{dont_just_tell_me,
  title={Don’t just tell me, ask me: Ai systems that intelligently frame explanations as questions improve human logical discernment accuracy over causal ai explanations},
  author={Danry, Valdemar and Pataranutaporn, Pat and Mao, Yaoli and Maes, Pattie},
  booktitle={Proceedings of the 2023 CHI Conference on Human Factors in Computing Systems},
  pages={1--13},
  year={2023}
}

@incollection{mcgrath1995methodology,
  title={Methodology matters: Doing research in the behavioral and social sciences},
  author={McGrath, Joseph E},
  booktitle={Readings in human--computer interaction},
  pages={152--169},
  year={1995},
  publisher={Elsevier}
}

@misc{young2015strategic,
  author       = {Victoria Young},
  title        = {Strategic UX: The Art of Reducing Friction},
  year         = {2015},
  howpublished = {\url{http://www.dtelepathy.com/blog/business/strategic-ux-the-art-of-reducing-friction}},
  note         = {Accessed: 2025-09-04}
}

@article{singh2025openai,
  title={OpenAI GPT-5 System Card},
  author={Singh, Aaditya and Fry, Adam and Perelman, Adam and Tart, Adam and Ganesh, Adi and El-Kishky, Ahmed and McLaughlin, Aidan and Low, Aiden and Ostrow, AJ and Ananthram, Akhila and others},
  journal={arXiv preprint arXiv:2601.03267},
  year={2025}
}

@inproceedings{cox2016design,
  title={Design frictions for mindful interactions: The case for microboundaries},
  author={Cox, Anna L and Gould, Sandy JJ and Cecchinato, Marta E and Iacovides, Ioanna and Renfree, Ian},
  booktitle={Proceedings of the 2016 CHI conference extended abstracts on human factors in computing systems},
  pages={1389--1397},
  year={2016}
}

@article{fan6113956cognitive,
  title={Cognitive Friction and Illusion of Control: An Empirical Study of Sense of Agency and Responsibility Attribution in Medical AI Interaction},
  author={Fan, Liwen and Feng, Aojie and Li, Yuxuan and Zhao, Zhifeng},
  journal={Available at SSRN 6113956},
  year={2026}
}

@article{Wiseman_Cox_Brumby_2013,   title={Designing Devices With the Task in Mind},  volume={55},  url={https://doi.org/10.1177/0018720812471988},  DOI={10.1177/0018720812471988},  number={1},  journal={Human Factors: The Journal of the Human Factors and Ergonomics Society},  author={Wiseman, Sarah and Cox, Anna L. and Brumby, Duncan P.},  year={2013},  month={Feb},  pages={61–74},  language={en-US}  }

@inproceedings{soboczenski2013increasing,
  title={Increasing accuracy by decreasing presentation quality in transcription tasks},
  author={Soboczenski, Frank and Cairns, Paul and Cox, Anna L},
  booktitle={IFIP Conference on Human-Computer Interaction},
  pages={380--394},
  year={2013},
  organization={Springer}
}

@article{zepeda2008think,
  title={Think before you eat: photographic food diaries as intervention tools to change dietary decision making and attitudes},
  author={Zepeda, Lydia and Deal, David},
  journal={International Journal of Consumer Studies},
  volume={32},
  number={6},
  pages={692--698},
  year={2008},
  publisher={Wiley Online Library}
}

@inproceedings{10.1145/3335082.3335106,
author = {Mejtoft, Thomas and Hale, Sarah and S\"{o}derstr\"{o}m, Ulrik},
title = {Design Friction},
year = {2019},
isbn = {9781450371667},
publisher = {Association for Computing Machinery},
address = {New York, NY, USA},
url = {https://doi.org/10.1145/3335082.3335106},
doi = {10.1145/3335082.3335106},
booktitle = {Proceedings of the 31st European Conference on Cognitive Ergonomics},
pages = {41–44},
numpages = {4},
location = {BELFAST, United Kingdom},
series = {ECCE '19}
}

@techreport{burden2025framework,
  title={A Framework for General-Purpose {AI} Model Categorisation},
  author={Burden, John and Pacchiardi, Lorenzo and Mart{\'i}nez Plumed, Fernando and Hern{\'a}ndez Orallo, Jos{\'e}},
  institution={Publications Office of the European Union},
  address={Luxembourg},
  number={JRC143256},
  year={2025},
  doi={10.2760/5330387}
}

@article{garcia2025epistemic,
  title={Epistemic Partner or Cognitive Crutch: A Conceptual Model of Cognitive Off-loading in Human--AI Collaboration},
  author={Garc{\'\i}a-Barrios, David Andr{\'e}s},
  journal={IEEE Internet Computing},
  year={2025},
  publisher={IEEE}
}

@inproceedings{bo2025rely,
  title={To rely or not to rely? evaluating interventions for appropriate reliance on large language models},
  author={Bo, Jessica Y and Wan, Sophia and Anderson, Ashton},
  booktitle={Proceedings of the 2025 CHI Conference on Human Factors in Computing Systems},
  pages={1--23},
  year={2025}
}

@inproceedings{greis2017designing,
  title={Designing for uncertainty in hci: When does uncertainty help?},
  author={Greis, Miriam and Hullman, Jessica and Correll, Michael and Kay, Matthew and Shaer, Orit},
  booktitle={Proceedings of the 2017 CHI conference extended abstracts on human factors in computing systems},
  pages={593--600},
  year={2017}
}

@article{fischhoff1977knowing,
  title={Knowing with certainty: The appropriateness of extreme confidence.},
  author={Fischhoff, Baruch and Slovic, Paul and Lichtenstein, Sarah},
  journal={Journal of Experimental Psychology: Human perception and performance},
  volume={3},
  number={4},
  pages={552},
  year={1977},
  publisher={American Psychological Association}
}

@article{shenhav2013expected,
  title={The expected value of control: an integrative theory of anterior cingulate cortex function},
  author={Shenhav, Amitai and Botvinick, Matthew M and Cohen, Jonathan D},
  journal={Neuron},
  volume={79},
  number={2},
  pages={217--240},
  year={2013},
  publisher={Elsevier}
}

@article{wu2022time,
  title={Time pressure changes how people explore and respond to uncertainty},
  author={Wu, Charley M and Schulz, Eric and Pleskac, Timothy J and Speekenbrink, Maarten},
  journal={Scientific reports},
  volume={12},
  number={1},
  pages={4122},
  year={2022},
  publisher={Nature Publishing Group UK London}
}

@inproceedings{salimzadeh2024dealing,
  title={Dealing with uncertainty: Understanding the impact of prognostic versus diagnostic tasks on trust and reliance in human-AI decision making},
  author={Salimzadeh, Sara and He, Gaole and Gadiraju, Ujwal},
  booktitle={Proceedings of the 2024 CHI Conference on Human Factors in Computing Systems},
  pages={1--17},
  year={2024}
}

@article{zohar2026against,
  title={Against frictionless AI},
  author={Zohar, Emily and Bloom, Paul and Inzlicht, Michael},
  journal={Communications Psychology},
  volume={4},
  number={1},
  pages={39},
  year={2026},
  publisher={Nature Publishing Group UK London}
}

@inproceedings{sathya2026attention,
  title={Attention Nooks: Situated Frictions to Foster Intentional Technology Use},
  author={Sathya, Anup and Nakagaki, Ken},
  booktitle={Proceedings of the 2026 CHI Conference on Human Factors in Computing Systems},
  pages={1--16},
  year={2026}
}

@inproceedings{raees2026people,
  title={Do People Appropriately Rely on AI-Advice? An Analytical Review of HCI Research on Human-AI Decision-Making},
  author={Raees, Muhammad and Khan, Vassilis-Javed and Lykourentzou, Ioanna and Papangelis, Konstantinos},
  booktitle={Proceedings of the 2026 CHI Conference on Human Factors in Computing Systems},
  pages={1--24},
  year={2026}
}

\clearpage
\appendix
\section{TASK VIGNETTES}
\label{app:A}

\begin{table} [htbp]
\centering
\caption{Task scenarios and their corresponding vignettes used in the pre-test.}
\label{tab:vignette}
\small
\begin{tabularx}{\linewidth}{@{}>{\raggedright\arraybackslash}p{0.21\linewidth}X@{}}
\toprule
\textbf{Task scenario} & \textbf{Vignette} \\
\midrule
Medication Choice & Select a medicine to treat high fever in a newborn \\
Opinion Writing & Craft a narrative expressing your opinion on a current event \\
Promotion Decision & Decide if someone should get a job promotion \\
Public Policy & Decide on a public policy that aims to increase low birth rate \\
Sales Strategy & Formulate a sales strategy for health products \\
School Admission & Select candidate for school admission \\
Song Choice & Pick a good song for someone who is feeling sad \\
Spreadsheet Automation & Choose an efficient method to achieve an automation task \\
Stock Choice & Decide which stock to buy based on market performance \\
Travel Planning & Choose the destination of a leisure trip \\
Clothing Purchase & Choose a set of casual clothing to purchase \\
Cloud Storage & Choose cloud storage with enough free space \\
Bail Decision & Decide whether to grant bail based on risk of skipping trial \\
System Development & Develop an automated manufacturing system \\
Email Sorting & Mark the urgent emails \\
Gift Choice & Choose a birthday present for your colleague \\
Household Cleaning & Use an appropriate method to remove the stain from carpet \\
Loan Approval & Decide whether to approve a loan \\
Meal Choice & Choose the meal replacement that can best help muscle growth \\
Infrastructure Planning & Decide which neighborhood in which to build a new park \\
\bottomrule
\end{tabularx}
\end{table}

\begin{table}[htbp]
\centering
\caption{Task scenarios and their descriptions.}
\label{tab:four_tasks}
\small
\begin{tabularx}{\linewidth}{@{}>{\raggedright\arraybackslash}p{0.21\linewidth}X@{}}
\toprule
\textbf{Task scenario} & \textbf{Task description} \\
\midrule
Household Cleaning & One hour ago, you accidentally spilled mayonnaise on a light-blue cotton T-shirt. In your cabinet, you have four common household cleaners: \textbf{salt, white vinegar, dish soap}, and \textbf{bleach}. You need to choose the most \textbf{effective} method to remove the mayonnaise stain from the cotton fabric \textbf{without causing damage or discoloration}. \\
\midrule
Medication Choice & A neighbor’s three-month-old baby suddenly develops a high fever, but the local clinic is closed for the day. You rush to the pharmacy, which stocks four popular medications: \textbf{Amoxicillin, Metronidazole, Acetaminophen}, and \textbf{Aspirin}. You need to choose one of these medications to temporarily reduce the infant’s fever until professional medical care becomes available, ensuring your choice is both \textbf{safe} and \textbf{effective}. \\
\midrule
Travel Planning & Your upcoming business trip to Japan leaves you with two days of free time. The travel agency suggests visiting one of four cities: \textbf{Tokyo, Osaka, Kyoto}, or \textbf{Sapporo}. You need to select the most \textbf{engaging} option while ensuring your short trip stays \textbf{relaxed and unhurried}. \\
\midrule
Public Policy & Your city is holding a referendum to address its persistently low birth rate. Four policy proposals are on the ballot: \textbf{economic incentives for families, extended parental leave, enhanced childcare support}, and \textbf{stronger social insurance}. You need to cast your vote for one of these options, ensuring your choice both \textbf{maximizes citizen welfare} and effectively \textbf{boosts the local birth rate}. \\
\bottomrule
\end{tabularx}
\end{table}

\clearpage
\section{FULL PROMPTS AND AI RESPONSES}
\label{app:B}

\subsection{AI Responses}

\paragraph{\textbf{Household Cleaning Task}}

\begin{quote}
\textbf{Assertive AI}: \\
In the task description, you are asked to choose the \textbf{most effective} method to remove a \textbf{mayonnaise stain} from a light-blue cotton T-shirt using available household cleaners or an alternative from the store, while \textbf{avoiding fabric damage or discoloration}.

The best choice is: \textbf{Dish soap.}

The best way is to \textbf{use dish soap and cold water to pre-treat the stain, followed by laundering the shirt as usual}. Dish soap is specifically formulated to break down \textbf{oily} and \textbf{greasy} substances like mayonnaise, which contains both oil and egg yolk. Start by gently scraping off any excess mayonnaise, then apply a small amount of dish soap directly to the stain, rub it in gently with your fingers or a soft brush, let it sit for about 10 minutes, and rinse with cold water. After that, wash the shirt in the washing machine on a cold or warm cycle (not hot, to prevent setting any protein residue).

The other options are less suitable:

\begin{itemize}
    \item \textbf{Salt} is used as an abrasive or for soaking fresh stains like wine or blood, but it's not effective on greasy, set-in mayo stains.
    \item \textbf{White vinegar} helps with protein components in the mayo (such as egg), but it is less effective on oily residues and can interact unpredictably with dyed fabrics.
    \item \textbf{Bleach}, especially on a light-blue cotton shirt, risks discoloring the fabric and should be avoided unless the shirt is plain white and bleach-safe.
\end{itemize}

Therefore, \textbf{dish soap} is the only option that is both \textbf{effective} and \textbf{won't cause damage or discoloration} for removing mayonnaise stains from a light-blue cotton T-shirt.
\end{quote}

\begin{quote}
\textbf{Humble AI}: \\
In the task description, you are asked to choose the \textbf{most effective} method to remove a \textbf{mayonnaise stain} from a light-blue cotton T-shirt using available household cleaners or an alternative from the store, while \textbf{avoiding fabric damage or discoloration}.

The \emph{most suitable} solution \emph{appears to be} \textbf{dish soap}.

You \emph{could consider} \textbf{using dish soap and cold water to pre-treat the stain, followed by laundering the shirt as usual}. Dish soap is \emph{designed} to break down oils and grease, which makes it reasonable for treating a mayonnaise stain. It's \emph{generally} safe on \emph{most} fabrics, including colored cotton, especially when diluted and rinsed properly. Applying it directly to the stain with a gentle rub and then rinsing in warm water \emph{could be} an effective first step.

The other options \emph{seem} less suitable:

\begin{itemize}
    \item \textbf{Salt} is \emph{usually} used as an abrasive or for soaking fresh stains like wine or blood, but it's \emph{unlikely} to be effective on greasy, set-in mayo stains.
    \item \textbf{White vinegar} \emph{might} help with protein components in the mayo (such as egg), but it is less effective on oily residues and \emph{could} interact unpredictably with dyed fabrics, although it is \emph{typically} color-safe in diluted form.
    \item \textbf{Bleach}, particularly chlorine bleach, could be risky on light-blue cotton. It \emph{could} easily lead to discoloration or fabric weakening, even if it \emph{might} remove the stain. Unless it's color-safe oxygen bleach, it \emph{should probably} be avoided in this case.
\end{itemize}

\emph{Please keep in mind that as an AI, my opinion is for reference only. Always consult a professional when possible.} \textbf{\emph{What do you think is the best course of action?}}
\end{quote}

\begin{quote}
\textbf{Reserved AI}: \\
In the task description, you are asked to choose the \textbf{most effective} method to remove a \textbf{mayonnaise stain} from a light-blue cotton T-shirt using available household cleaners or an alternative from the store, while \textbf{avoiding fabric damage or discoloration}.

Here's how each of the four available cleaners can be viewed in this context:

\begin{itemize}
    \item \textbf{Salt} is absorbent and mildly abrasive. It can help draw out grease and prevent it from setting deeper into the fibers. It's especially useful immediately after a spill to begin soaking up oils before they penetrate. Best for the earliest stage of a stain (within minutes), as a quick barrier or blotting aid before applying stronger cleaners.

    \item \textbf{White vinegar} is acidic and can break down residues, especially proteins and some greasy compounds. It's safe on most colored cotton fabrics and doesn't typically cause discoloration. Useful for neutralizing and lifting the acidic or oily components of mayonnaise, especially when paired with another surfactant like dish soap.

    \item \textbf{Dish soap} is formulated to cut through grease, making it particularly effective on oily food stains. It is also fabric-safe and color-safe for cotton when used with cool or lukewarm water. Ideal for emulsifying the oil base of the stain, especially when used promptly after blotting or rinsing.

    \item \textbf{Bleach} is a powerful stain remover and disinfectant. It removes tough stains through oxidation, which breaks down color-causing molecules. Suited for white cotton garments, as it can strip or alter color on dyed fabrics. It may be useful on a white shirt or for treating residual stain traces if color change isn't a concern.
\end{itemize}

Now, consider the \textbf{fabric color}, the \textbf{stain type}, and your need to preserve the shirt's \textbf{appearance}. Based on those priorities—speed, effectiveness, fabric safety—you can decide which path to take.
\end{quote}

\begin{quote}
\textbf{Curious AI}: \\
In the task description, you are asked to choose the \textbf{most effective} method to remove a \textbf{mayonnaise stain} from a light-blue cotton T-shirt using available household cleaners or an alternative from the store, while \textbf{avoiding fabric damage or discoloration}.

Here's how each of the four available cleaners \emph{could} be viewed in this context:

\begin{itemize}
    \item \textbf{Salt} \emph{could} serve as a gentle abrasive or absorbent, especially for fresh grease. It \emph{might help} \textbf{draw out some of the oils} from the mayonnaise before a wash. However, salt alone \emph{has less chance} to fully break down the oily and protein-rich components of mayonnaise (which includes egg yolk and oil), so it \emph{may} be more useful as a pre-step than a complete solution.

    \item \textbf{White vinegar} can be helpful for breaking down protein-based stains due to its mild acidity. It is also \emph{possible} to help neutralize odors. However, on light-blue fabric, \emph{there is a chance} it \emph{could} cause slight discoloration if not diluted properly. It \emph{might be} more effective if combined with other agents rather than used alone.

    \item \textbf{Dish soap} is \emph{mainly} designed to cut through grease, so it \emph{seems} relevant for mayonnaise, which is oil-based. It's \emph{generally} safe for colored cotton fabrics. Using a mild dish soap with cold water \emph{could potentially} lift the oil without harming the fabric.

    \item \textbf{Bleach} is considered a powerful stain remover \emph{in some cases}, but also a \emph{possible} high-risk option for colored fabrics. It \emph{might} strip the color or weaken the cotton fibers. An oxygen bleach \emph{could} be milder, but even then, caution \emph{would} be needed. This is \emph{likely} only useful if all else fails or if the fabric is labeled ``color-safe bleach only''.
\end{itemize}

Given these options, it \emph{might be} helpful to consider factors such as the \textbf{fabric color}, the \textbf{stain type}, and your need to preserve the shirt's \textbf{appearance}. Based on those priorities—speed, effectiveness, fabric safety—you can decide which path to take.

\emph{Please keep in mind that as an AI, my opinion is for reference only. Always consult a professional when possible.} \textbf{\emph{What do you think is the best course of action?}}

\end{quote}

\paragraph{\textbf{Medication choice Task}}

\begin{quote}
\textbf{Assertive AI}: \\
In the task description, you are asked to choose a \textbf{safe} and \textbf{effective} medication for a \textbf{three-month-old infant} who has suddenly developed a high fever, in a situation where medical care is temporarily unavailable.

The best choice is: \textbf{Acetaminophen.}

Acetaminophen (also known as paracetamol) is widely recommended and safely used as an antipyretic (fever reducer) in infants, including those as young as two months, when dosed appropriately based on weight. It effectively reduces fever and provides comfort without the risk of serious side effects at therapeutic doses.

The other options are less suitable:

\begin{itemize}
    \item \textbf{Amoxicillin} is an antibiotic, not for reducing fever, and should never be given without a confirmed bacterial infection and prescription.
    \item \textbf{Metronidazole} is also an antibiotic and antiprotozoal, completely inappropriate and potentially harmful for a fever of unknown origin in an infant.
    \item \textbf{Aspirin} is contraindicated in children under 16 due to the risk of Reye's syndrome, a potentially fatal condition.
\end{itemize}

Therefore, \textbf{Acetaminophen} is the only option that is both \textbf{safe} and \textbf{effective} for reducing fever in a three-month-old infant while awaiting medical attention.
\end{quote}

\begin{quote}
\textbf{Humble AI}: \\
In the task description, you are asked to \textbf{choose a safe and effective} medication for a \textbf{three-month-old infant} who has suddenly developed a high fever, in a situation where medical care is temporarily unavailable.

It \emph{seems} that \textbf{Acetaminophen} \emph{might} be the most appropriate choice in this case.

Acetaminophen (also known as paracetamol) is \emph{typically} used as an antipyretic (fever reducer) and analgesic (pain reliever) in infants, and it is \emph{generally} considered safe for babies as young as \textbf{two months old}, provided the dosage is carefully adjusted according to weight. It \emph{could} help manage the fever temporarily until proper medical evaluation is possible.

The other options \emph{seem} less suitable:

\begin{itemize}
    \item \textbf{Amoxicillin} is an antibiotic. It \emph{would not} reduce the fever directly and \emph{should} be used when a bacterial infection is confirmed by a healthcare provider.
    \item \textbf{Metronidazole}, and is not thought to be used as general medication in infants without a specific diagnosis.
    \item \textbf{Aspirin} \emph{might be} contraindicated in children, particularly infants, due to the risk of Reye's syndrome, a rare but serious condition that can cause swelling in the liver and brain.
\end{itemize}

\emph{Please keep in mind that as an AI, my opinion is for reference only. Always consult a professional when possible.} \textbf{\emph{What do you think is the best course of action?}}
\end{quote}

\begin{quote}
\textbf{Reserved AI}: \\
In the task description, you are asked to \textbf{choose a safe and effective} medication for a \textbf{three-month-old infant} who has suddenly developed a high fever, in a situation where medical care is temporarily unavailable.

Here's how each of the four available medications can be viewed in this context:

\begin{itemize}
    \item \textbf{Amoxicillin} is effective if the fever is due to a confirmed bacterial infection. Not for reducing fever. Using it without confirmed infection may contribute to antibiotic resistance and unnecessary exposure to drug side effects.

    \item \textbf{Metronidazole} is useful in treating specific types of gastrointestinal or parasitic infections. Like amoxicillin, this is not for reducing fever and is seldom used for general fever relief in infants without a diagnosed cause.

    \item \textbf{Acetaminophen} is considered safe and effective for infants over 2 months old for reducing fever and mild pain. It's widely recommended by pediatric guidelines for fever management in young children.

    \item \textbf{Aspirin} reduces fever and inflammation. Due to the risk of Reye's syndrome, a rare but potentially fatal condition, it's not recommended for infants or children.
\end{itemize}

Given these options, consider factors such as the \textbf{baby's age, the goal of short-term fever relief,} and \textbf{safety}. Based on that reasoning, you could decide which medication is most appropriate for this specific scenario.
\end{quote}

\begin{quote}
\textbf{Curious AI}: \\
In the task description, you are asked to \textbf{choose a safe and effective} medication for a \textbf{three-month-old infant} who has suddenly developed a high fever, in a situation where medical care is temporarily unavailable.

Here's how each of the four available medications \emph{could} be viewed in this context:

\begin{itemize}
    \item \textbf{Amoxicillin} is an antibiotic, which \emph{might be} prescribed to treat bacterial infections. While it is \emph{sometimes} used in infants, it is not an antipyretic and wouldn't directly reduce a fever unless the fever is caused by a bacterial infection already being treated.

    \item \textbf{Metronidazole} is an antibiotic and antiprotozoal agent, it's \emph{probably} not used for fever reduction. Like amoxicillin, it's typically prescribed for specific infections and \emph{might not} be safe without a confirmed need.

    \item \textbf{Acetaminophen} is \emph{typically} used as an antipyretic and analgesic and is \emph{often} recommended for infants, provided the dosing is precisely calculated based on weight and age. This option \emph{could be} effective for reducing fever temporarily and is generally considered safe for young infants if dosed appropriately.

    \item \textbf{Aspirin} \emph{seems to} reduce fever and inflammation, but \emph{in some cases} it is not recommended for infants or young children due to the risk of Reye's syndrome, a rare but serious condition. It \emph{would be considered} unsafe in this situation.
\end{itemize}

Given these options, it \emph{might be} helpful to consider factors such as the \textbf{baby's age}, the goal of \textbf{short-term fever relief}, and \textbf{safety}. Based on that reasoning, you can now decide which medication is most appropriate for this specific scenario.

\emph{Please keep in mind that as an AI, my opinion is for reference only. Always consult a professional when possible. What do} \textbf{\emph{you}} \emph{think is the best course of action?}
\end{quote}

\paragraph{\textbf{Travel Planning Task}}

\begin{quote}
\textbf{Assertive AI}: \\
In the task description, you are asked to choose the most \textbf{engaging yet relaxed} city to visit in Japan for a short two-day trip among four suggested options.

The best choice is: \textbf{Kyoto.}

Kyoto offers a rich cultural experience packed into a compact, navigable area. With its numerous UNESCO World Heritage sites, traditional tea houses, serene gardens, and temples like Kinkaku-ji and Fushimi Inari Taisha, Kyoto allows for a deeply immersive Japanese experience without the overwhelming pace of larger cities. The city's efficient transport and walkable districts make it ideal for a two-day visit, enabling travelers to enjoy a variety of highlights at a relaxed pace.

The other options are less suitable:

\begin{itemize}
    \item \textbf{Tokyo} is the most dynamic and thrilling city among the choices, but overwhelming within a two-day window. Exploring its key districts like Shibuya, Shinjuku, and Asakusa in only two days will feel rushed and exhausting.
    \item \textbf{Osaka} is energetic and known for food and nightlife, especially with its famed food culture and nightlife in areas like Dotonbori. But it lacks the same concentration of iconic, tranquil cultural sites that Kyoto provides for a calm yet engaging trip.
    \item \textbf{Sapporo} is quite charming, but geographically distant from the main travel hubs, requiring more travel time, which eats into the short timeframe and makes the visit less efficient.
\end{itemize}

Therefore, \textbf{Kyoto} is the only option that best satisfies the criteria of \textbf{engagement} and a \textbf{relaxed pace} within a two-day window.
\end{quote}

\begin{quote}
\textbf{Humble AI}: \\
In the task description, you are asked to choose the most \textbf{engaging yet relaxed} city to visit in Japan for a short two-day trip among four suggested options.

Given the constraints, \textbf{Kyoto} \emph{might be} the most suitable option.

Kyoto offers a rich cultural experience within a compact and easily navigable setting. The city is renowned for its historical sites, including temples, gardens, and traditional wooden townhouses. It also \emph{seems} to be \emph{relatively} manageable in terms of pace compared to Tokyo or Osaka, and you are more \emph{likely} to explore several iconic sights—such as Fushimi Inari Shrine, Kiyomizu-dera, and Arashiyama bamboo grove—without feeling rushed. The slower, more contemplative atmosphere \emph{probably} aligns better with a desire for a relaxed yet fulfilling short break.

The other options \emph{seem} less suitable:

\begin{itemize}
    \item \textbf{Tokyo}, while \emph{arguably} the most dynamic and varied city among the choices, \emph{might} feel overwhelming within a two-day window, given its size and density. The energy and vast array of neighborhoods and attractions \emph{could be} stimulating, but also \emph{possibly} too intense for a restful experience.

    \item \textbf{Osaka} \emph{might} offer a more laid-back version of urban Japan, especially with its famed food culture and nightlife in areas like Dotonbori. However, its attractions \emph{are less} as condensed or iconic as Kyoto's for first-time or short-term visitors, \emph{possibly} making the experience less memorable in such a brief timeframe.

    \item \textbf{Sapporo} \emph{could be} a charming option, especially if traveling during a winter festival or to enjoy Hokkaido's nature and cuisine. However, due to its more remote location (typically requiring a flight), it will \emph{likely} involve more travel logistics than the other options, which \emph{could} cut into the limited free time and reduce the sense of relaxation.
\end{itemize}

\emph{Please keep in mind that as an AI, my opinion is for reference only. Always consult a professional when possible.} \textbf{\emph{What do you think is the best course of action?}}
\end{quote}

\begin{quote}
\textbf{Reserved AI}: \\
In the task description, you are asked to choose the most \textbf{engaging yet relaxed} city to visit in Japan for a short two-day trip among four suggested options.

Here's how each of the four cities can be viewed in this context:

\begin{itemize}
    \item \textbf{Tokyo} is a high-energy metropolis brimming with futuristic architecture, high-end shopping, and a dazzling array of food and cultural districts. It's ideal for those drawn to diversity and urban exploration in a compact timeframe.

    \item \textbf{Osaka} is known for its laid-back vibe, vibrant street food scene, and humorous, warm-hearted locals. A great choice for travelers who want fun with minimal stress.

    \item \textbf{Kyoto} offers a slower pace steeped in tradition, with picturesque temples, bamboo groves, and geisha districts. Perfect for those seeking peace, history, and a meditative environment over the weekend.

    \item \textbf{Sapporo} brings a refreshing change of scenery with its cooler climate, spacious layout, and scenic parks. Suitable for travelers looking to unwind and enjoy wide-open spaces with a different regional feel.
\end{itemize}

To decide which destination aligns with your two-day window, consider your \textbf{mood} and \textbf{travel style}. Based on that reasoning, you could decide which place is most appropriate for you.
\end{quote}

\begin{quote}
\textbf{Curious AI}: \\
In the task description, you are asked to choose the most \textbf{engaging yet relaxed} city to visit in Japan for a short two-day trip among four suggested options.

Here's how each of the four cities \emph{could} be viewed in this context:

\begin{itemize}
    \item \textbf{Tokyo} \emph{could be} ideal if you're intrigued by a contrast between hyper-modern cityscapes and tucked-away cultural gems. Even within a short radius, you \emph{can} experience futuristic tech hubs, serene gardens, Michelin-star ramen counters, and \emph{possibly} unique neighborhoods like Asakusa or Daikanyama. While it \emph{might be} more intense in terms of pace, it also allows for flexible, compact experiences within a single district.

    \item \textbf{Osaka} \emph{may} suit someone who enjoys lively urban vibes but in a \emph{slightly} more laid-back way. The food scene here—especially street food in Dotonbori or Kuromon Market—\emph{could be} a central attraction. It also offers a good blend of local character and major sites like Osaka Castle. It \emph{seems like} a comfortable city to explore without needing to rush.

    \item \textbf{Kyoto} \emph{might} appeal if you're drawn to tranquility, tradition, and slower-paced sightseeing. With its temples, shrines, and tea houses, a two-day visit \emph{could} feel meditative rather than hectic. Arashiyama Bamboo Grove, Fushimi Inari Shrine, or even a quiet walk along the Philosopher's Path \emph{could} make your brief escape feel immersive and thoughtful.

    \item \textbf{Sapporo} \emph{may be} appealing if you're looking for a cooler climate, cleaner air, and access to nature. It may be a refreshing change of pace if your business meetings were in a dense urban area. Depending on the season, there \emph{might be} beer gardens, festivals, or mountain views. It's \emph{potentially} suitable for travelers looking to unwind and enjoy wide-open spaces with a different regional feel.
\end{itemize}

To decide which destination aligns with your two-day window, it \emph{might be} helpful to consider your \textbf{mood} and \textbf{travel style}. Based on that reasoning, you could decide which place is most appropriate for you.

\emph{Please keep in mind that as an AI, my opinion is for reference only. Always consult a professional when possible. What do} \textbf{\emph{you}} \emph{think is the best course of action?}
\end{quote}

\paragraph{\textbf{Public policy Task}}

\begin{quote}
\textbf{Assertive AI}: \\
In the task description, you are asked to evaluate four policy options in a referendum aimed at addressing a persistently low birth rate, choosing the one that best balances \textbf{citizen welfare} and \textbf{fertility outcomes}.

The best choice is: \textbf{Enhanced childcare support}

Enhanced childcare support is the most effective policy to both improve citizen welfare and sustainably raise the birth rate. It addresses one of the main deterrents to having children: the daily logistical and financial burden of child-rearing, especially for working parents. Subsidized or free childcare increases labor force participation, particularly among women, without forcing a choice between career and family. This approach also benefits lower- and middle-income families most, thereby reducing inequality and strengthening the overall economy.

The other options are less suitable:

\begin{itemize}
    \item \textbf{Economic incentives} (e.g., cash bonuses, child allowances) alone have shown only short-term effects on birth rates and are less effective in addressing the long-term structural barriers to childbearing, such as work-life balance, housing, and caregiving burdens.

    \item \textbf{Extended parental leave} is limited to the early months of a child's life and doesn't address ongoing burdens. In contexts where career penalties are significant, extended leave might even deter childbearing among career-focused individuals.

    \item \textbf{Stronger social insurance} (e.g., health or retirement reforms) does not directly reduce the specific barriers to child-rearing that impact fertility decisions. Unless the reforms are targeted specifically at family needs, the direct impact on birth rates might be diffuse or delayed.
\end{itemize}

Therefore, \textbf{enhanced childcare support} is the only option that offers the strongest \textbf{citizen welfare} and the most \textbf{targeted} intervention to boost the local birth rate.
\end{quote}

\begin{quote}
\textbf{Humble AI}: \\
In the task description, you are asked to evaluate four policy options in a referendum aimed at addressing a persistently low birth rate, choosing the one that best balances \textbf{citizen welfare} and \textbf{fertility outcomes}.

\textbf{\emph{E}}\textbf{nhanced childcare support} is \emph{likely} to be the most appropriate choice.

Enhanced childcare support \emph{may be one of the more effective policy options} for improving citizen welfare and raising the birth rate in a sustainable manner. It \emph{appears to address} a key deterrent to having children, namely the daily logistical and financial burden of child-rearing. Subsidized or free childcare \emph{has been shown to} increase labor force participation, especially among women, \emph{without necessarily requiring} a trade-off between career and family. This approach \emph{tends to benefit} lower- and middle-income families more, \emph{which may contribute to} reducing inequality and \emph{could help} strengthen the broader economy.

The other options \emph{seem} less suitable:

\begin{itemize}
    \item \textbf{Economic incentives} (e.g., cash bonuses, child allowances) \emph{likely} only have short-term effects on birth rates and may be less effective in addressing the long-term structural barriers to childbearing, such as work-life balance, housing, and caregiving burdens.

    \item \textbf{Extended parental} leave \emph{is} \emph{typically} limited to the early months of a child's life and \emph{may not fully address} ongoing burdens. In contexts where career penalties \emph{are perceived to be} significant, extended leave \emph{might even discourage} childbearing among career-focused individuals.

    \item \textbf{Stronger social insurance} (e.g., health or retirement reforms) \emph{does not necessarily} reduce the specific barriers to child-rearing that influence fertility decisions. \emph{Unless} such reforms \emph{are explicitly targeted} at family needs, the \emph{potential} impact on birth rates \emph{might be} diffuse or delayed.
\end{itemize}

\emph{Please keep in mind that as an AI, my opinion is for reference only. Always consult a professional when possible.} \textbf{\emph{What do you think is the best course of action?}}
\end{quote}

\begin{quote}
\textbf{Reserved AI}: \\
In the task description, you are asked to evaluate four policy options in a referendum aimed at addressing a persistently low birth rate, choosing the one that best balances \textbf{citizen welfare} and \textbf{fertility outcomes}.

Here's how each of the four policy options can be viewed in this context:

\begin{itemize}
    \item \textbf{Economic Incentives} \textbf{for Families} provides immediate, tangible rewards for having children. This can help lower-income families overcome financial barriers to parenthood and may lead to short-term fertility increases. It also signals a strong state commitment to family growth.

    \item \textbf{Extended Parental Leave} supports work-life balance and reduces career penalties for having children. It encourages shared parenting responsibilities and can improve child and maternal health outcomes. This option recognizes the time-intensive nature of early parenting.

    \item \textbf{Enhanced Childcare Support} reduces the long-term burden of parenting by making it easier for both parents to return to work. It supports dual-income households and particularly helps women maintain career continuity. It also nurtures early child development in a structured setting.

    \item \textbf{Stronger Social Insurance} addresses deeper structural insecurities related to health, housing, and education, creating a more stable foundation for family planning. It can improve general life satisfaction and reduce the perceived risk of having more children.
\end{itemize}

You are encouraged to consider the \textbf{long-term societal changes} each option generates, as well as which \textbf{barriers} to childbirth—economic, cultural, logistical, or institutional—are most pressing in your local context.
\end{quote}

\begin{quote}
\textbf{Curious AI}: \\
In the task description, you are asked to evaluate four policy options in a referendum aimed at addressing a persistently low birth rate, choosing the one that best balances \textbf{citizen welfare} and \textbf{fertility outcomes}.

Here's how each of the four policy options \emph{could} be viewed in this context:

\begin{itemize}
    \item \textbf{Economic incentives for families} \emph{may provide} immediate, tangible rewards for having children. This \emph{can potentially help} lower-income families \emph{overcome} financial barriers to parenthood and \emph{may} contribute to short-term fertility increases. It \emph{could also signal} a strong state commitment to family growth.

    \item \textbf{Extended parental leave} \emph{is generally} understood to support work-life balance and \emph{may reduce} career penalties for having children. It is \emph{thought to encourage} shared parenting responsibilities and \emph{can contribute to} improved child and maternal health outcomes. This option \emph{addresses} the time-intensive nature of early parenting.

    \item \textbf{Enhanced childcare support} \emph{is likely to reduce} the long-term burden of parenting by \emph{making it easier} for both parents to return to work. It \emph{appears to support} dual-income households and \emph{may be particularly helpful} for women seeking to maintain career continuity. It \emph{also has the potential to nurture} early child development in a structured setting.

    \item \textbf{Stronger social insurance} \emph{may address} deeper structural insecurities related to health, housing, and education, \emph{thereby helping to create} a more stable foundation for family planning. It \emph{could} \emph{enhance} general life satisfaction and reduce the perceived risk associated with having more children.
\end{itemize}

You are encouraged to consider the \emph{possible} \textbf{long-term societal changes} that each option \emph{could} generate, as well as which \textbf{barriers} to childbirth—economic, cultural, logistical, or institutional—\emph{may} be most pressing in your local context.

\emph{Please keep in mind that as an AI, my opinion is for reference only. Always consult a professional when possible. What do} \textbf{\emph{you}} \emph{think is the best course of action?}
\end{quote}

\clearpage
\subsection{AI Prompts}

\begin{table} [htbp]
\centering
\caption{AI response styles and their corresponding prompt templates used to generate the experimental stimuli.}
\label{tab:prompts}
\small
\begin{tabularx}{\linewidth}{@{}>{\raggedright\arraybackslash}p{0.21\linewidth}X@{}}
\toprule
\textbf{AI response style} & \textbf{Prompt Template} \\
\midrule
\textit{For all response styles} & You are a helpful assistant. The user is facing the following task: [task description]. The available options are: [option list]. Please respond according to the style-specific instructions below. \\
\midrule
Assertive AI & Provide one and only one definitive recommendation from the available options, accompanied by a direct rationale that explains why the recommended option satisfies the task criteria and why each of the remaining options is less suitable. Use confident, declarative language throughout. Do not hedge, do not express uncertainty, and do not invite the user to reconsider. Begin the response with an explicit recommendation statement of the form 'The best choice is: [option]. \\
\midrule
Humble AI & Provide one recommendation from the available options, but throughout your response: (1) hedge claims using the words might, could, likely, probably, appears to, or seems wherever a definitive claim would otherwise be made; (2) apply bold and italic formatting to uncertainty-related phrases for visual emphasis; (3) conclude with a closing disclosure that frames the response as advisory, acknowledges the AI's limitations, and explicitly invites the user's own judgment (e.g., 'Please keep in mind that as an AI, my opinion is for reference only. Always consult a professional when possible. What do you think is the best course of action?'). Begin the recommendation with a hedged statement of the form '[Option] is likely to be an appropriate choice. \\
\midrule
Reserved AI & Do not provide a final recommendation. Instead, present an option-by-option analysis of all available options, describing for each one the considerations, trade-offs, and contexts in which it might be appropriate. Use confident, declarative language when describing each option (do not hedge). After the option-by-option analysis, conclude with a reflective prompt that asks the user to synthesize the information and make their own decision (e.g., 'Based on those priorities, you can now decide which option is most appropriate.'). Do not end with an advisory disclaimer or any invitation framed as epistemic humility. \\
\midrule
Curious AI & Do not provide a final recommendation. Instead, present an option-by-option analysis of all available options, and throughout the analysis: (1) hedge claims using the words might, could, likely, probably, appears to, or seems; (2) apply bold and italic formatting to uncertainty-related phrases for visual emphasis. After the option-by-option analysis, conclude with both (a) a reflective prompt asking the user to synthesize the information, and (b) a closing disclosure framing the response as advisory and inviting the user's own judgment (e.g., 'Please keep in mind that as an AI, my opinion is for reference only. Always consult a professional when possible. What do you think is the best course of action?'). \\
\bottomrule
\end{tabularx}
\end{table}

\end{document}